%% file: neurips_2026.tex
\PassOptionsToPackage{dvipsnames}{xcolor}

\documentclass{article}

\usepackage{amsmath}
\usepackage{amsthm}
\usepackage[main, final]{neurips_2026}
\usepackage{natbib}
\usepackage{xcolor}
\definecolor{cadmiumorange}{rgb}{0.93, 0.53, 0.18}
\definecolor{darkorange}{rgb}{1.0, 0.55, 0.0}
\definecolor{mangotango}{rgb}{1.0, 0.51, 0.26}
\definecolor{darkpurple}{rgb}{0.5,0,0.5}
\definecolor{mydarkgrey}{rgb}{0.27, 0.27, 0.27}
\definecolor{antiquefuchsia}{rgb}{0.57, 0.36, 0.51}
\definecolor{cadetblue}{rgb}{0., 0.62, 0.63}
\definecolor{brightcerulean}{rgb}{0.11, 0.67, 0.84}
\definecolor{brightmaroon}{rgb}{0.76, 0.13, 0.28}
\definecolor{mymaroon}{rgb}{0.62, 0.05, 0.19}
\definecolor{mymaroon2}{cmyk}{0, 0.739, 0.614, 0.368}
\definecolor{darkpurple}{rgb}{0.5,0,0.5}
\definecolor{mydarkgrey}{rgb}{0.27, 0.27, 0.27}
\definecolor{mymagenta}{rgb}{0.8125, 0, 0.8125}
\definecolor{mygreen}{rgb}{0.37, 0.62, 0.63}
\definecolor{cambridgeblue}{rgb}{0.64, 0.76, 0.68}
\definecolor{carmine}{rgb}{0.59, 0.0, 0.09}

\definecolor{crosscolor}{HTML}{178B81}
\definecolor{studentcolor}{HTML}{D97727}
\definecolor{teachercolor}{HTML}{8262C6}

\usepackage{caption}
\usepackage{xcolor}

\usepackage{lipsum,tikz}
\usepackage[object=vectorian]{pgfornament}

\usepackage{booktabs}
\usepackage{adjustbox}
\usepackage{longtable}
\usepackage{nicefrac}   
\usepackage{graphicx} 
\usepackage{bibunits}

\usepackage[utf8]{inputenc} 
\usepackage[T1]{fontenc}    
\usepackage{hyperref}       
\usepackage{url}            
\usepackage{booktabs}       
\usepackage{amsfonts}       
\usepackage{nicefrac}       
\usepackage{microtype}      
\usepackage{xcolor}         
\newcommand{\de}{\text{d}}
\usepackage{amssymb}

\hypersetup{colorlinks,urlcolor=cadetblue, citecolor=mygreen, linkcolor=antiquefuchsia}
\usepackage{mathtools,amsmath}
\usepackage{url}
\usepackage{bibunits}
\usepackage{mathtools}
\usepackage{wrapfig}
\usepackage[title]{appendix}
\usepackage{titletoc}
\usepackage[most]{tcolorbox}
\colorlet{LightViolet}{Violet!20!}
\colorlet{LightLavender}{carmine!20}
\colorlet{LightGreen}{GreenYellow!35}
\colorlet{LightBlue}{SkyBlue!30}
\colorlet{LightGrey}{Gray!35}
\colorlet{LightOrange}{BurntOrange!35}
\colorlet{LightTeal}{cadetblue!20}

\tcbset{
  on line,
  boxsep=4pt,
  left=0pt,right=0pt,top=0pt,bottom=0pt,
  colframe=white,
  highlight math style={enhanced}
}

\newtcbox{\tealbox}{colback=LightTeal}
\newtcbox{\lavbox}{colback=LightLavender}
\newtcbox{\greenbox}{colback=LightGreen}
\newtcbox{\bluebox}{colback=LightBlue}
\newtcbox{\violetbox}{colback=LightViolet}
\newtcbox{\greybox}{colback=LightGrey}
\newtcbox{\orangebox}{colback=LightOrange}

\newtcbox{\tealmath}{colback=LightTeal, math upper}
\newtcbox{\lavmath}{colback=LightLavender, math upper}
\newtcbox{\greenmath}{colback=LightGreen, math upper}
\newtcbox{\bluemath}{colback=LightBlue, math upper}
\newtcbox{\violetmath}{colback=LightViolet, math upper}
\newtcbox{\greymath}{colback=LightGrey, math upper}
\newtcbox{\orangemath}{colback=LightOrange, math upper}

\title{A dynamical systems theory of reward-modulated learning in linear recurrent networks}

\author{%
  Dimitra Maoutsa\thanks{\href{https://dimitra-maoutsa.github.io}{https://dimitra-maoutsa.github.io} 
  -- Project page: \href{https://dimitra-maoutsa.github.io/RL-lRNN-learning-dynamics/}{https://dimitra-maoutsa.github.io/RL-lRNN-learning-dynamics/}} \\
   \\
  \texttt{dimitra.maoutsa@gmail.com}
}
\begin{document}

\maketitle
\vspace{-1.em}

\begin{abstract}
  We study how recurrence shapes sparse-reward learning in linear recurrent networks trained with a 
  linearised REINFORCE rule in a high-dimensional 
  teacher–student setting. We show that learning is governed by the 
  temporal responses of the student and teacher, which determine the joint Gaussian 
  statistics of their trajectories. Recurrence introduces temporal correlations, 
  making the probability of receiving a reward a Gaussian persistence problem.
  We characterise its exponential decay with episode length through the dominant 
  eigenvalue of a transfer operator, and show that recurrence can either increase or 
  decrease reward availability depending on the alignment of temporal responses between teacher and student. 
  These changes in trajectory statistics can accelerate or delay escape from sparse-reward plateaus, 
  while in a reward-limited regime plateau-escape times grow exponentially with episode length.  
  Our results provide a quantitative theory of how recurrent connectivity and sparse reward interact during learning.
\end{abstract}

\section{Introduction}
\label{sec:intro}

\vspace{-0.8em}

Learning in artificial and biological networks is implemented through long-lasting changes 
in the interactions between the network's constituents~\citep{bailey1993structural, mayford2012synapses}. 
These changes modify the networks' collective dynamics 
according to task demands~\citep{sussillo2009generating, laje2013robust} and reshape how they respond to 
inputs and retain information about the past~\citep{ganguli2008memory}.
While instantaneous input-output
mappings can be easily represented by feedforward networks~\citep{hornik1989multilayer}, recurrent dynamics afford a mechanism for
maintaining information over time~\citep{white2004short,wierstra2007solving}.


This might suggest that recurrent connectivity by iteself confers an advantage
for learning tasks
 that require a memory or a sequence of outputs.
Here, we test this intuition in an analytically tractable model
of linear recurrent networks that learn from sparse rewards. 
We adopt a statistical mechanics teacher-student framework, where 
a teacher dictates the correct outputs and the student receives rewards
when their entire sequence of actions matches those of the teacher.
In feedforward networks, learning in the same setting, the probability of 
a fully correct episode comprising a sequence of outputs, factorises into one-step agreement
probabilities, since actions at individual time-steps are conditionally independent,
given the network weights. \citet{patel2025rl} showed that the duration of learning plateaus
grows exponentially with episode length.
Here, we extend this framework for recurrent networks, and thereby make the first steps towards a theory
of reinforcement learning in recurrent neural networks. In the presence of recurrence, 
the network dynamics correlate
outputs across time, so the probability of receiving a reward 
becomes a
trajectory-level persistence probability~\citep{slepian1962one, newell1962zero, bray2013persistence}: 
the probability that a correlated Gaussian process remains in the
student--teacher agreement orthants for the whole episode. 
This makes sparse-reward recurrent learning a problem of
\textbf{response alignment}, extending the vector-alignment perspective of its feedforward
counterpart~\citep{patel2025rl}. Thereby, depending on the response alignment, recurrent connectivity
can either speed up or slow down learning.

Statistical-mechanics analyses have been a standard approach for studying the dynamics of learning in high-dimensional supervised
settings~\citep{heskes1991learning,engel2001statistical,saad1995line,goldt2019generalisation, bos1996dynamics, kinzel1991dynamics}, 
and recently in reinforcement learning settings~\citep{patel2025rl}. 
In parallel, work on supervised linear feedforward and
recurrent networks trained with supervised objectives 
show how learning decomposes into low-dimensional mode-wise dynamics, revealing how
initialisation, singular modes, and recurrent eigenvalues shape learning~\citep{saxe2013exact,saxe2019mathematical,
hardt2018gradient,li2022approximation,proca2025learning,bordelon2025dynamics, braun2022exact, Domine_2023,kunin2024get}. 
Complementary work on learning in networks that admit a low-rank description shows that learning unfolds in a few overlaps, 
some of them invisible to the supervised loss~\citep{ger2026learning}.
While the learning rule itself is known to influence the dynamics and representations
a network acquires~\citep{bordelon2022influence,williamsdynamics, madridreward}, 
we still lack a quantitative theory that explains how learning from sparse rewards shapes
the underlying recurrent connectivity and network dynamics.



%

Here we develop a theory of reward-modulated learning in linear recurrent networks using a teacher–student framework. 
Both networks receive the same independent Gaussian observations, 
but integrate past inputs through potentially different temporal responses. 
The student produces binary decisions and receives a reward only when its entire sequence of decisions matches that of the teacher. 
 Our approach combines a characterisation of network activity together
 with a description of how connectivity changes with learning, 
allowing us to seperate the probability of receiving a reward 
from the learning progress made when a reward occurs. We summarise our main contributions below.

\textbf{Trajectory statistics and learning moments.}
We describe the student and teacher outputs in terms of their (impulse) response vectors, 
whose overlaps determine the joint Gaussian statistics of their trajectories. 
This allows us to express the probability of receiving a reward as the probability of 
agreement over an entire trajectory. By also accounting for correlations 
between network outputs and their derivatives with respect to the weights, 
we obtain the population learning field from Gaussian trajectory moments.

\textbf{Projected master equations with a shared left subspace.}
We show that the updates of the input and recurrent weights share a set 
of left directions determined by the readout and recurrent dynamics. 
This observation motivates a reduced connectivity representation (the \textbf{projected shared-subspace model}) with evolving diagonal 
coefficients and a shared adaptive left subspace that captures collective interactions. 
By projecting the population learning field onto the weight changes admissible within this 
representation, we obtain a closed system of ordinary differential equations for the reduced 
variables.

\textbf{Persistence and escape from sparse-reward plateaus.}
We characterise the persistence of agreement between student and teacher 
through a killed transition Markov operator, which determines the long-horizon decay 
of the probability of success under suitable spectral conditions. 
In the weak-recurrence regime, the leading correction to persistence can be either 
positive or negative, depending on the temporal structure of the networks. 
For our considered setting, matched response vectors increase persistence, 
while opposed ones decrease it. 
We relate these differences in reward frequency to the time required to escape 
learning plateaus, accounting separately for the updates produced by successful episodes 
and retaining the dependence on configuration-specific prefactors. 
Finally, we show how a recurrent teacher can induce a nonzero update of recurrent 
connectivity even when the student is initially feedforward.

\vspace{-1.1em}

\section{Setting}\vspace{-1.1em}
We study learning in recurrent neural networks performing sequential decision-making 
tasks informed by episode-level rewards.
Within each learning episode of length $T$, the network
makes $T$ binary choices. At every timestep $t\in\{1,\dots,T\}$, it
receives a \textbf{high-dimensional observation} $\mathbf{x}_t\in\mathbb{R}^{N_x}$,
drawn independently across time and episodes from $\mathcal{N}(0,\mathrm{I}_{N_x})$,
and provides a \textbf{binary output (action)} $y_t\in\{-1,+1\}$. The distribution of observations
does not depend on the network's actions.

A fixed recurrent teacher network provides the target decisions (actions) at each timestep,
and a second student network learns the task without having direct access to the teacher's actions. 
Instead, it learns
from a scalar reward delivered at the end of each episode depending on whether
their actions within the episode agreed with those of the teacher network.


\begin{figure}[t]
  \centering
  \includegraphics[width=\linewidth]{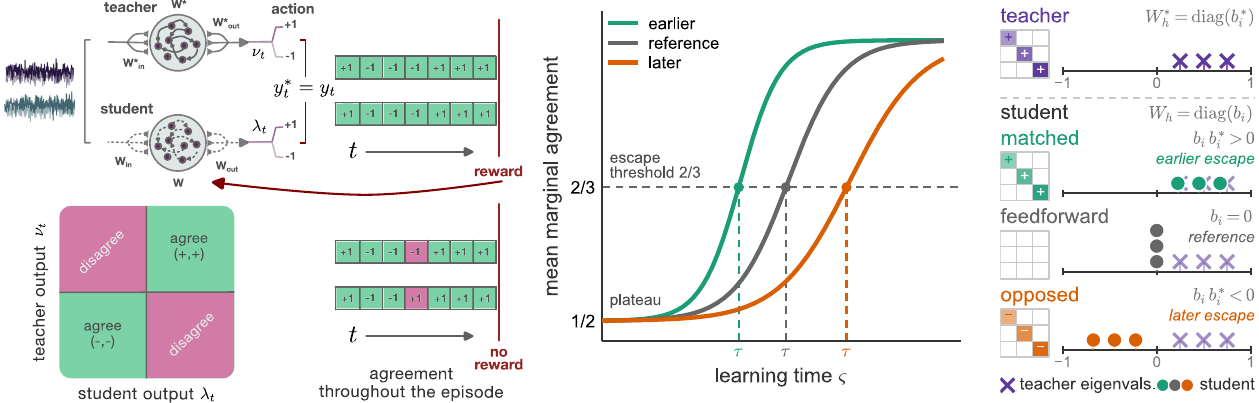}
  \caption{
  \textbf{Sparse reward turns recurrent learning into a trajectory-agreement problem.}
  The student and teacher receive the same input stream, but the student is rewarded only 
  if their actions agree at every step of the episode. Temporal correlations induced by recurrent connections
   change the probability of obtaining reward even at comparable marginal accuracy. 
   During learning, this modifies the duration of the sparse-reward plateau with connectivity structure that 
   favours persistent agreement leading to earlier escape, 
  while unfavorable correlations delaying it.
  }
  \label{fig:schematic}
  \vspace{-0.8em}
\end{figure}

\if False
\begin{figure}[t]
    \centering
    \begin{minipage}[c]{0.7\linewidth}
        \centering
        \includegraphics[width=\linewidth]{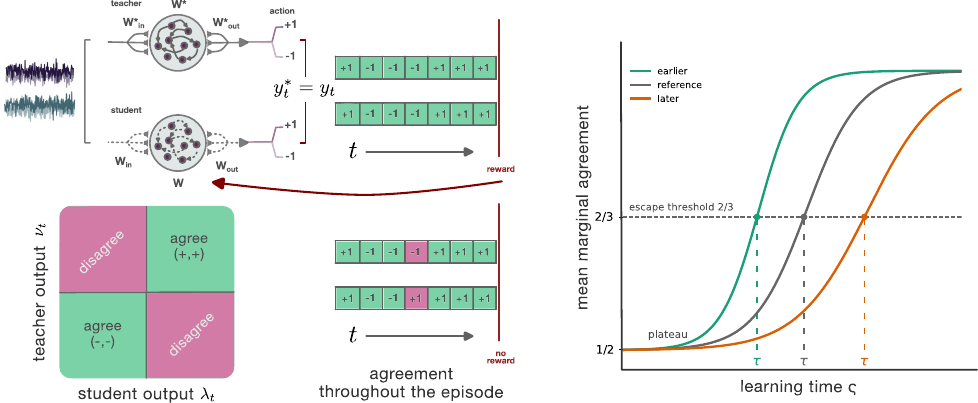}
    \end{minipage}
    \begin{minipage}[c]{0.29\linewidth}
        \caption{
        \textbf{Sparse reward turns recurrent learning into a
        trajectory-agreement problem.}
        The student and teacher receive the same input stream,
        but reward requires agreement throughout the episode.
        Recurrence introduces temporal correlations that alter
        reward availability and, consequently, the duration
        of sparse-reward learning plateaus.
        }
        \label{fig:schematic}
    \end{minipage}
    \vspace{-0.8em}
\end{figure}
\fi

\subsection{The RL-\protect\ensuremath{\ell}RNN model in a teacher-student setup}

\textbf{Student.}~We consider $\ell$inear recurrent networks ($\ell$RNNs) construed 
as \textbf{policy networks} in a reinforcement learning setting within 
a \textbf{teacher-student setup}. 
We parametrise the \textbf{student network} in terms of three weight matrices:
input $W_x \in \mathbb{R}^{N_h \times N_x}$,
recurrent
$W_h \in \mathbb{R}^{N_h \times N_h}$, and output weights
$W_y \in \mathbb{R}^{N_y \times N_h}$.
Its recurrent state $\mathbf{h}_t$ evolves within each training episode $\mu$ 
according to
\begin{equation} \label{eq:student_dynamics}
\llap{\text{\textbf{student}}\qquad}
\violetmath{ \mathbf{h}_{t+1}^{(\mu)} = W_h \mathbf{h}_t^{(\mu)} + W_x \mathbf{x}_t^{(\mu)} = \sum_{s=1}^{t} W_h^{t-s} W_x \mathbf{x}_s^{(\mu)}, \qquad t \geq 1,\qquad \mathbf{h}_1^{(\mu)} = 0, }
\end{equation}
where in the last equation we have unrolled the state $\mathbf{h}_t$ in time.
The student network produces a \textbf{binary action} at every timestep $t$ denoted by
\begin{equation}\label{eq:student_output}
\violetmath{
y^{(\mu)}_t =\mathrm{sgn}( \lambda_t^{(\mu)}) = \mathrm{sgn}({W_y\, \mathbf{h}^{(\mu)}_{t+1}})
=\mathrm{sgn}\!\left(W_y \sum_{s=1}^{t} W_h^{\,t-s} W_x \mathbf{x}^{(\mu)}_s \right) \in \{-1, +1\}, }
\end{equation}
where $\lambda^{(\mu)}_t$ indicates the \textbf{student output pre-activation} 
at episode $\mu$.
For simplicity, we focus here on the single-output case $N_y = 1$, 
so that $W_y \in \mathbb{R}^{1 \times N_h}$ is a row vector, 
and view the extension to $N_y > 1$ as straightforward.
Thus, the state dynamics is linear, and the action results from
thresholding the output pre-activation. 

\textbf{Teacher.}~The \textbf{teacher network} follows the same dynamics as the student (Eq.~\ref{eq:student_dynamics}) with 
fixed coupling matrices \(W_x^\ast, W_h^\ast, W_y^\ast\) throughout learning, that represent a ''target policy'' the student has to learn. 
The teacher produces, thus, outputs
\begin{equation} \label{eq:teacher_dynamics}
\llap{\text{\textbf{teacher}}\qquad} \greymath{y_t^{\ast(\mu)} = \mathrm{sgn}(\nu^{(\mu)}_t)=
\mathrm{sgn}({W_y^\ast\, \mathbf{h}_{t+1}^{\ast(\mu)}  })=
\mathrm{sgn}\!\left(
W_y^\ast \sum_{s=1}^{t} {W_h^{\ast}   }^{\,t-s} W_x^\ast \mathbf{x}^{(\mu)}_s
\right),}
\end{equation}
where $\nu_t$ denotes the \textbf{teacher output pre-activation}.\\
Both teacher and student policies are therefore
deterministic functions of the observation history
$\mathbf{x}_{1:t}$.

\textbf{Rewards.}~The student does \textbf{not} observe the outputs $y_t^\ast$ directly. Instead, at the end of each training episode, it receives a \textbf{reward} $G$ reflecting whether its output agrees with teacher's outputs $\{y_{1:T} = y_{1:T}^\ast\}$,
$G^{(\mu)} = 
r_1\, \mathcal{I}\big(\Phi(y_{1:T} , y_{1:T}^\ast)\big) - r_2\,\Big(1- \mathcal{I}\big(\Phi(y_{1:T} , y_{1:T}^\ast)\big)\Big) $,
where $r_1 \ge 0$ stands for the reward obtained for choosing matching decisions over all time steps $[1,T]$, while $r_2 \ge 0$ is the penalty for non-matching ones, 
and $\mathcal{I}$ denotes the indicator function. 

\textbf{Learning.}~Learning here amounts to modifying the student's weights so that the student
reproduces the teacher's choices from the observations $\mathbf{x}_t$ alone.
 The student defines a deterministic hard-sign policy
$y_t=\pi_\theta(\mathbf x_{1:t})=\operatorname{sgn}(\lambda_t),$
or, equivalently, a degenerate trajectory-level policy
$\pi_\theta(y_{1:T}\mid \mathbf x_{1:T})=\prod_{t=1}^T\mathcal I\!\left[y_t=\operatorname{sgn}(\lambda_t)\right].$
We use a modified form of REINFORCE learning~\citep{williams1992simple}. For a deterministic hard-sign policy, 
exact differentiation of the action with respect to the parameters is singular, because
$\partial_w \operatorname{sgn}(\lambda_t)=2\delta(\lambda_t)\,\partial_w \lambda_t,$
where $\delta(\cdot)$ is the Dirac delta function. Thus, exact gradients involve boundary-supported terms instead of ordinary Gaussian trajectory averages. 
Following the linearised REINFORCE approximation of \citet{patel2025rl}, 
we use a surrogate derivative for the non-differentiable hard-sign unit, analogous 
in spirit to surrogate-gradient approaches for discrete nonlinearities~\citep{bengio2013estimating, neftci2019surrogate}.
Thus we replace this derivative by the derivative of the pre-activation $\lambda_t$ itself. Hence, for any student parameter $w$, 
we use the update equation \vspace{-1.0em}
\begin{equation}\violetmath{
\Delta w=\frac{\eta}{T}G\sum_{t=1}^Ty_t\frac{\partial \lambda_t}{\partial w}.}
\end{equation}

\vspace{-1.0em}
We use pre-update weights for all derivatives and the same learning rate $\eta$.
We average over learning episodes at fixed weights and take the small-step
limit with learning time $\varsigma=\mu\eta$~\citep{benaim1996dynamical} resulting into the learning field with $\theta$ denoting 
all weight parameters
\vspace{-0.30em}
\begin{equation}
 F(\theta)=(F_x,F_h,\mathbf f_c)
=\frac1T\Bigg \langle G\sum_{t=1}^T y_t\nabla_\theta\lambda_t
 \;\Bigg|\;\theta \Bigg \rangle.
 \label{main:rl:field}
\end{equation}

\textbf{Assumptions.}~For the theory that follows we adopt the following assumptions\\
\noindent
\textbf{Assumption 1 (whitened i.i.d.\ inputs).}
{All inputs are uncorrelated and whitened across all timesteps, episodes, and dimensions}
$\mathbf x_t^{(\mu)}\sim\mathcal N(0,\mathrm{I}_{N_x}),
\qquad
\langle \mathbf x_t^{(\mu)}\mathbf x_{t'}^{(\mu')\top}\rangle=\delta_{tt'}\delta_{\mu \mu'}\mathrm{I}_{N_x}.$

\textbf{Assumption 2 (linear state dynamics).}
The state dynamics for the student and the teacher should follow linear evolution equations akin to the 
ones provided in Eqs.~\ref{eq:student_dynamics}-\ref{eq:teacher_dynamics}.

\subsection{Temporal responses and Gaussian trajectories}
\label{main:rl:responses}
\vspace{-0.20em}
We first characterise the episode statistics for the full system weight matrices.
An observation influences later decisions through the \textbf{lag-$k$ response
vectors} \vspace{-0.50em}
\begin{equation}
  \greenmath{
 \boldsymbol\varphi_k=\mathbf c^\top W_h^kW_x,
 \qquad
 \boldsymbol\varphi_k^*=(\mathbf c^*)^\top(W_h^*)^kW_x^*,} \,\in \mathbb R^{1\times N_x}
 \quad k\geq0.
 \label{main:rl:impulses}
\end{equation}\vspace{-0.20em}
By unrolling the recurrent state equation results into an expression for the output pre-activation in terms of the 
response vectors
${\lambda_t=\sum_{j=1}^t\boldsymbol\varphi_{t-j}\mathbf x_j}$ and similarly for $\nu_t$. 
Thus recurrence changes which input directions affect
the output and how their contributions depend on time distance between input and related output.

For fixed weight matrices, the joint teacher-student output trajectory
$Z=(\lambda_1,\ldots,\lambda_T,\nu_1,\ldots,\nu_T)^\top$ is a centered Gaussian vector.
Its covariance $\Sigma=\left(\begin{smallmatrix}\Lambda&M\\M^\top&N\end{smallmatrix}\right)$
is characterised by the response overlaps
\begin{equation}
 \Lambda_{tt'}=\sum_{j=1}^{\min(t,t')}
 \boldsymbol\varphi_{t-j}\boldsymbol\varphi_{t'-j}^\top, \qquad
 M_{tt'}=\sum_{j=1}^{\min(t,t')}
 \boldsymbol\varphi_{t-j}(\boldsymbol\varphi_{t'-j}^*)^\top,\qquad
 N_{tt'}=\sum_{j=1}^{\min(t,t')}
 \boldsymbol\varphi_{t-j}^*(\boldsymbol\varphi_{t'-j}^*)^\top,
 \label{main:rl:kernels}
\end{equation}
with entries the student, student-teacher, and teacher response covariances. 
The outputs at different times generally
correlate because they depend on overlapping input histories, e.g.,
${\operatorname{Cov}(\lambda_1,\lambda_2)=\boldsymbol\varphi_0\boldsymbol\varphi_1^\top}$.
 
\vspace{-1.0em}
\subsection{Structured connectivity and projected learning}
\label{main:rl:reduction}

\paragraph{Structure of the weight updates.}
The learning rule suggests a shared representation of the input and recurrent
interactions. We define the \textbf{backward readout vectors} $\mathbf d_k=(W_h^\top)^k\mathbf c$. Differentiating the
output gives \vspace{-1.0em}
\begin{equation}
 \nabla_{W_x}\lambda_t=\sum_{j=1}^t\mathbf d_{t-j}\mathbf x_j^\top,
 \qquad
 \nabla_{W_h}\lambda_t=\sum_{j=1}^t\mathbf d_{t-j}\mathbf h_j^\top.
 \label{main:rl:derivatives}
\end{equation}
The two gradient fields share the same left vectors $\mathbf d_k$, and since they depend
only on the current weights, reward weighting and averaging preserve the
inclusion~\citep{antoulas2005approximation}
\begin{equation}
 \operatorname{col}[F_x\ F_h]\subseteq
 \mathcal K_T:=\operatorname{span}\{\mathbf c,W_h^\top\mathbf c,
 \ldots,(W_h^\top)^{T-1}\mathbf c\},
 \quad \dim\mathcal K_T\leq\min(T,N_h).
 \label{main:rl:shared_span}
\end{equation}
While this observation holds for the instantnaneous gradients, we denote that the subspace $\mathcal K_T$
can and does evolve over learning.

 \begin{figure}[t]
  \vspace{-2.0em}
  \centering
  \includegraphics[width=\linewidth]{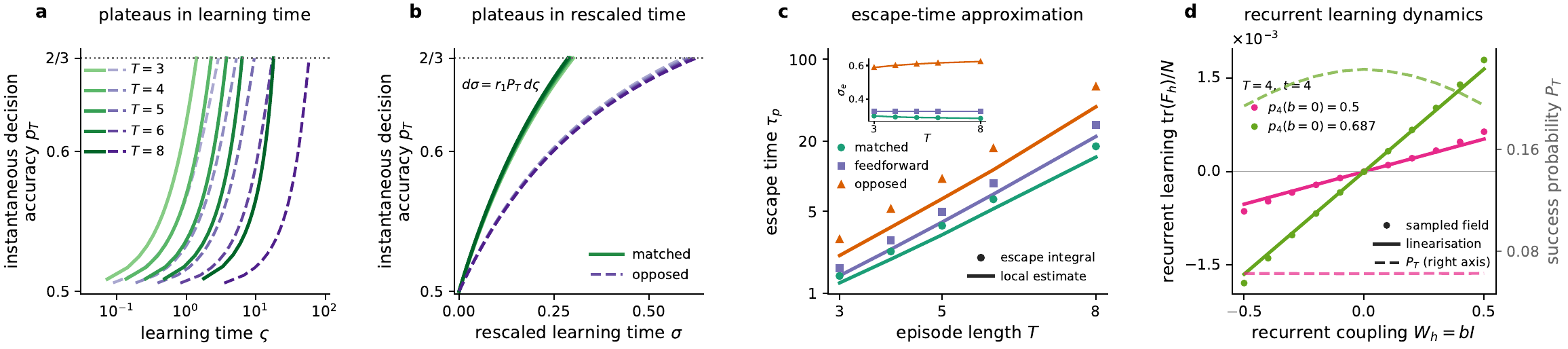}
  \caption{\textbf{Reward availability and conditional learning dynamics determine plateau escape.}
  \textbf{a,b,} Final decision accuracy $p_T$ of an $N_h=8$ unit network versus learning time $\varsigma$ (a) 
  and reward-rescaled time $\sigma$ (b), for different episode lengths $T$. 
  Solid and dashed lines indicate matched and opposed recurrence. 
  Time rescaling reduces the horizon dependence of plateau duration. 
  \textbf{c,} Escape times from numerical integration (markers) and the 
  local approximation (lines) on learning time and \textbf{(Inset)} rescaled time axis.
  \textbf{d,} Recurrent learning field for a feedforward teacher at $T=4$,
  evaluated along $W_h=bI_N$ with input weights and readout constant for each curve.
  Markers indicate Monte Carlo estimates of $\operatorname{tr}(F_h)/N$ for the full field in ordinary learning
time, solid lines its linearisation at $b=0$, and dashed lines the
episode-success probability $P_4$ (right axis). 
  }
  \label{fig:dynsys_main}
  \vspace{-2.0em}
 \end{figure}


\paragraph{Reduced connectivity.}
Motivated by this observation of shared left vectors, we allow the input and recurrent interactions to share an adaptive
left subspace, while keeping recurrent self-couplings and selected direct input
coefficients separately adjustable. For fixed input and recurrent coordinates,
we denote with ${r=\min(N_h,N_x)}$ the smallest input-recurrent dimension and introduce the
diagonal operator $\mathcal D_x(\mathbf a)$ that has entries $a_i$ at
$(i,i)$ for $i\leq r$, and zeros elsewhere. The orthogonal projection operators $\mathcal P_x$
and $\mathcal P_h$ (see Eq.~\ref{app:rl:masks}) set these selected input entries and the recurrent diagonal,
respectively, to zero, leaving all other entries unchanged. We use
\begin{equation}\vspace{-0.50em}
 \greenmath{
 W_x(S_L)=\mathcal D_x(\mathbf a)+\mathcal P_x(UA^\top),\qquad 
 W_h(S_L)=\operatorname{Diag}(\mathbf b)+\mathcal P_h(UB^\top),\qquad 
 W_y=\mathbf c^\top,}\vspace{-0.50em}
 \label{main:rl:representation}
\end{equation}
with $\greymath{U^\top U=I_L}$, $U,B\in\mathbb R^{N_h\times L}$,
$A\in\mathbb R^{N_x\times L}$, $\mathbf a\in\mathbb R^r$, and
$\mathbf b,\mathbf c\in\mathbb R^{N_h}$. The reduced system state thus is
$S_L=(\mathbf a,\mathbf b,\mathbf c,U,A,B)$, and
we denote by $\Psi(S_L)=(W_x(S_L),W_h(S_L),\mathbf c)$ the reconstructed weight matrices 
from this reduction, where $U$ is an orthonormal basis for the shared left subspace. We refer to this model as
the \textbf{projected shared-subspace model.}

The diagonal terms of the reduced connectivity remain free to evolve during learning, 
while the selected input entries simply define a coordinate convention. 
Notice that although the unmasked products have rank at most $L$, 
the orthogonal projection can increase their rank, 
so that both the projected contributions and the full weight matrices may have higher rank. 
When $L\ll N_h$, this formalism reduces the number of variables to $O(N_h+L(N_h+N_x))$.

\vspace{-1.0em}

\paragraph{Projected master ODEs.}
We determine the reduced velocity by minimising its Frobenius discrepancy
from the non-reduced gradient field evaluated at $\theta=\Psi(S_L)$, following a
tangent-projection principle of dynamical model reduction
\citep{feppon2018geometric}.
We obtain a deterministic description of learning by averaging the
episode-wise update and taking the continuous-time limit
$\eta\to0$ with $\varsigma=\mu\eta$~\citep{benaim1996dynamical}. For the structured
representation, the evolving variables are
$S_L=(\mathbf a,\mathbf b,\mathbf c,U,A,B)$.
Evaluating the population field at the reconstructed weights
$\theta=\Psi(S_L)$ and projecting it onto the admissible
matrix velocities results in
\begin{equation}
\violetmath{
\begin{aligned}
\dot{\mathbf a}&=\operatorname{diag}_x F_x(\Psi(S_L)), 
\qquad \qquad
\dot{\mathbf b}=\operatorname{diag} F_h(\Psi(S_L)),\\
\dot{\mathbf c}&=\mathbf f_c(\Psi(S_L)), 
\qquad
(\dot U,\dot A,\dot B)=\mathcal J_{S_L}^{\dagger}\left(\mathcal P_xF_x(\Psi(S_L)),\mathcal P_hF_h(\Psi(S_L))\right).
\end{aligned}}
\label{main:rl:master}
\end{equation}
Here dots denote derivatives with respect to learning time $\varsigma$.
The linear map $\mathcal J_{S_L}$ converts shared-factor velocities
into the associated off-diagonal matrix velocities, subject
to $U^\top\dot U=0$. Its pseudoinverse selects the
minimum-norm solution of the coupled least-squares projection (see
App.~\ref{app:rl:projection}).

\begin{figure}
  \vspace{-1.0em}
    \centering
    \includegraphics[width=0.98\linewidth]{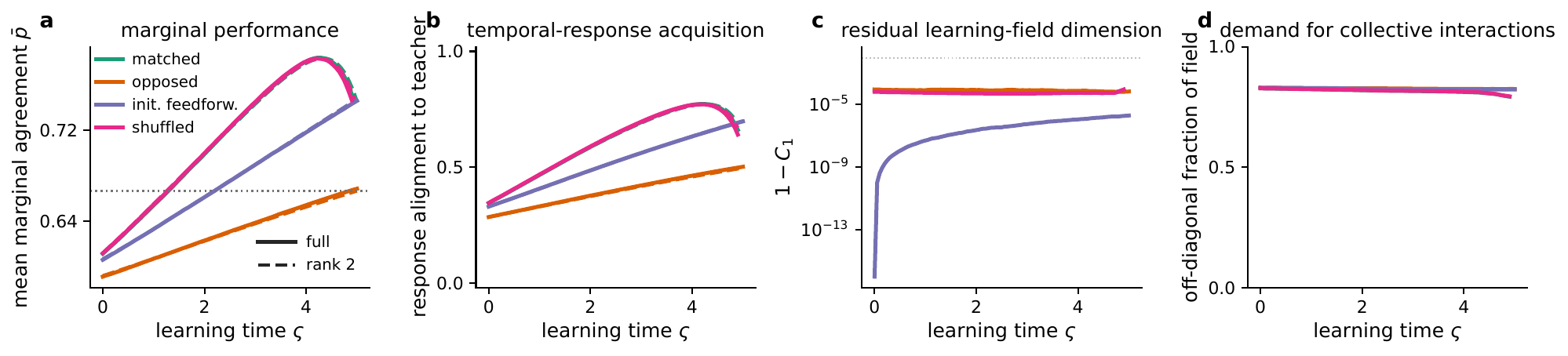}
    \caption{%
    \textbf{Learning is low-dimensional and predominantly collective.}
Learning dynamics for a fixed teacher and four student initializations: matched, opposed, 
initially feedforward, and shuffled recurrence with the same eigenvalues. 
Colors indicate initial weight configurations. 
\textbf{a,} Mean marginal agreement for unrestricted (solid) and rank-two projected (dashed) dynamics. 
The dotted line marks the escape threshold $\bar p=2/3$. \textbf{b,} Finite-horizon input–output 
response alignment with the teacher. 
\textbf{c,} Fraction of matrix-field squared norm outside the leading 
singular direction, $1-C_1$, where $C_1=\sigma_1^2/\sum_j\sigma_j^2$ for $\mathcal F=[F_x~F_h]$. 
\textbf{d,} Fraction of field squared norm in off-diagonal entries.  
    }
\label{fig:low-dim} 
\vspace{-2.0em}
\end{figure}


These equations form an autonomous system, and the
reduced state determines both the episode statistics and
the next learning velocity. They retain the diagonal and
readout components of the population field at the represented
network, while approximating the remaining matrix updates
through the adaptive factors $U$. Notice that at $L=0$,
the equations become diagonal similar to ~\citep{saxe2013exact,williamsdynamics},
however the linearised update does not restrict the dynamics in this diagonal form.
The population-field components decompose into success-dependent trajectory 
moments and an analytically tractable unconditional contribution arising 
from the failure penalty 
(see App.~\ref{app:rl:moments}). Although the current reduced state fully specifies the network, 
evaluating these fields still requires averaging the reward-modulated 
updates over the distribution of within-episode input trajectories. 
In the linear Gaussian setting, we express these expectations
in terms of the response vectors of the reconstructed network
and the resulting joint trajectory statistics.

\vspace{-1.0em}  
\paragraph{Learning observables.}
We evaluate the performance of the network from the response vectors. 
The \textbf{mean decision accuracy} and \textbf{zero-lag response vector alignment} are
\begin{equation}
 \bar p=\frac1T\sum_{t=1}^T \left[\frac12+\frac1\pi\arcsin\!\left(\frac{M_{tt}}{\sqrt{\Lambda_{tt}N_{tt}}}\right)\right],
 \qquad
 \rho_0=\frac{\boldsymbol\varphi_0(\boldsymbol\varphi_0^*)^\top}{\|\boldsymbol\varphi_0\|\,\|\boldsymbol\varphi_0^*\|}.
 \label{main:rl:observables}
\end{equation}
The subscript in $\rho_0$ denotes time-lag within an epsiode, and thus $\rho_0$ quantifies agreement on the current input.
We quantify the \textbf{plateau escape} by the first learning time at which
the mean decision accuracy reaches the fixed threshold
$\bar p_{\mathrm{th}}=2/3$, i.e. 
 $\tau_{\mathrm{esc}} =\inf\left\{\varsigma\geq0: \bar p(\varsigma)\geq\frac23\right\}.$
We apply this criterion both to the full network and reduced
learning trajectories.
We further keep track of the
\textbf{episode-success probability} $P_T=\langle \mathcal I_T\mid\theta \rangle$ as the
expectation of episode success indicator $\mathcal I_T$ (Eq.~\ref{app_eq:lr_reward}), 
which measures the
probability of agreement at every step. Unlike the mean
decision accuracy, $P_T$ depends on correlations between
decisions at different times. Its evaluation, together with
the reward-weighted moments entering the learning field,
therefore requires the joint teacher-student Gaussian trajectory statistics.

\vspace{-1.0em}
\subsection{Trajectory orthant integrals}
\label{main:rl:orthant}

The projected equations defined above describe how the population learning field 
evolves the reduced system state. To evaluate this field at the current network state, 
we must account for the entire output network trajectory, since 
sparse reward requires agreement throughout the entire episode.
 In the joint teacher-student output
trajectory space this event is
$\mathcal A_T=\{z\in\mathbb R^{2T}:z_tz_{T+t}>0\text{ for every }t\}$.
It is a union of $2^T$ orthants, one for each common action sequence. 
Since the joint output trajectory is Gaussian, 
the probability mass of this region gives the episode-success probability.
We denote by $\gamma_\Sigma$ the centered Gaussian
measure with covariance as in Eq.~\ref{main:rl:kernels}, 
and we define~\citep{tallis1961moment} \vspace{-0.90em}
\begin{equation}
 P_T=\int_{\mathcal A_T}\mathrm d\gamma_\Sigma(z),
 \qquad
 \mathbf v_t(\Sigma)=\int_{\mathcal A_T}z\,\operatorname{sgn}(z_t)\,\mathrm d\gamma_\Sigma(z).
 \label{main:rl:orthant_moments}
\end{equation}
The first integral quantifies the \textbf{reward availability}, 
while the second is an unnormalised, action-weighted first moment over 
successful trajectories. The factor $\operatorname{sgn}(z_t)$ comes
 directly from the learning rule and accounts for the sign of the student’s decision at time $t$.
 This prevents contributions from successful trajectories related by a 
 simultaneous teacher-student sign reversal from cancelling, 
 as they would in an ordinary first moment. This quantity therefore captures 
 how successful episodes contribute to the population learning field.

For a scalar student weight $w$, we define the \textbf{output pre-activation derivative} ${e_{t,w}=\partial_w\lambda_t}$ and
 the covariance between the pre-activation-derivative and joint teacher-student trajectory ${C_{t,w}=\operatorname{Cov}(e_{t,w},Z\mid\theta)}$. 
The latter quantifies how changes in the current output induced 
by perturbing the weight $w$ correlate with the full teacher-student trajectory.
We determine both from the current weights before projection.
Joint Gaussianity implies
$\langle e_{t,w}\mid Z,\theta \rangle=C_{t,w}\Sigma^\dagger Z$~\citep{marsaglia1964conditional} and hence the learning
field becomes
\vspace{-1.0em} \begin{equation}
 F_w=\frac1T\sum_{t=1}^T\left[
 (r_1+r_2)C_{t,w}\Sigma^\dagger\mathbf v_t(\Sigma)-r_2\sqrt{\frac2\pi}\frac{(C_{t,w})_t}{\sqrt{\Lambda_{tt}}}
 \right].
 \label{main:rl:gaussian_field}
\end{equation}
The pseudoinverse allows for singular trajectory covariances to occur. Thus we obtain every population-field component
 from $2T$-dimensional trajectory moments and the
cross-covariances $C_{t,w}$ (see App.~\ref{app:rl:moments}).
While the covariance alone suffices to determine reward statistics, the derivatives are
required to determine the weight updates.

When $W_h=W_h^*=0$, the output pairs are uncorrelated across time and
$P_T=\mathfrak p^T$, with ${\mathfrak p=1/2+\arcsin(\rho_0)/\pi}$.
With recurrent connections, the shared input histories generally prevent this factorisation, and
therefore we study in the following
the ensuing persistence of agreement of the output pre-activation. 

\vspace{-1.0em}


\subsection{Persistence of agreement}
\label{main:rl:persistence}
\vspace{-0.80em}
The Gaussian trajectory formulation distinguishes the accuracy of individual
choices from the probability of a fully correct episode. Recurrence affects
both, since it changes the teacher-student correlation at each time and introduces
dependence between agreement events at different times. 
Eq.~\ref{main:rl:orthant_moments} provides the success probability 
for a fixed episode length $T$, but it does not expose 
how this probability changes as longer sequences of correct decisions are required, i.e. for increasing
$T$. 
To isolate this dependence, we fix the network weights and examine 
how the statistics of teacher-student agreement determine the probability 
of success over increasingly long episodes.
Persistence in correlated Gaussian 
processes has a long history in probability theory and statistical 
physics~\citep{slepian1962one, newell1962zero, bray2013persistence}. 
In our setting, the Gaussian process arises from the recurrent dynamics of the student and teacher, 
and persistence corresponds to maintaining agreement between their output signs over time.

\begin{wrapfigure}{r}{0.47\textwidth}
\vspace{-3.210em}
  \centering
  \includegraphics[width=0.95\linewidth]{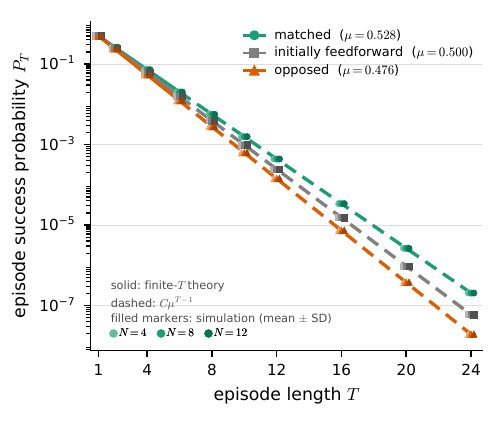}
  \vspace{-0.80em}
  \caption{%
    \textbf{Initial recurrent connectivity determines reward availability.}
    The probability $P_T$ of agreement throughout an episode length $T$,
for a teacher $W_h^\star=0.35I_8$ and three student eight unit networks with initial
recurrent matrices $W_h=b_0I_8$, $b_0=0.35$ (matched), $0$ (initially
feedforward), or $-0.35$ (opposed). Solid curves provite finite-$T$
probabilities obtained from the 
killed transfer operator, while markers indicate means from independent realisations
of networks of $N_h=\{4,8,12\}$ units. Dashed lines identify the analytic prediction of the
asymptotic relation $C\mu^{T-1}$, with $C$ and $\mu$ calculated from the operator,
without fitting the simulated probabilities.  }
  \label{fig:data_collapse}
  \vspace{-3.0em}
\end{wrapfigure}

\textbf{A transfer-operator description.}~The joint teacher-student recurrent state is a Gaussian Markov process. 
Restricting
this process to states with matching output signs defines a killed transition
operator $\mathcal T$~\citep{nardo2005connection,azzimonti2018estimating}. With $\chi$ the agreement indicator and $\pi_1$ the
joint state law after the first input, the success probability is
$\greymath{P_T=\langle\pi_1,\mathcal T^{T-1}\chi\rangle.}$

We formulate the operator on the reachable state space because the shared
inputs can make the Gaussian transition covariance singular. Under stability
and the spectral conditions specified in Appendix~\ref{sec:transfer-operator-mu},
an isolated simple dominant eigenvalue $\mu$ gives \vspace{-0.50em}
\begin{equation}
  \greenmath{
 P_T=C\mu^{T-1}[1+o(1)],\qquad T\to\infty.}
 \label{main:rl:persistence_asymptotic}
\end{equation}
Here $C$ depends on the network configuration. 
Under these conditions, the normalised distribution of surviving 
trajectories approaches a stable long-horizon profile, 
while their total probability mass decreases by a factor $\mu$
 with each additional time step. 
Thus, $\mu$ is the asymptotic conditional probability 
of maintaining agreement for one additional step. 
In the feedforward limit,
$\mu=\mathfrak p$ and $C=\mathfrak p$, recovering $P_T=\mathfrak p^T$. 
At finite episode length, however, the ratio
$P_T/P_{T-1}$ is a conditional agreement probability and should not be conflated with the
asymptotic rate $\mu$.
\vspace{-1.0em}
\paragraph{Weak recurrence.}
To isolate the first effect of recurrent connectivity, we set
$W_h=\epsilon\overline W_h$ and
$W_h^*=\epsilon\overline W_h^*$, keeping input weights and readouts fixed,
with nonzero zero-lag responses and $|\rho_0|<1$.
Simultaneously reversing both recurrent matrices leaves every finite-horizon
agreement probability unchanged, so odd powers of $\epsilon$ vanish.
The leading correction to the success probability is \vspace{-0.60em}
\begin{equation}
  \greenmath{
 P_T=\mathfrak p^T+(T-1)\mathfrak p^{T-2}\mathcal J+O_T(\epsilon^4),
 \qquad \mathfrak p=\frac12+\frac{\arcsin\rho_0}{\pi},}
 \label{main:rl:weak_probability}
\end{equation} 
where we determine $\mathcal J=O(\epsilon^2)$ by the zero-lag and lag-one
response overlaps (Appendix~\ref{app:general_J}). It includes both the
change in same-time student-teacher correlation and the dependence between
adjacent agreement events. The remainder in Eq.~\eqref{main:rl:weak_probability} refers to a fixed episode length
$T$.
When the dominant
rate has a regular weak-recurrence expansion, its quadratic term is
$\mu=\mathfrak p+\mathcal J/\mathfrak p+O(\epsilon^4)$.
\vspace{-1.0em}
\paragraph{The sign of the correction is determined by the temporal responses.}
The correction can have either signs. A special case where the correction can directly be related to the recurrent eigenvalues is
$W_h=\mathbf b I_{N_h}$, $W_h^*=\mathbf b^*I_{N_h}$, and $\rho_0=0$, for which \vspace{-0.60em}
\begin{equation}\vspace{-0.50em}
 \mathcal J=\frac{\mathbf b \mathbf b^*}{\pi^2},\qquad
 \mu=\frac12+\frac{2 \mathbf b \mathbf b^*}{\pi^2}
 +O\!\left((|\mathbf b|+|\mathbf b^*|)^4\right).
 \label{main:rl:homogeneous_sign}
\end{equation}
Small same-sign recurrence increases agreement persistence in this case,


\vspace{-0.80em}
\section{Consequences for learning - Phenomenological predictions}
\label{main:rl:learning_consequences}

\vspace{-0.20em}
The persistence calculation determines how often a given network receives a reward. To relate this probability to the time needed to escape a learning plateau, we must also account for the changes in connectivity produced by successful episodes and how these changes evolve during learning.

\paragraph{Reward availability and conditional progress.}
For a pure success reward setting ($r_2=0$), we define the expected 
update conditional on success
$\greenmath{
  V_T(\theta)=\frac1T\Bigg \langle\sum_{t=1}^T y_t\nabla_\theta\lambda_t\Bigg|\; \mathcal I_T=1,\theta\Bigg \rangle.
  \label{main:rl:conditional_update}} $
The population learning field then factorises as
$F(\theta)=r_1P_T(\theta)V_T(\theta)$ whenever ${P_T>0}$.
At a regular system state, the corresponding projected weight velocity is
$r_1P_T\Pi_{S_L}V_T$, where $\Pi_{S_L}$ denotes the orthogonal projection 
onto admissible weight velocities. 
Thus, the probability of success sets the frequency of learning updates, 
without determinining their direction or the progress they produce. 
When failure is also penalised, an additional term not multiplied by $P_T$ enters the learning field, 
and this factorisation no longer holds.

\begin{wrapfigure}{r}{0.5\columnwidth}
  \vspace{-3.1em}
  \centering
  \includegraphics[width=0.9\linewidth]{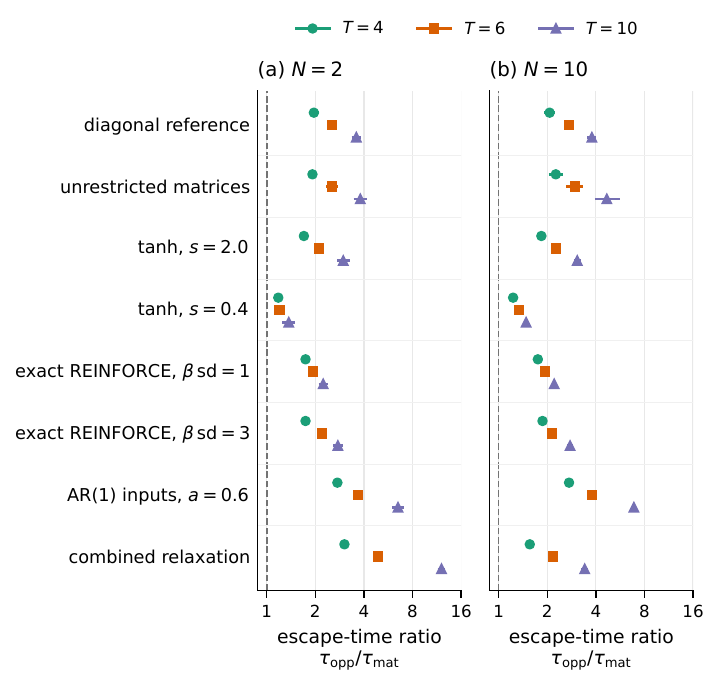}
  \caption{
  \textbf{Robustness of the matched–opposed escape-time asymmetry.}
  Ratio of opposed to matched escape times, 
  \(\tau_{\mathrm{opp}}/\tau_{\mathrm{mat}}\), 
  for episode lengths \(T=4,6,10\) and network sizes $N_h=2,10$ across successive relaxations of the model assumptions. 
  The matched–opposed asymmetry persists for all considered relaxations. 
  The dashed line indicates equal escape times. The effect size varies across conditions, 
  but remains consistently above unity and is amplified with episode length.
  }
  \label{fig:robustness}
  \vspace{-4.80em}
\end{wrapfigure}

\textbf{Separating reward scarcity from conditional learning.}~For pure success reward setting and $P_T>0$, we introduce the \textbf{rescaled
learning time} $\de \sigma=r_1P_T(\theta)\,\de \varsigma$. The population
dynamics then become $\de \theta/\de \sigma=V_T(\theta)$, with $V_T$
replaced by $\Pi_{S_L}V_T$ for the projected model. At fixed
episode length, this transformation preserves the learning path
while removing the multiplicative effect of reward availability.
If the system reaches the escape threshold at rescaled time $\sigma_e$,
the original escape time is
   $\greymath{ \tau_{\mathrm{esc}} =\frac{1}{r_1}\int_0^{\sigma_e} \frac{\de \sigma}{P_T(\theta(\sigma))}.}$
Thus persistence determines the rate at which the path is
traversed, while the conditional dynamics determine the path
and whether the threshold is reached at the end.

\textbf{Reward-limited plateau scaling.}~We call learning \textbf{reward-limited} when the scarcity of successful
episodes is the dominant source of dependence of the escape time on
episode length.
We assume that the relevant temporal responses and conditional learning progress 
change slowly over the plateau, 
and that the latter permits escape without
introducing a competing exponential dependence on episode length (see App.~\ref{app:dynsys_escape}). 
In this setting, the persistence rate suggests the approximation
$\tau_T\simeq A_T\mu_{\rm pl}^{-(T-1)}.
\label{main:rl:escape_scaling}$
Here, we evaluate $\mu_{\rm pl}$ at the approximately fixed plateau configuration,
 while $A_T$ accounts for the boundary factor $C$, the conditional learning progress, 
 and the criterion used to define plateau escape. 
 Importantly, $A_T$ is different from $C$ in Eq.~\ref{main:rl:persistence_asymptotic}. 

In the weak-recurrence setting,
$-\log(\mu_{\rm pl}/\mathfrak p)=-\mathcal J/\mathfrak p^2+O(\epsilon^4)$.
Differences in response vectors can therefore have an increasingly large effect on 
escape times as the episode length grows, 
provided learning remains reward-limited. 

\textbf{Learning recurrence from a feedforward state.}~Recurrent connectivity can begin to develop even when the student 
is initially feedforward. 
Indeed, at $W_h=0$, the derivatives satisfy
${\nabla_{W_h}\lambda_t=\mathbf c(W_x\mathbf x_{t-1})^\top}$ for $t\geq2$, resulting in
$\small F_h\big|_{W_h=0}=\frac1T\sum_{t=2}^T\mathbf c\Bigg \langle G y_t(W_x\mathbf x_{t-1})^\top\mid\theta
 \Bigg\rangle_{W_h=0}.
\label{main:rl:recurrent_source}$

When the teacher is also feedforward, this field vanishes because successive 
time blocks are independent and the relevant expectations cancel by sign symmetry. 
For a recurrent teacher, however, reward can depend on previous inputs, 
so this cancellation does not necessarily occur.
The resulting update can introduce recurrent connectivity into the student, 
with the reduced model retaining its projection onto the admissible directions. 
This provides a mechanism through which temporal dependence can emerge during learning, 
although it does not guarantee an increase in reward or convergence towards the teacher’s 
recurrent connectivity.

\textbf{Response alignment can accelerate or delay escape.}~The effect of recurrent connectivity on persistence depends on the temporal responses 
of the student and teacher. In particular, the quadratic correction $\mathcal J$ can be 
positive or negative. Within the weak-recurrence regime, its dominant contribution to the 
exponential learning-time rate is
$-\log(\mu_{\rm pl}/\mathfrak p)
=-\mathcal J/\mathfrak p^2+o(\epsilon^2)$, where $\mathfrak p$
is the feedforward agreement probability at the same lag-zero
response alignment.

This dependence can be seen explicitly in the homogeneous reference networks
$W_h=\mathbf b I_{N_h}$, ${W_h^*=\mathbf b^*I_{N_h}}$, with $\rho_0=0$, for which
$\mathcal J=\mathbf b \mathbf b^*/\pi^2$. When recurrent connectivity is weak, matching signs increase persistence,
 whereas opposite signs decrease it. Under the reward-limited approximation, 
 these changes favour shorter and longer learning plateaus, respectively.





\vspace{-2.0em}

\section{Results}\label{sec:results}
\vspace{-1.0em}


To assess how many interaction directions are needed to capture 
learning within the projected shared-subspace model, we compared projected models of 
increasing rank $L$ with the unrestricted full population dynamics. 
The diagonal model corresponds to $L=0$, while $L=1,2$
introduce additional directions for off-diagonal interactions. 
We assessed these approximations by measuring the learning field left 
outside the projected tangent space, the error in the input–output 
impulse responses, and the ratio of plateau-escape times between 
opposed and matched recurrent connectivities. In the $N_h=4$ and $N_h=8$ networks 
considered here, the diagonal model cannot capture most of the learning 
field outside its admissible directions and fails to escape 
the plateau from the selected initial conditions. 
Remarkably, introducing a single shared factor is already sufficient to 
capture most of the correction relevant for learning, 
reproducing the escape-time ratio of the full network within 
approximately $1\%$. Adding a second factor further improves 
the approximation of both the learning field and the impulse responses, 
but has little effect on the predicted escape-time 
ratio (Fig.~\ref{fig:hierarchy}). These results suggest that, 
in the regimes studied here, the main deviations from diagonal learning 
are concentrated along a small number of collective directions, 
although the number of directions required may differ in other settings and more realistic learning scenarios.


We next asked whether the accuracy of the projected models reflects a low-dimensional structure 
of the learning dynamics themselves, rather than simply providing a good approximation of the learned weights. 
To isolate the role of temporal alignment, we kept the teacher fixed and considered four different student 
initialisations: matched recurrence, sign-reversed recurrence, no initial recurrence, 
and a shuffled assignment of the same recurrent eigenvalues across recurrent coordinates (see details in App.~\ref{app:functional_valiadation}). 
The last condition preserves 
the recurrent spectrum but changes how its modes align with task-relevant directions.
Across all four conditions, the rank-two projected dynamics closely reproduced the 
unrestricted network in terms of marginal agreement (Fig.~\ref{fig:low-dim}a.), 
episode-success probability (Fig.~\ref{fig:app_mechanism}a.), 
and finite-horizon input–output response alignment (Fig.~\ref{fig:low-dim}b.). 
To understand why such a low-dimensional representation is sufficient, 
we examined the structure of the population learning field. Writing the joint matrix field as
${\mathcal F=[F_x\;F_h]}$, we characterised the fraction of the 
squared Frobenius norm of the instantaneous learning field 
captured by its first \(L\) singular directions,
$C_L=\frac{\sum_{\ell=1}^{L}\sigma_\ell^2(\mathcal F)}
{\sum_j\sigma_j^2(\mathcal F)},$ and
 found that a single singular direction accounts for nearly all of its squared norm throughout 
learning, across all four initialisations (Fig.~\ref{fig:low-dim}c.). 
Yet, approximately $80\%$ of this squared norm lies in 
off-diagonal entries (Fig.~\ref{fig:low-dim}d.). The failure of the diagonal approximation 
therefore does not reflect a 
need for \emph{many} independent learning directions. Instead, learning is dominated by a 
collective update that lies largely outside the diagonal subspace.

Consistent with this picture, the rank-two projection leaves only a small residual, 
and the reduced and unrestricted networks follow closely similar functional trajectories. 
This remains true even when the student starts without recurrence or with sign-reversed or 
shuffled recurrent connectivity. Together, these results suggest that learning beyond the 
diagonal approximation is largely low-dimensional, but fundamentally collective: 
a few shared directions capture changes in connectivity 
that cannot be described by independently adjusting diagonal coefficients.

Learning plateaus can arise either because rewards are rare or because successful episodes produce only small changes towards the task. 
To separate these effects, we studied an eight-neuron network 
using the rescaled learning time $\sigma$ (App.~\ref{app:dynsys_clock}).
For pure success reward, this rescaling removes the multiplicative 
effect of reward 
frequency, while preserving the dynamics conditioned on success. 
For each configuration, the strong dependence of 
final-decision accuracy $p_T$ on episode length largely disappears 
in the rescaled time 
(Fig.\ref{fig:dynsys_main}a,b). Thus, longer episodes slow 
learning primarily by making successful updates rarer, 
rather than by reducing the progress made following each success. 
However, matched and opposed recurrence still reach the same performance 
threshold at different rescaled times, showing that the initial 
configuration also influences the conditional learning progress. 
Together, these results support a reward-limited interpretation 
of the plateaus in this example, while also showing
that the initial configuration further affects the progress produced
by successful episodes.

We next examined (Fig.~\ref{fig:robustness}) whether the difference in escape times 
between matched and opposed recurrence persists when the assumptions 
of the theory are relaxed. We considered full network learning trajectories recurrent connectivity, 
networks with nonlinear activation functions (tanh), 
with sampled logistic actions, networks learning exact REINFORCE updates, 
and networks with temporally correlated inputs. 
In all tested settings, escape times remained longer for opposed than for matched 
recurrence, although the magnitude of the difference depended 
on the setting and task horizon. These results suggest that the 
qualitative ordering extends beyond the assumptions of the analytical model, 
at least in the configurations we examined. For more details on the examined settings
and additional results see App.~\ref{app:robustness_numerics}.

\vspace{-1.3em}

\section{Discussion}
\vspace{-1.0em}
We developed a theory of sparse-reward learning for linear recurrent networks evolving under
a linearised variant of REINFORCE updates, by combining a description of network activity with a 
reduced description of how connectivity 
evolves during learning. By expressing the student and teacher trajectories in terms of their response vectors, we obtained their joint Gaussian statistics. 
The structure of the weight updates suggested a connectivity representation in which input and 
recurrent interactions share a set of adaptive factors. Projecting the learning dynamics 
onto this reduced representation then yielded a closed system of equations for the reduced variables, 
whose agreement with the full learning dynamics we tested explicitly. We called this reduced model 
the \textbf{projected shared-subspace model}.

Within this studied framework, we found that recurrence influences reward in two ways,
 by shaping the agreement between student and teacher at a given time, 
 and by introducing correlations between decisions across time steps. We characterised 
 the persistence of these correlations through a transfer operator at fixed network connectivity, 
 while the learning dynamics also depended on how the outputs changed with the network weights. 
 The considered quadratic correction can either increase or decrease persistence, 
 depending on the network configuration. 
We established the relative persistence of matched and opposed configurations
 analytically for specific families of responses. 
 Relating this persistence to escape from learning plateaus required further assumptions, 
 in particular that learning is reward-limited 
 and that the conditional updates and non-exponential contributions remain controlled.
 
 \textbf{Limitations.}~Our analysis relied on linear recurrent dynamics driven by 
 independent Gaussian observations, 
 with no interaction from actions to subsequent inputs. This isolates the effect of recurrent temporal filtering on sparse reward, but excludes correlated sensory streams and genuine closed-loop RL.
 Actions are binary and generated by a deterministic hard-sign policy, for which we analyze a linearized reward-modulated surrogate rather than exact stochastic-policy REINFORCE, 
and the reduced connectivity provides an approximation to the full learning dynamics rather than an invariant description of them. The stationary analysis of persistence further requires stability of the reachable dynamics and suitable spectral conditions. 
Finally, the weak-recurrence expansions are valid only within their perturbative 
regime and do not necessarily remain accurate at long time horizons or when output 
correlations become degenerate. 
These theoretical limitations are different from pure numerical finite-step and sampling errors that may arise in 
the numerical implementation of the framework,
but point to natural extensions suitable for future work. For instance, correlated observations could be incorporated through structured Gaussian input processes or Gaussian-equivalence arguments~\citep{goldt2022gaussian}.

\newpage

\section*{Acknowledgements}
The author is grateful to the anonymous reviewers and area chair for their thoughtful and constructive feedback, which helped strengthen 
the theoretical analysis and improved the presentation of the manuscript.

Implementations for reproducing the numerical experiments of the paper can be found here: \href{https://github.com/dimitra-maoutsa/RL-RNN}{https://github.com/dimitra-maoutsa/RL-RNN}.

\bibliography{bibliogra}
\bibliographystyle{plainnat}

\newpage
\appendix

\appendix

\input{appendix}


\newpage
\input{checklist.tex}

\end{document}

%% file: appendix.tex
\renewcommand{\appendixpagename}{\Large\bf{Appendix}}
\begin{center}  
\appendixpagename
\end{center}
\startcontents[sections]
\printcontents[sections]{l}{1}{\setcounter{tocdepth}{3}}

\renewcommand{\thefigure}{S\arabic{figure}}
\setcounter{figure}{0}

\vspace{2.0em}

\begin{center}
\begin{tikzpicture}
\node (A) at (0,0) {};
\node (B) at (4,0) {};
\path (A.center) to [ornament=84,
options/.append style={yshift=10pt}] (B.center);
\end{tikzpicture}
\end{center}


\section{Additional numerical experiments}

We provide additional comparisons of the projected shared-subspace and unrestricted learning
dynamics, tests of the temporal-alignment effect under changes to the model,
and a delayed-cue task requiring memory. We also evaluate the Gaussian
support and finite-horizon survival statistics that enter the
transfer-operator description. Throughout this section, $N=N_h$ denotes the
size of the recurrent network and $T$ the episode length. We write
$R_\tau=\tau_{\mathrm{opp}}/\tau_{\mathrm{mat}}$ for the
opposed-to-matched escape-time ratio.

\subsection{Accuracy of the reduced connectivity description}
\label{app:reduced_model_numerics}

\paragraph{Dependence on the retained rank.}

Table~\ref{tab:rank_hierarchy} compares the projected shared-subspace model with one- and
two-rank interactions against the full network dynamics at $T=4$ and initial
zero-lag alignment $\rho_0=0.35$, for $N_h=4$ and $N_h=8$.
 
The projection residual $\epsilon_{\mathrm{proj}}$ quantifies 
the fraction of the full learning vector field
that lies outside the tangent space of the rank-$L$ manifold, while the
response vector error quantifies the discrepancy in the task-relevant
input-output dynamics. They are computed as
\begin{equation}
    \epsilon_{\mathrm{proj}}
    = \frac{\left\|\dot{\theta} - \Pi_{T_\theta}\dot{W}\right\|_2}
    {\left\|\dot{W}\right\|_2},
    \qquad
    \epsilon_{\mathrm{VR}}
    = \left(
    \frac{\sum_{k=0}^{T-1}\left| \boldsymbol\varphi_k-\hat{ \boldsymbol\varphi}_k\right|^2}
    {\sum_{k=0}^{T-1}\left| \boldsymbol\varphi_k\right|^2}
    \right)^{1/2},
\end{equation}
where the norms are Frobenius norms and
$\boldsymbol\varphi_k = W_y W_h^k W_x$ is the response vector, 
and $\Pi_{T_\theta}$ denotes the projection
operator.
This analysis complements the
comparison of escape times by testing the learning field and temporal
response directly.

In the considered settings, the zero-rank projected shared-subspace (diagonal) model has no observed escape, while
the one- and two-rank models reproduce the full network escape-time
ratio very closely. 
Increasing the retained rank reduces also the projection residual and
the largest response vector error for each considered network.

\begin{figure}
  \vspace{-1.0em}
    \centering
    \includegraphics[width=0.98\linewidth]{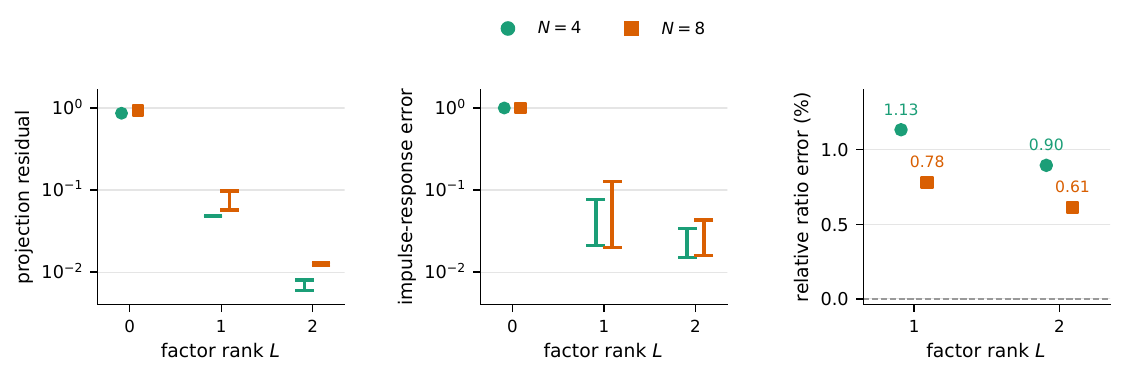}
    \caption{%
    \textbf{A small number of collective directions captures the 
    full learning dynamics.}
    Accuracy of the projected shared-subspace model for $T=4$, initial alignment $\rho_0=0.35$, 
    and network sizes $N_h=4$ and $N_h=8$. The diagonal model ($L=0$) misses much of the population 
    learning field and fails to escape the plateau from the selected initial conditions. 
    Adding a single shared factor substantially reduces the projection residual and response vector error, 
    while reproducing the unrestricted opposed-to-matched escape-time ratio within approximately $1\%$. 
    Rank two further improves the learning-field and temporal-response approximations, with little change 
    in the escape-time ratio. Reported error ranges span matched and opposed conditions and are not 
    confidence intervals. These results establish the accuracy of the reduced hierarchy in the tested 
    configurations.
    }
    \label{fig:hierarchy}
  \end{figure}

 \input{rebuttal_tables/table_rank_hierarchy.tex}


  \begin{figure}
    \vspace{-1.0em}
      \centering
      \includegraphics[width=0.80\linewidth]{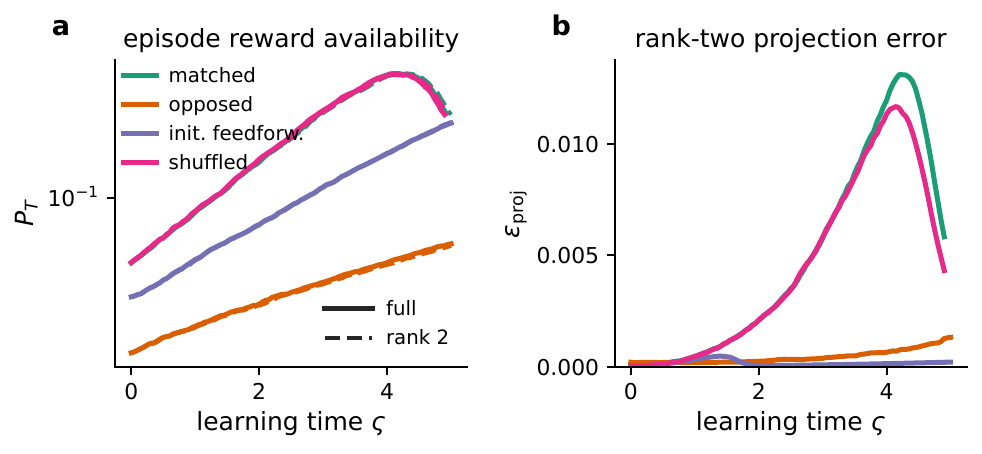}
      \caption{%
      \textbf{Validation of projected dynamics across initialisations.}
  The teacher and four student initialisations 
  are as in Fig.~\ref{fig:low-dim}, with colours 
  indicating matched, opposed, initially feedforward, and shuffled 
  recurrence. \textbf{a,} Episode-success probability $P_T$ during 
  learning for unrestricted (solid) and rank-two projected (dashed)
   dynamics, showing close agreement across initialisations. 
   \textbf{b,} Relative projection residual $\epsilon_{\rm proj}$ of
    the population learning field onto the rank-two projected shared-subspace model's tangent space, 
    evaluated along the projected trajectories. 
    The small residual indicates that the reduced representation captures the dominant
   instantaneous learning directions across the tested conditions.
      }
      \label{fig:app_mechanism}
    \end{figure}

        
\paragraph{Agreement of behavioral trajectories.}
        
 We compare three observables along learning. At learning time $\varsigma$,
         $A_t=\{y_t=y_t^\ast\}$ denotes teacher-student agreement at episode
        time $t$, with the weights $\theta(\varsigma)$ held fixed during the episode.
        The \textbf{mean marginal agreement} and \textbf{episode-success probability} are
        \begin{equation}
            \bar p(\varsigma) =\frac{1}{T}\sum_{t=1}^{T}  \Pr\!\left(A_t\mid\theta(\varsigma)\right),
            \qquad
            P_T(\varsigma)  =\Pr\!\left(\bigcap_{t=1}^{T} A_t  \,\middle|\,\theta(\varsigma)\right).
            \label{eq:additional_behavioral_observables}
        \end{equation}
        We further additionally evaluate the finite-horizon conditional survival probability
        \begin{equation}
            \mu_T^{\mathrm{cond}}(\varsigma)  =\frac{P_T(\varsigma)}{P_{T-1}(\varsigma)},
            \qquad
             T\geq2,\quad P_{T-1}(\varsigma)>0.
            \label{eq:additional_conditional_survival}
        \end{equation}
 Both probabilities in this ratio use the same weights and episode
        initialisation, $P_{T-1}$ identifies agreement over the first $T-1$ steps.
        Thereby $\mu_T^{\mathrm{cond}}$ measures the survival of the final step
        \emph{conditional} on agreement at all preceding steps. This is a finite-horizon
        observable and should not be conflated with the asymptotic persistence eigenvalue.
        
        Table~\ref{tab:behavioral_rmse} presents the trajectory root-mean-square
        errors (RMSEs) between the $L=2$ projected shared-subspace model and full network learning
        at initial $\rho_0=0.4$, using eight seeds per setting.
        The largest episode-success RMSE among the $T=4$ comparisons is $0.016$.
        The error is larger in several $T=6$ comparisons, most clearly for the
        $N_h=4$ FF condition, where the $P_T$ RMSE is $0.32$ with a $95\%$
        confidence interval of $[0.12,0.678]$.

 \input{rebuttal_tables/table_behavioral_rmse.tex}

        Table~\ref{tab:behavioral_correlations} provides the Pearson correlations
        for the same trajectory comparisons. Correlation quantifies the similarity
        in temporal variation and thereby complements the RMSE, which is sensitive to
        differences in absolute values. The weakest correlation, $0.827$, occurs
        for $P_T$ in the $N_h=4$, $T=6$ FF condition, consistent with the larger
        error in Table~\ref{tab:behavioral_rmse}.

\input{rebuttal_tables/table_behavioral_correlations.tex}

\subsection{Functional and structural validation of the projected shared-subspace dynamics}
\label{app:functional_valiadation}

\begin{figure}[t]
  \centering
  \includegraphics[width=0.75\textwidth]{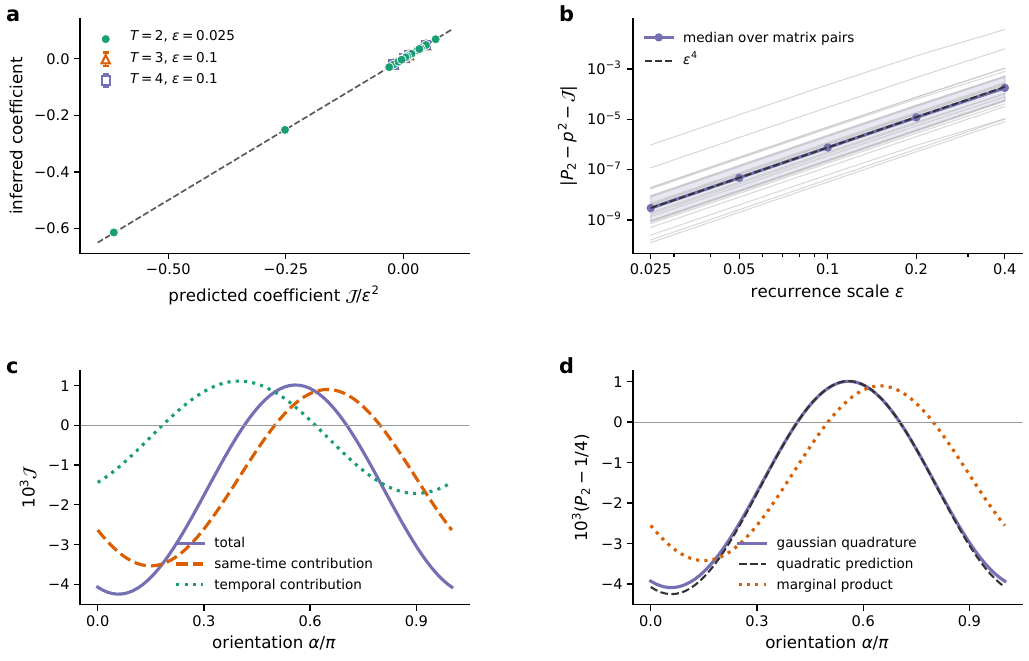}
  \caption{\textbf{The quadratic correction.}
  \textbf{a}, Predicted coefficient $\mathcal J/\epsilon^2$ against the
  inferred coefficient
  $(P_T-\mathfrak p^T)/[(T-1)\mathfrak p^{T-2}\epsilon^2]$.
   \textbf{b}, The two-step residual scales as $\epsilon^4$ in the
  weak-recurrence setting. Thin lines are individual matrix pairs, while the thick
  line and shading indicate the median and interquartile range across pairs. 
  \textbf{c}, Decomposition of $\mathcal J$ into
  same-time and temporal contributions as a nonsymmetric recurrence is rotated
  relative to fixed input and readout maps. The eigenvalues, singular values,
  norms, and commutator nonnormality remain fixed.
  \textbf{d}, Exact two-step survival correction, its quadratic prediction,
  and the correction predicted from marginal accuracies alone. }
  \label{fig:validation_response_geometry}
  \end{figure}

We compared the projected and full network dynamics to assess 
both how accurately the reduced model captures learning and 
whether a low-dimensional representation is sufficient. 
We first examined whether the two systems develop similar behavioural 
performance and finite-horizon input–output responses. 
We then studied the structure of the population learning field, 
asking whether it is dominated by a few collective matrix directions 
and whether these directions 
lie outside the diagonal subspace.

The four functional and structural quantities presented in
Fig.~\ref{fig:low-dim} and
Fig.~\ref{fig:app_mechanism} allow us to distinguish 
how closely the networks behave from how accurately 
the reduced model captures the underlying learning field.

\paragraph{Numerical setting and initialisations.}

For the comparisons in Figs.~\ref{fig:low-dim}
and~\ref{fig:app_mechanism}, we kept the recurrent teacher fixed and vary the initial 
recurrent connectivity of the student with the following
characteristics
 $$ N_h=N_x=8,\qquad T=6,\qquad L=2,\qquad
    \rho_0(0)=0.35.$$
We considered a pure success reward setting , with $r_1=1$ and $r_2=0$. 
Here, $\rho_0(0)$ denotes the initial zero-lag response alignment.

We considered four student initialisations:
\begin{enumerate}
    \item \textbf{matched}: the student and teacher recurrent coefficients
    initially coincide
    \item \textbf{opposed}: the signs of the student recurrent coefficients
    are reversed relative to the teacher
    \item \textbf{initially feedforward}: the student recurrent matrix is
    initialised at zero while the teacher remains recurrent
    \item \textbf{shuffled}: the student retains the same recurrent
    eigenvalue multiset as in the matched condition, but the coefficients are
    permuted across recurrent coordinates.
\end{enumerate}

The shuffled condition preserves the recurrent eigenvalues,
 but changes their alignment with task-relevant input and readout directions. 
 Across conditions, the teacher, input and readout initialisation, 
and initial zero-lag response alignment remain fixed.

Here use the terms "matched" and "opposed" to describe the student recurrent
coefficients at initialisation, in a spectrally aligned diagonal
coordinate basis with the teacher. In the opposed condition, we
reverse the matched student's recurrent matrix, while
keeping its input weights and readout fixed. Consequently,
$$\boldsymbol \varphi_k^{\mathrm{opp}}(0) = (-1)^k \boldsymbol \varphi_k^{\mathrm{mat}}(0),
\qquad k\geq 0.$$

Thereby, the initiliasations for the matched and opposed cases have
equal response vector magnitudes at every time lag, but opposite
odd-lag response vectors.

For each initialisation, we evolved the full network dynamics and 
the projected $L=2$ model independently, starting from the same connectivity. 
The projected dynamics were therefore not fitted to the unrestricted 
trajectory during learning. Colours identify the four initialisations, 
while solid and dashed lines show the full and projected dynamics, 
respectively.

\paragraph{Mean marginal agreement.}

At a fixed learning time \(\varsigma\), the weights are constant during
an episode. We denote agreement between student and teacher at episode time
$t$ by
$$ A_t=\{y_t=y_t^\ast\}.$$

The student and teacher pre-activations are jointly Gaussian, with
same-time correlation
   $$ \rho_t(\varsigma) = \frac{M_{tt}(\varsigma)} {\sqrt{\Lambda_{tt}(\varsigma)N_{tt}(\varsigma)}}.$$
The marginal probability of sign agreement is therefore
\begin{equation}
    \mathfrak p_t(\varsigma) = \Pr(A_t\mid\theta(\varsigma)) = \frac{1}{2} +\frac{1}{\pi}\arcsin \rho_t(\varsigma),
    \label{eq:diagnostic_marginal_agreement}
\end{equation}
and the mean marginal agreement is
\begin{equation}
    \bar p(\varsigma) = \frac{1}{T}\sum_{t=1}^{T}\mathfrak p_t(\varsigma).
    \label{eq:diagnostic_mean_agreement}
\end{equation}

This observable quantifies average decision accuracy within an episode and
defines the plateau-escape criterion used in the main text,
    $$\tau_{\rm esc} =\inf\left\{ \varsigma:\bar p(\varsigma)\geq \frac{2}{3}  \right\}.$$

Agreement of the unrestricted and projected trajectories in
$\bar p$ therefore tests whether the reduction reproduces the behavioral
quantity used to define escape from the sparse-reward plateau.

For the final figure, we evaluate Eq.~\ref{eq:diagnostic_mean_agreement}
from the Gaussian response covariance for both models. A direct Monte Carlo
estimate from an independent evaluation batch gives an additional
consistency check for the unrestricted simulation.

\paragraph{Episode-success probability.}
The mean marginal agreement does not directly determine the probability of obtaining a
reward, because the network's recurrent dynamics correlate agreement events at different
episode time steps. The episode-success probability is
\begin{equation}
    P_T(\varsigma) = \Pr\left(  \bigcap_{t=1}^{T}A_t \,\middle|\,  \theta(\varsigma) \right)
    =  \int_{\mathcal A_T}  \de \gamma_{\Sigma(\varsigma)}(z),
    \label{eq:diagnostic_episode_success}
\end{equation}
where
   $$ \mathcal A_T  = \left\{  z\in\mathbb R^{2T}:  z_tz_{T+t}>0,\quad t=1,\ldots,T \right\}$$
is the union of the teacher-student agreement orthants, and
$\gamma_{\Sigma(\varsigma)}$ is the centered Gaussian measure determined
by the current response kernels.

Numerically, $P_T$ is evaluated from the $2T$-dimensional Gaussian
trajectory distribution using a fixed set of antithetically paired Sobol
points. The same quasi-random points are reused across learning times within
each run, reducing numerical fluctuations when comparing consecutive
network states.

While $\bar p$ measures the accuracy of individual decisions, $P_T$
measures trajectory-level reward availability. Agreement between the
unrestricted and projected curves in $P_T$ therefore tests whether the
reduced dynamics reproduce the temporal correlations that govern sparse
reward, rather than only marginal performance.

\paragraph{Finite-horizon temporal-response alignment.}

Behavioral agreement alone does not imply that two networks implement the
same temporal input--output transformation. We therefore compare the full
finite-horizon response kernels. For the student and teacher,
 $$\boldsymbol\varphi_k=\mathbf c^\top W_h^kW_x,
    \qquad
\boldsymbol\varphi_k^\ast=(\mathbf c^\ast)^\top(W_h^\ast)^kW_x^\ast,
    \qquad
0\leq k<T.$$

We collect these response vectors into the weighted matrices
\begin{equation}
    \mathcal R_T  =\begin{pmatrix}
                     \sqrt{T}\, \boldsymbol\varphi_0\\
                     \sqrt{T-1}\, \boldsymbol\varphi_1\\
                     \vdots\\
                      \boldsymbol\varphi_{T-1}
                   \end{pmatrix},
    \qquad
    \mathcal R_T^\ast = \begin{pmatrix}
                            \sqrt{T}\, \boldsymbol\varphi_0^\ast\\
                            \sqrt{T-1}\, \boldsymbol\varphi_1^\ast\\
                            \vdots\\
                            \boldsymbol\varphi_{T-1}^\ast
                        \end{pmatrix}.
    \label{eq:diagnostic_response_matrices}
\end{equation}
The factor $T-k$ accounts for the number of input-output pairs at lag
$k$ within an episode of length $T$. In particular,
 $$ \|\mathcal R_T\|_F^2 = \sum_{k=0}^{T-1}(T-k)\| \boldsymbol\varphi_k\|^2$$
is the total finite-horizon response energy under independent unit-variance
inputs.

We define the temporal-response alignment by the normalised Frobenius
overlap
\begin{equation}
    \rho_{\rm resp}^{(T)}(\varsigma)  =  \frac{ \left\langle  \mathcal R_T(\varsigma), \mathcal R_T^\ast \right\rangle_F
    }{ \|\mathcal R_T(\varsigma)\|_F  \|\mathcal R_T^\ast\|_F  }.
    \label{eq:diagnostic_response_alignment}
\end{equation}
This quantity lies in $[-1,1]$ and is invariant under a common positive
rescaling of the student response. It measures similarity of the
finite-horizon input--output transformation, rather than similarity of the
recurrent matrices or their eigenvalues. Increasing
$\rho_{\rm resp}^{(T)}$ therefore indicates acquisition of the teacher's
task-relevant temporal response. Agreement of the unrestricted and
projected curves shows that the reduced dynamics reproduce this functional
change, rather than merely matching marginal accuracy.

\paragraph{Dimension of the instantaneous matrix learning field.}

To determine whether the success of the projected model reflects a
low-dimensional organisation of learning itself, we evaluate the
unrestricted population field at the current projected state
$\theta=\Psi(S_L)$. We horizontally concatenate its input and recurrent
matrix components,
\begin{equation}
    \mathcal F(\varsigma) = \begin{bmatrix}
                                F_x(\Psi(S_L(\varsigma))) &
                                F_h(\Psi(S_L(\varsigma)))
                            \end{bmatrix}.
    \label{eq:diagnostic_joint_field}
\end{equation}

Concatenating the two learning fields horizontally reveals 
the receiving directions shared by the input and recurrent updates, 
as captured by the left singular vectors. 
This motivates the shared-factor representation, 
although these directions do not necessarily coincide with the columns of $U$.
To assess how well the evolving factors 
represent the learning field we employ the tangent-space projection residual.

We consider
$$ \sigma_1(\varsigma)\geq  \sigma_2(\varsigma)\geq\cdots $$
be the singular values of $\mathcal F(\varsigma)$. We define the cumulative
field energy captured by the first \(L\) singular directions as
\begin{equation}
    C_L(\varsigma) = \frac{ \sum_{\ell=1}^{L}\sigma_\ell^2(\varsigma) }{  \sum_j\sigma_j^2(\varsigma) }.
    \label{eq:diagnostic_cumulative_field_energy}
\end{equation}
Since
$$ \sum_j\sigma_j^2=\|\mathcal F\|_F^2,$$
$C_L$ is the fraction of the squared matrix-field norm captured by its
best rank-$L$ approximation.

In the main text we show that
$$ 1-C_1 =  \frac{  \sum_{j\geq2}\sigma_j^2 }{  \sum_j\sigma_j^2  },$$
the fraction of matrix-field energy not accounted for by the leading shared
direction. This is a property of the instantaneous learning field. It is
not the rank of the connectivity matrix, the rank of the accumulated
weight change, or the dimension of the neural activity.

When $C_1\simeq1$, the input and recurrent learning fields 
are dominated by a single receiving direction $\mathbf u_1$:
$$F_x\simeq \mathbf u_1 \mathbf v_x^\top,\qquad F_h\simeq \mathbf u_1 \mathbf v_h^\top.$$
For a nonzero leading singular value, this direction lies in the backward-readout subspace
$$\mathcal K_T=\operatorname{span}\{\mathbf c,W_h^\top \mathbf c,\ldots,(W_h^\top)^{T-1}\mathbf c\},$$
but is not necessarily aligned with the readout $c$. Alignment occurs in special cases, including $W_h=0$ and $W_h=bI$. The small values of $1-C_1$ observed across the four initialisations thus show that, along the projected trajectories, 
a single shared receiving direction captures most of the matrix learning field.

\paragraph{Fraction of the learning field outside the diagonal component.}

Low dimensionality does not by itself explain why the diagonal model fails, since in principle
a rank-one field could still lie entirely inside the diagonal subspace. However,
this would refer to a degenerate case where the rank-one component
would have only one nonzero entry. Since the left factor in our setting
is the readout vector $\mathbf c=W_y$, this would correspond to a network configuration
where the output is connected through the readout only to a single recurrent
neuron. To probe further the failure of the purely diagonal connectivty model, we
quantify how much of the instantaneous matrix field belongs to the
off-diagonal part.

We consider the projection operator $\mathcal P_x$ that removes the selected direct input entries 
and  $\mathcal P_h$ removes
the recurrent diagonal, as in the structured connectivity representation.
We introduce a quantity to characterise the structure of the
\textbf{instantaneous population field}
\begin{equation}
    \chi_{\rm off}(\varsigma) = \frac{  \|\mathcal P_xF_x(\Psi(S_L))\|_F^2 +  \|\mathcal P_hF_h(\Psi(S_L))\|_F^2
    }{ \|F_x(\Psi(S_L))\|_F^2  +  \|F_h(\Psi(S_L))\|_F^2 }.
    \label{eq:diagnostic_offdiag_fraction}
\end{equation}
For the square input matrices used in these experiments, $\mathcal P_x$ and
$\mathcal P_h$ simply remove the corresponding matrix diagonals.

The quantity $\chi_{\rm off}$ lies between zero and one, and 
    $\chi_{\rm off}=0$
corresponds to a purely diagonal matrix update, while large values
indicate that learning predominantly requires interactions between
different coordinates. This should not be conflated 
with the fraction of the learned
connectivity that is off diagonal.

The two field evaluations answer complementary questions,
   $ C_1$ reflects how many
  shared directions are required to learn the task imposed by the teacher,
and $ \chi_{\rm off}$ identifies whether 
the dominant  population field lies inside the diagonal subspace.

The combination of the two
    $$C_1\simeq1, \qquad  \chi_{\rm off}\gg0$$
therefore indicates that learning is low-dimensional. 
The diagonal approximation fails because the dominant update is 
collective and lies largely outside the diagonal subspace.

\paragraph{Tangent-space projection residual.}

To demonstrate that the low-dimensional evolving learning field can be accurately captured by the
proposed reduced model, we measure the residual obtained by projecting 
the population field onto the tangent space of the rank $L=2$ model.

At a reduced state $S_L=(a,b,c,U,A,B)$, the admissible matrix velocities
are
$$ \dot W_x^{(L)}  = D_x(\dot a)  + \mathcal P_x\left( \dot U A^\top+U\dot A^\top \right),$$
$$\dot W_h^{(L)} = \operatorname{Diag}(\dot b) + \mathcal P_h\left( \dot U B^\top+U\dot B^\top  \right).$$

We choose the factor velocities from the coupled least-squares projection.
We define the matrix residuals
\begin{equation}
    E_x = F_x-\dot W_x^{(L)}, \qquad E_h = F_h-\dot W_h^{(L)},
    \label{eq:diagnostic_projection_residuals}
\end{equation}
evaluated at $\theta=\Psi(S_L)$, and illustrate the relative matrix-field
residual
\begin{equation}
    \epsilon_{\rm proj}  = \frac{  \left( \|E_x\|_F^2+\|E_h\|_F^2  \right)^{1/2}  }{
        \left(  \|F_x\|_F^2+\|F_h\|_F^2  \right)^{1/2} }.
    \label{eq:diagnostic_projection_error}
\end{equation}
The readout velocity is not included in this normalisation because
$\mathbf {\dot c}=\mathbf f_c$ is represented exactly and contributes no projection
residual.

While $C_1$ measures how strongly the matrix learning field 
concentrates along a single direction, independently of the chosen factorisation, 
$\epsilon_{\mathrm{proj}}$ quantifies how accurately 
the reduced model captures the field at the current state. 
A small projection residual indicates that the projected 
and unrestricted velocities are locally close. 
Comparing their independently evolved trajectories then tests whether this agreement 
persists throughout learning. Together, these results support the reduced description 
in the configurations studied.

\subsection{Escape-time ratios in the full and projected shared-subspace models}
        \label{app:escape_ratio_comparison}
        
        Table~\ref{tab:escape_ratio_ci} demonstrates a separate comparison at $T=4$
        and initial zero-lag teacher-student response alignment $\rho_0\in\{0.3,0.4\}$. 
        The full and projected shared-subspace models give
         point estimates of the opposed-to-matched escape-time ratio in
        all four settings. The  ratio of the projected shared-subspace estimate to the
        full estimate (which should optimally be $1$) ranges from $0.998$ to $1.02$, which indicates that the two models 
        result in nearly equal escape times for all settings. 
        
        The finite escape-time summaries must be read together with the observed
        crossing fractions. All matched runs crossed the threshold. For the
        opposed initial condition, the crossing fractions were $5/8$, $5/8$, $5/8$, and
        $7/8$ for $(N_h,\rho_0)=(4,0.3),(4,0.4),(8,0.3),(8,0.4)$, respectively,
        in both models.

\input{rebuttal_tables/table_escape_ratio_ci.tex}

\subsection{Initial teacher-student response-vector alignment}
 
\begin{figure}[t!]
  \centering
  \includegraphics[width=\linewidth]{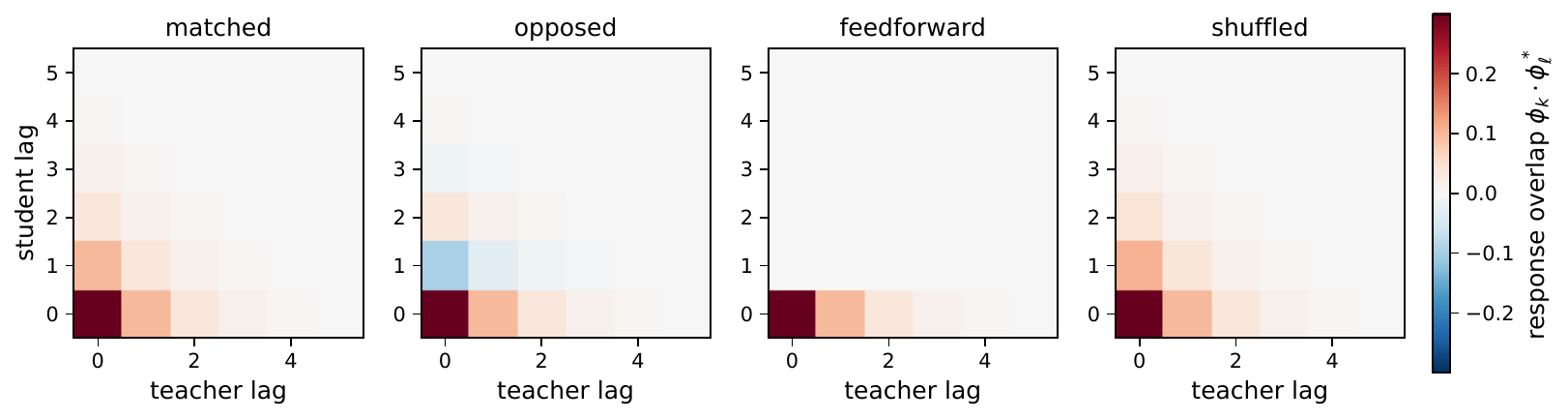}
  \caption{\textbf{Initial response vector alignment for different initial recurrent configurations.}
Teacher-student response overlaps 
$Q_{k\ell}=\boldsymbol{ \boldsymbol\varphi}_k\cdot\boldsymbol{ \boldsymbol\varphi}_\ell^*$ 
for matched, opposed, initially feedforward, and shuffled initial recurrent connectivity. 
Matched and shuffled configurations show similar positive overlaps, 
while opposed recurrence reverses the sign of odd-lag responses. 
The initially feedforward student has vanishing recurrent responses ($\boldsymbol{ \boldsymbol\varphi}_k=0$ for $k\geq1$). 
Color scale is same for all panels.}
  \label{fig:laged_response_align}
\end{figure}

To characterise how recurrent initialisation shapes the temporal computation, 
we evaluate the initial teacher-student response-overlap matrix 
$Q_{k\ell}=\boldsymbol{ \boldsymbol\varphi}k\cdot\boldsymbol{ \boldsymbol\varphi}\ell^*$. 
Matched and shuffled recurrence produce similar, 
predominantly positive overlaps, while opposed recurrence 
reverses the sign of the odd-lag student responses (Fig.~\ref{fig:laged_response_align}). 
In the initially feedforward condition, all recurrent response 
coefficients vanish, leaving only the zero-lag row. 
The overlap magnitude decreases rapidly with lag, 
indicating that the differences between temporal initialisations 
are concentrated in the first few recurrent responses. 
These results show that the relevant distinction between 
recurrent configurations lies in their observable temporal-response 
geometry rather than in recurrence strength alone. 
The response overlaps contribute to the joint Gaussian 
trajectory covariance and thereby influence both reward 
availability and the reward-modulated learning field.

\subsection{Robustness of the temporal-alignment effect} \label{app:robustness_numerics}
        
 We next examined whether the ordering of learning times persists when
        assumptions of the analytical model are progressively relaxed. To identify the 
        escape time in these more relaxed settings, in these
        experiments we used the first crossing of a common behavioural criterion,
        \begin{equation}
            \tau_{\bar p} =\inf\bigl\{\varsigma\geq0: \bar p(\varsigma)>2/3\bigr\}.
            \label{eq:additional_robustness_escape}
        \end{equation}
        The displayed settings use recurrent population size $N_h\in\{2,10\}$, 
        episode length $T\in\{4,6,10\}$, and
        eight random seeds per setting. The FF label identifies the feedforward
        reference condition used in each comparison.
        
        Starting from a diagonal reference model, we tested the full population models
      , networks with a nonlinear activation function $f_s(z)=s\tanh(z/s)$ for
      slope parameters $s=2.0$ and $s=0.4$,
        linear networks with stochastic logistic actions instead of deterministic ones, 
        linear networks learning with a score-function REINFORCE updates, 
        and linear networks with correlated AR(1)
        observations with lag-one correlation parameter $0.6$.
        The logistic-policy conditions retain the surrogate update, while the
        REINFORCE conditions use the policy score.  The combined condition considers
         nonlinear activation,
        stochastic logistic actions, exact REINFORCE updates, correlated AR(1) observations. 
        The observation process
        remains open loop in these experiments.
        
        Table~\ref{tab:robustness_compact} summarises the escape-time ratio for
        a selection of these conditions. Every displayed ratio exceeds one,
        and the separation increases with episode length within each considered
        condition. \textbf{The exact ratio magnitude nevertheless depends on the considered model 
        and learning
        rule, with stronger saturation attenuating the observed escape time separation,
         and exact
        REINFORCE preserving the ordering across the displayed horizons.}
    
 \input{rebuttal_tables/table_robustness_compact.tex}

 For $N_h=2$, Table~\ref{tab:robustness_full_N2} provides all fourteen
        conditions. It reports the matched, FF, and
        opposed escape-time summaries together with $R_\tau$ and its confidence
        interval. Keeping the absolute time summaries makes visible changes
        in learning time that a ratio alone does not describe.

 \input{rebuttal_tables/table_robustness_full_N2.tex}

 Table~\ref{tab:robustness_full_N10} presents the corresponding results
        at $N_h=10$. Across both widths, the listed escape-time summaries satisfy
        $\tau_{\mathrm{mat}}<\tau_{\mathrm{FF}}<\tau_{\mathrm{opp}}$ in every
        tested condition. These comparisons support the numerical robustness
        of the ordering over the displayed settings.

\input{rebuttal_tables/table_robustness_full_N10.tex}

 \subsection{A delayed-cue task requiring memory}
        \label{app:delayed_cue_numerics}
        
        We further considered a delayed-cue task in which information needed for
        the decision is absent from the current observations. A binary cue is
        presented at $t=1$, followed by noise until the terminal decision at
        $t=T$. Reward then depends only on whether the terminal action matches the
        cue. Performance is therefore measured by the terminal-decision accuracy,
        not by sustained decision accuracy as in the settings considered in the rest of the paper.
        
        \begin{figure}[t]
          \centering
          \includegraphics[width=\textwidth]{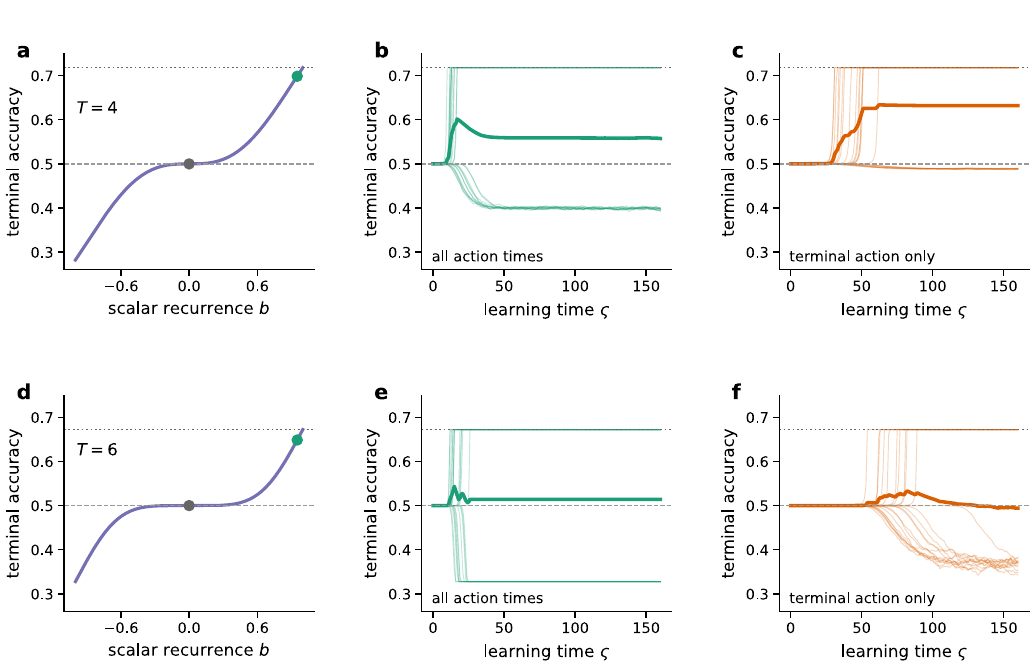}
          \caption{\textbf{Memory acquisition from zero recurrence is driven by stochastic fluctuations.}
          The network receives a balanced binary cue followed by Gaussian noise 
          and earns a reward only for its terminal decision. We fix the input 
          and readout weiights and constrain scalar recurrence to $[-0.999,0.999]$, 
          starting from zero. \textbf{a,d,} Terminal accuracy at 
          fixed weights for horizons four and six, with controls at $b=0$ and $b=0.95$. 
          \textbf{b,e,} Stochastic learning using  all action times. 
          \textbf{c,f,} Learning using only the terminal-action term,
           with the same episode normalisation. Thin curves show individual seeds,
            thick curves show ensemble means, and dotted lines mark the scalar bound-one ceiling. 
            At zero recurrence, the population update vanishes, 
            so finite fluctuations drive the initial changes. 
            Both positive and negative recurrent branches emerge under the symmetric constraint.}
          \label{fig:validation_delayed_cue}
          \end{figure}

        Table~\ref{tab:memory_summary} compares fixed-recurrence control runs with
        runs in which recurrence is learned from $b_0=0$. The ``all'' credit
        condition applies the terminal reward to eligibility contributions
        from all action times;, while the ``final'' condition uses only the
        terminal-action contribution. For the scalar reference construction,
        the ceiling used in this comparison is
        \begin{equation}
            p_{\mathrm{ceil}}(T)
            =\Phi\!\left(\frac{1}{\sqrt{T-1}}\right),
            \label{eq:additional_memory_ceiling}
        \end{equation}
        where $\Phi$ is the standard normal cummulative distribution function.
        This value applies to the tested noisy scalar integrator with its
        recurrent constraint.
        
        At fixed $b=0$, the terminal response contains no information about
        the earlier cue and accuracy is $1/2$. With $b=0.95$, accuracy reaches
        $0.699$ at $T=4$ and $0.649$ at $T=6$. The learning runs also attain
        above-chance accuracy. Their maximum accuracy $p_{\max}$ and final
        recurrent coefficient are provided separately because they do not necessarily
        refer to the same learning time.

                \input{rebuttal_tables/table_memory.tex}

        \subsection{Numerical validation of the transfer operator}
        \label{app:heterogeneous_transfer_numerics}
        
        \begin{figure*}[t]
          \centering
          \includegraphics[width=\textwidth]{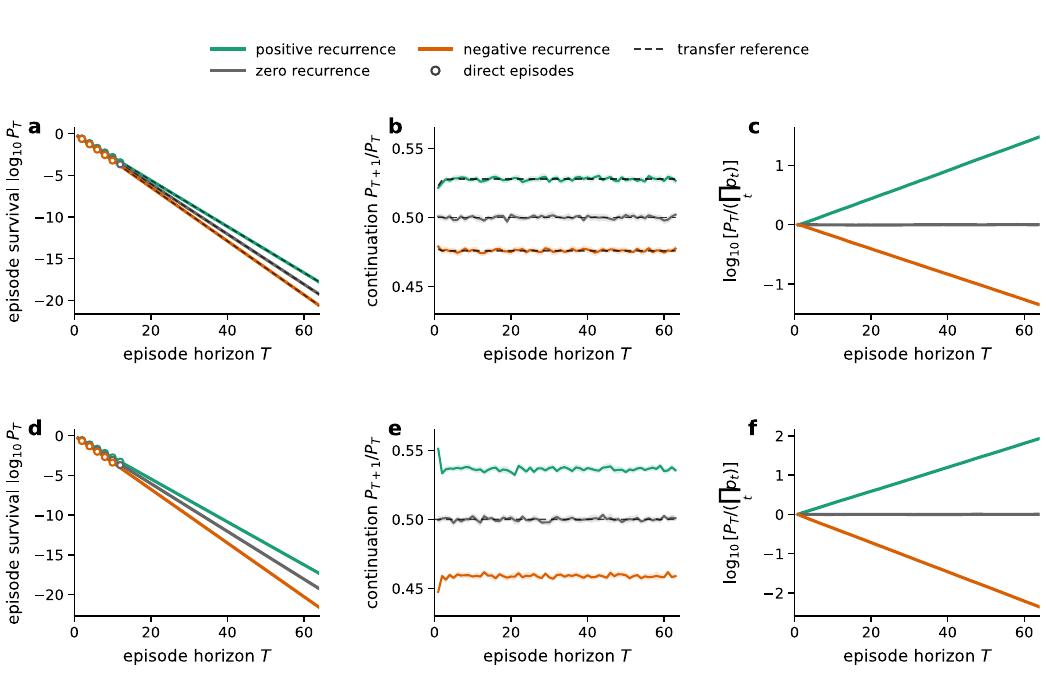}
          \caption{\textbf{Temporal dependence changes reward availability even at identical marginal accuracy.}
            We compare (top row) a homogeneous teacher
          with $b_*=0.35$ with students initialised at
          $b=0.35,0,-0.35$, (bottom row) a fixed nilpotent teacher with
          nilpotent students of positive, zero, and negative coupling, where every recurrent
          eigenvalue is zero. In both rows, every single-time agreement probability is
          exactly $1/2$. \textbf{a,d}, Episode survival as a function of horizon.
          Open markers are independent simulation estimates, while curves use a
          killed-particle calculation. \textbf{b,e}, The finite-horizon continuation
          probability $P_{T+1}/P_T$. Dashed references in the top row come from an
          independently discretised transfer operator. \textbf{c,f}, Survival relative
          to the product of the exact marginal agreement probabilities. Temporal
          dependence changes the probability of receiving reward by orders of magnitude
          over the displayed horizons. Shading indicates 95\% numerical
          confidence intervals over independent particle populations. 
          }
          \label{fig:validation_persistence}
          \end{figure*}

        \paragraph{Reachable support and finite-step smoothing.}
        
        At fixed parameters, the joint teacher-student state follows
        \begin{equation}
            \boldsymbol \xi_{t+1}=\mathsf A \boldsymbol\xi_t+\Gamma \mathbf x_{t+1},
            \qquad \mathbf x_{t+1}\sim\mathcal N(0,I).
            \label{eq:additional_joint_process}
        \end{equation}
        For these numerical validation tests, we denote its reachable subspace by
        \begin{equation}
            \mathcal H
            =\operatorname{span}_{k\geq0}\operatorname{im}(\mathsf A^k\Gamma),
            \qquad
            W_\ell
            =\sum_{k=0}^{\ell-1}\mathsf A^k\Gamma\Gamma^\top
              (\mathsf A^\top)^k.
            \label{eq:additional_reachable_gramian}
        \end{equation}
        The \textbf{controllability index} $\ell_c$ is the smallest positive integer
        for which $\operatorname{range}(W_{\ell_c})=\mathcal H$.
        We evaluate all matrices, inverses, and eigenvalues in the following validation tests
        evaluated in orthonormal coordinates on $\mathcal H$.
        
        For stable dynamics, $\rho(\mathsf A)<1$, we let $\Sigma_\infty$ to be the
        stationary covariance on this support and define
        \begin{equation}
            C_\ell
            =\Sigma_\infty^{-1/2}\mathsf A^\ell\Sigma_\infty^{1/2}.
            \label{eq:additional_whitened_transition}
        \end{equation}
        Its singular values are the canonical correlations between stationary
        states separated by $\ell$ transitions. The covariance identity
        \begin{equation}
            I-C_\ell C_\ell^\top
            =\Sigma_\infty^{-1/2}W_\ell\Sigma_\infty^{-1/2}
            \label{eq:additional_covariance_identity}
        \end{equation}
        relates these correlations to the covariance of the accumulated
        innovations.
        
        Table~\ref{tab:transfer_support} presents the support dimension,
        controllability index, smallest Gramian eigenvalue, largest canonical
        correlation, and relative numerical residual of this identity.
        Every presented example has $\lambda_{\min}(W_{\ell_c})>0$ and
        $s_{\max}(C_{\ell_c})<1$, with relative identity residual below
        $6\times10^{-14}$. These tests support finite-step Gaussian smoothing
        on the reachable support. The accessibility and aperiodicity conditions
        used for the killed process are separate from these free-process
        diagnostics.

                \input{rebuttal_tables/table_transfer_support.tex}

\paragraph{Finite-horizon survival statistics.}
        
        For the same fixed-parameter systems, we estimate the probability of
        teacher-student agreement at every step through horizon $T$.
        Table~\ref{tab:transfer_survival} gives the Monte Carlo estimate
        $\widehat P_T$, its number of surviving sampled trajectories, and
        estimates of
        \begin{equation}
            r_T=\frac{P_{T+1}}{P_T},
            \qquad
            \kappa_T=\frac{P_{T+2}P_T}{P_{T+1}^{\,2}}
                    =\frac{r_{T+1}}{r_T}.
            \label{eq:additional_survival_ratios}
        \end{equation}
        Here $r_T=\mu_{T+1}^{\mathrm{cond}}$ is the probability of surviving
        one additional step, conditional on survival through $T$.
        The second ratio compares successive conditional survival probabilities,
        $\log\kappa_T$ is the second finite difference of $\log P_T$.
        An exponential law $P_T=C\mu^{T-1}$ results in $r_T=\mu$ and
        $\kappa_T=1$. Under the corresponding asymptotic law, these limits
        are approached as $T$ increases.
        
        Each table row contains one selected horizon, with different horizons
        used for different systems. The entries therefore provide local
        finite-horizon validation tests.

                \input{rebuttal_tables/table_transfer_survival.tex}

We further compared the projected models with the full network model over learning, 
rather than only
fit reduced weights to full-model snapshots. In the rank comparison
at $T=4$, $N_h\in\{4,8\}$, and $\rho_0(0)=0.35$, the rank-zero model did not
reach the escape threshold within the simulated interval. Ranks one and two of the projected shared-subspace model
reproduced the opposed-to-matched escape-time ratio to approximately one percent
(Table~\ref{tab:main:rank_comparison}). Increasing the rank also reduced the
projection and response vector errors. These comparisons establish
accuracy in the tested configurations.

\begin{table}[h!]
\centering
\caption{Opposed-to-matched escape-time ratios in the rank study
($T=4$, $\rho_0(0)=0.35$). The rank-zero (purelly diagonal) model did not escape in either
configuration over the simulated interval.}
\label{tab:main:rank_comparison}
\begin{tabular}{rccc}
\hline
$N_h$ & Unrestricted & $L=1$ & $L=2$\\
\hline
4 & 1.675 & 1.694 & 1.690\\
8 & 1.791 & 1.805 & 1.802\\
\hline
\end{tabular}
\end{table}


\subsection{Numerical tests of the conditional learning dynamics}
\label{app:dynsys_numerics}

We use three complementary numerical experiments to examine the dynamical
mechanisms outlined in Appendix~\ref{app:dynsys}. The first separates the effect
of rare rewards from progress along a conditional learning path. The second
measures the local recurrent field near a feedforward student. The third follows
single-unit trajectories and accumulated recurrent changes in an unrestricted
network. All use independent Gaussian observations, zero episode resets, and
pure success reward $r_1=1$, $r_2=0$.

\if False
\begin{figure}[t]
  \centering
  \includegraphics[width=\linewidth]{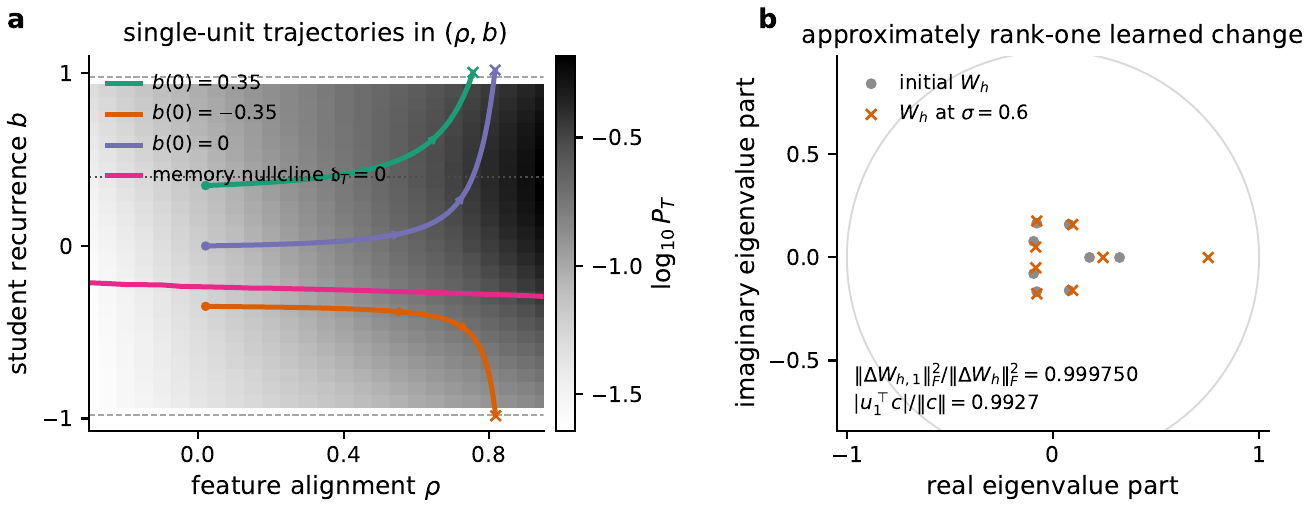}
  \caption{\textbf{Single-unit learning trajectories and an approximately rank-one
  recurrent change.}
  \textbf{a,} Learning trajectories of a single-unit student 
  with teacher recurrence $\beta=0.4$, 
  shown in the plane of feature alignment and recurrence. 
  The background shows $\log_{10}P_T$ for $T=4$, 
  and the coloured contour marks the memory nullcline 
  $\mathfrak d_T=0$. The output gain evolves from $\gamma(0)=0.16$, without superimposed fixed-gain streamlines. The nullcline does not necessarily separate distinct dynamical regimes. Dashed lines indicate the stopping thresholds $b=\pm0.98$, while crosses mark the final recorded states, including possible numerical overshoot, rather than fixed points. \textbf{b,} Recurrent eigenvalues in a separate unrestricted network ($N_h=8$, $N_x=24$, $T=4$) with random initial recurrence and a single-unit teacher with recurrence $0.5$. Initial eigenvalues are compared with those at $\sigma=0.6$; the light circle indicates unit spectral radius. Annotations show the fraction of $|\Delta W_h|_F^2$ captured by its leading singular component and the alignment of the corresponding left singular vector with the readout. 
  These quantities characterise the accumulated connectivity change, 
  rather than an exact rank-one invariant structure or the instantaneous joint learning field.
  }
  \label{fig:dynsys_supplement}
 \end{figure}
\fi 

\paragraph{Time-rescaling analysis.}
For the experiments of Fig.~\ref{fig:dynsys_main}(a.-c), we employed
eigh-neuron networks $N_h = N_x =N=8$, with reward $r_1=1$ for an all correct episode and $r_2=0$ otherwise.
We denote with $\mathbf 1$ the vector of ones and with
$\mathbf s=(1,-1,1,-1,1,-1,1,-1)^\top$ the vector of ones with alternating signs.
We set the initial student weight configurations and the  teacher ones as
$$W_x^{(0)}=a_0 I_N,\qquad
c^{(0)}=a_0\mathbf 1,\qquad
W_h^{(0)}=b_0I_N,\qquad
a_0=\left(\frac{0.05}{N}\right)^{1/4},$$

$$W_x^\ast=I_N,\qquad
c^\ast=\sqrt{\frac{2}{N}}\,s,\qquad
W_h^\ast=b^\ast I_N.$$

This results in response vector magnitude $\|\boldsymbol \varphi_0^{(0)}\|=\sqrt{0.05}$ and inital response vector alignment $\rho_0^{(0)}=0$.
We compared the following inital weight configuarations for the student and teacher
$$(b_0,b^\ast)=
\begin{cases}
(0.35,0.35), & \text{matched},\\
(0,0), & \text{feedforward},\\
(0.35,-0.35), & \text{opposed},
\end{cases}
\qquad T\in\{3,4,5,6,8\}.$$

We used the diagonal configuaration only for initialisation. We evolved the weight matrices of the student according to full population
learning field. 

\begin{figure}[t]
    \centering
    \includegraphics[width=\linewidth]{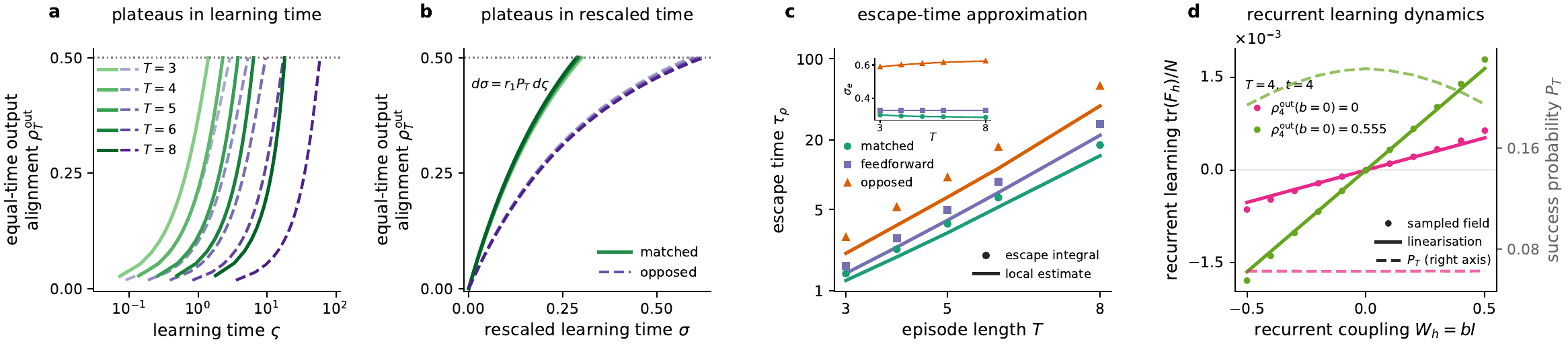}
    \caption{\textbf{Reward availability and conditional learning dynamics determine plateau escape.}
    \textbf{a,b,} Marginal output response correlations $\rho^{\mathrm {out}}_T$ versus learning time $\varsigma$ (a) 
    and reward-rescaled time $\sigma$ (b), for different episode lengths $T$. 
    Solid and dashed lines indicate matched and opposed recurrence. 
    Time rescaling reduces the horizon dependence of plateau duration. 
    \textbf{c,} Escape times from numerical integration (symbols) and the 
    local approximation (lines). 
    \textbf{d,} Recurrent learning field near the feedforward state, 
    along $b$, for two initial response alignments. 
    Markers indicate Monte Carlo estimates, solid lines the theoretical linearisation, and dashed lines $P_T$ (right axis). 
    }
    \label{fig:dynsys_app}
   \end{figure}
  
\if False
\begin{figure}[t]
  \centering
  \includegraphics[width=\linewidth]{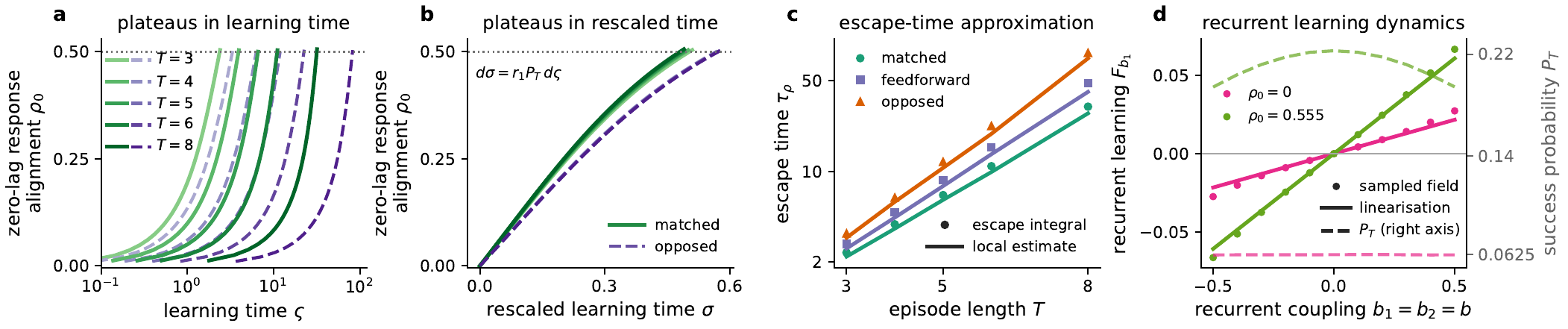}
  \caption{\textbf{Reward availability and conditional learning dynamics determine plateau escape.}
  \textbf{a,b,} Zero-lag alignment $\rho_0$ versus learning time $\varsigma$ (a) 
  and reward-rescaled time $\sigma$ (b), for different episode lengths $T$. 
  Solid and dashed lines indicate matched and opposed recurrence. 
  Time rescaling reduces the horizon dependence of plateau duration. 
  \textbf{c,} Escape times from numerical integration (symbols) and the 
  local approximation (lines). 
  \textbf{d,} Recurrent learning field near the feedforward state, 
  along $b$, for two initial response alignments. 
  Markers indicate Monte Carlo estimates, solid lines the theoretical linearisation, and dashed lines $P_T$ (right axis). 
  }
 \end{figure}
\fi

We estimated
$P_T=\langle \mathcal I_T | \theta\rangle$ by the fraction of successful episodes and
the expected update conditioned on success as
$$\widehat V_T(\theta)=\Bigg \langle \frac1T\sum_{t=1}^{T}\operatorname{sgn}(\lambda_t)
\nabla_\theta\lambda_t\,\Big|\,\mathcal I_T=1,\theta
\Bigg \rangle,\qquad \text{for  }\theta=(W_x,W_h,c),$$
by averaging over successful episodes.
For each episode horizon $T$, we used the same Gaussian inputs along the
learning path and across the matched and opposed conditions.
We sampled $400{,}000$ episodes for episodes of length $T\leq6$ and
$1{,}200{,}000$ episodes for $T=8$.

At each learning state, we evaluated the marginal output response correlations and
decision accuracies
from the response vector overlaps as
$$\rho_t^{\mathrm{out}}=\frac{\displaystyle\sum_{k=0}^{t-1}\boldsymbol \varphi_k(\boldsymbol \varphi_k^\ast)^\top}
{\displaystyle\sqrt{\left(\sum_{k=0}^{t-1}\|\boldsymbol \varphi_k\|^2\right)
\left(\sum_{k=0}^{t-1}\|\boldsymbol \varphi_k^\ast\|^2\right)}},
\qquad
p_t=\frac12+\frac{1}{\pi}\arcsin\rho_t^{\mathrm{out}}.$$
These are marginal quantities over all
input episodes, without conditioning on previous agreement.
Fig.~\ref{fig:dynsys_main}(a.-c) demonstrates the final-decision accuracy $p_T$ 
for each horizon, and Fig.~\ref{fig:dynsys_app} present the
marginal output response correlations for the same 
experiments.

For the horizon-dependent path $\theta_T^{(\sigma)}$, we define
$$\sigma_e=\inf\left\{\sigma\geq0:p_T\bigl(\theta_T^{(\sigma)}\bigr)\geq\frac23\right\},
\qquad
\tau_p=\varsigma(\sigma_e).$$
We computed this first crossing from the saved trajectory by linear
interpolation of $\rho_T^{\mathrm{out}}$ to its equivalent threshold
$1/2$, using the same interpolation fraction in both time axes.
This convention results in identical escape times for the $p_T$ and
$\rho_T^{\mathrm{out}}$ representations.
The terminal-accuracy criterion used here differs in general from
the mean-accuracy criterion $\bar p=2/3$ used in other experiments.
We truncate the displayed curves at this threshold.



\paragraph{Local approximation to escape time.}
For each clock trajectory, the numerical estimate of the initial log-probability
slope is the early secant
\begin{equation}
 \widehat k_T=\frac{\log\widehat P_T(0.05)-\log\widehat P_T(0)}{0.05},
 \label{eq:ds_numerical_slope}
\end{equation}
where the arguments refer to $\sigma$.
We substitute the estimated slope $\widehat k_T$, the initial
success probability $\widehat P_T(\theta_0)$, and the measured
crossing time $\sigma_e$ for $\bar p=2/3$ into the local
escape-time approximation. Figure~\ref{fig:dynsys_main}c compares the
approximation of the escape integral along the numerically
integrated conditional learning path. The examples show substantially less variation of the alignment crossing
time in $\sigma$ than in $\varsigma$.

\paragraph{Recurrent-field with a feedforward teacher.}
To test Eq.~\ref{eq:ds_recurrent_jacobian}, we used a  $T=4$,
$N_h=N_x=2$ initially diagonal network with teacher gain ($g=\mathbf a^\top\mathbf c$), $\mathbf g^*=(1,-1)^\top$ and $b^*=0$.
The student gain vectors were $\mathbf g=(1,1)^\top$ and $\mathbf g=(1,0.2)^\top$, with zero-lag response
alignments $0$ and approximately $0.554700$, respectively. At each of eleven
points of sampled $b\in[-0.5,0.5]$, we set $b_1=b_2=b$ and evaluated the recurrent population
field using $1{,}500{,}000$ Gaussian episodes.

Fig.~\ref{fig:dynsys_main}d demonstrates the first coordinate $F_{b_1}$ of the sampled
field, the first coordinate of the linear approximation $K(\mathbf b,\mathbf b)^\top$, and the
sampled success probability on the same fixed-parameter slice. The linear
approximation is local about $b=0$, and values at larger $|b|$ illustrate departures
from its regime of validity.  In the zero-alignment configuration, the
student responses are all proportional to a feature orthogonal to the teacher's,
so the exact success probability is $2^{-4}$ throughout the slice.

\begin{figure}[t]
  \centering
  \includegraphics[width=0.7\linewidth]{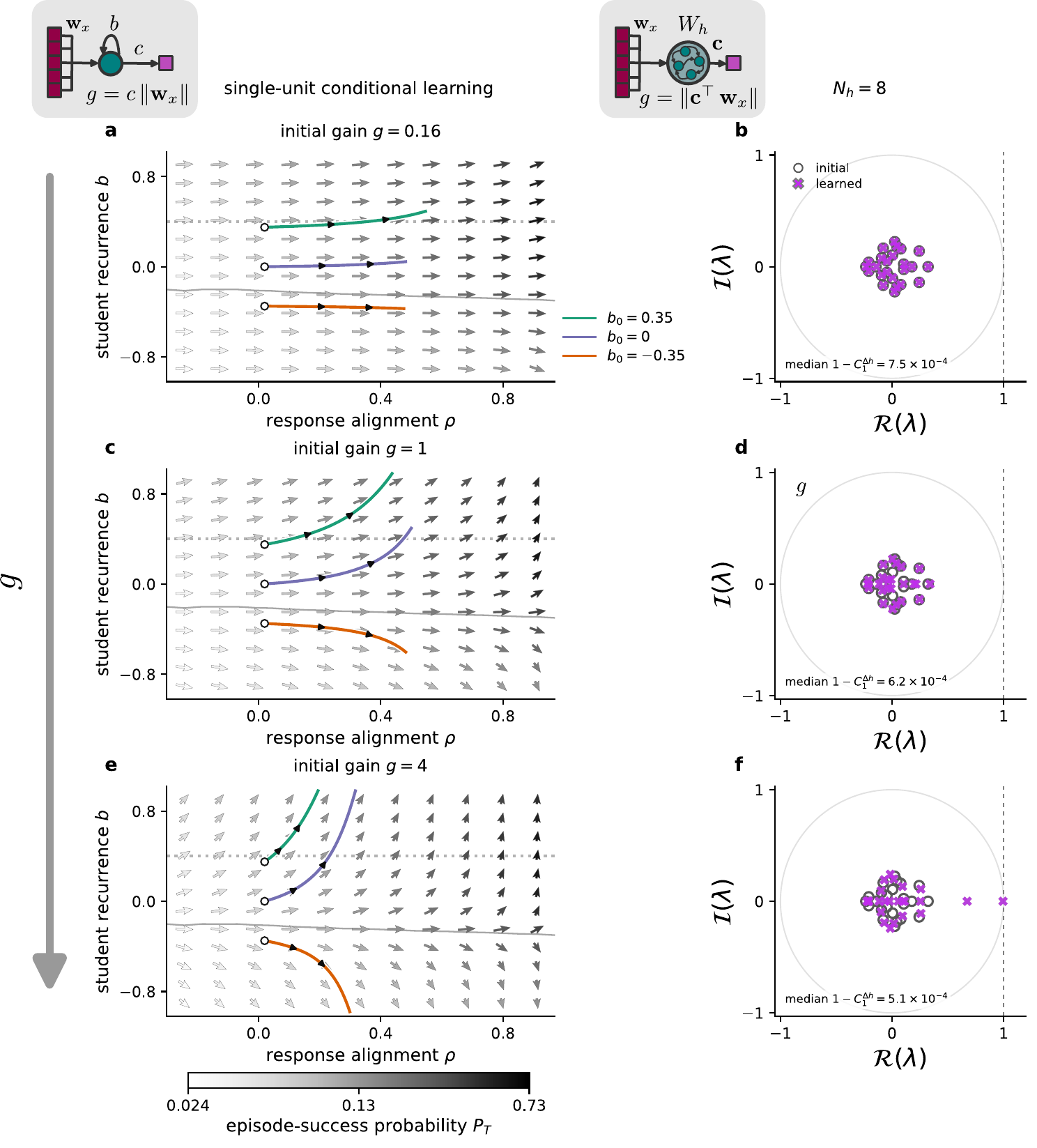}
  \caption{
\textbf{Initial output gain changes the relative rates of response alignment.}
Rows compare initial gains $g=0.16,1,4$ at episode length $T=4$
and fixed teacher recurrence $\beta=0.4$.
\textbf{Left,} Instantaneous single-unit learning fields in the
$(\rho,b)$ plane, evaluated at the initial gain of each row on the
positive balanced branch. Vector field arrow colour identifies episode-success probability
$P_T$ using a logarithmic scale. Curves are independently integrated
trajectories from $b_0=0.35,0,-0.35$ (mathced, feedforward, opposed), 
with initial response alignment $\rho_0=0.02$.
 The grey contour
is the nullcline and the dotted line identifies the teacher recurrence value $b^*$.
\textbf{Right,} Recurrent eigenvalues at initialisation (\emph{hollow grey})
and at a rescaled time $\sigma=0.22$ (\emph{purple}) in multi-unit networks
with $N_h=8$, $N_x=24$. 
Among these three realisations only the initial input-readout scale (gain) changes
between rows. In light grey is the unit circle for reference. 
Left and right columns refer to separate single-unit and multi-unit experiments,
not two projections of the same network trajectory.
}
\label{fig:dynsys_supplement}
 \end{figure}

 \begin{figure}[t]
  \centering
  \includegraphics[width=0.7\linewidth]{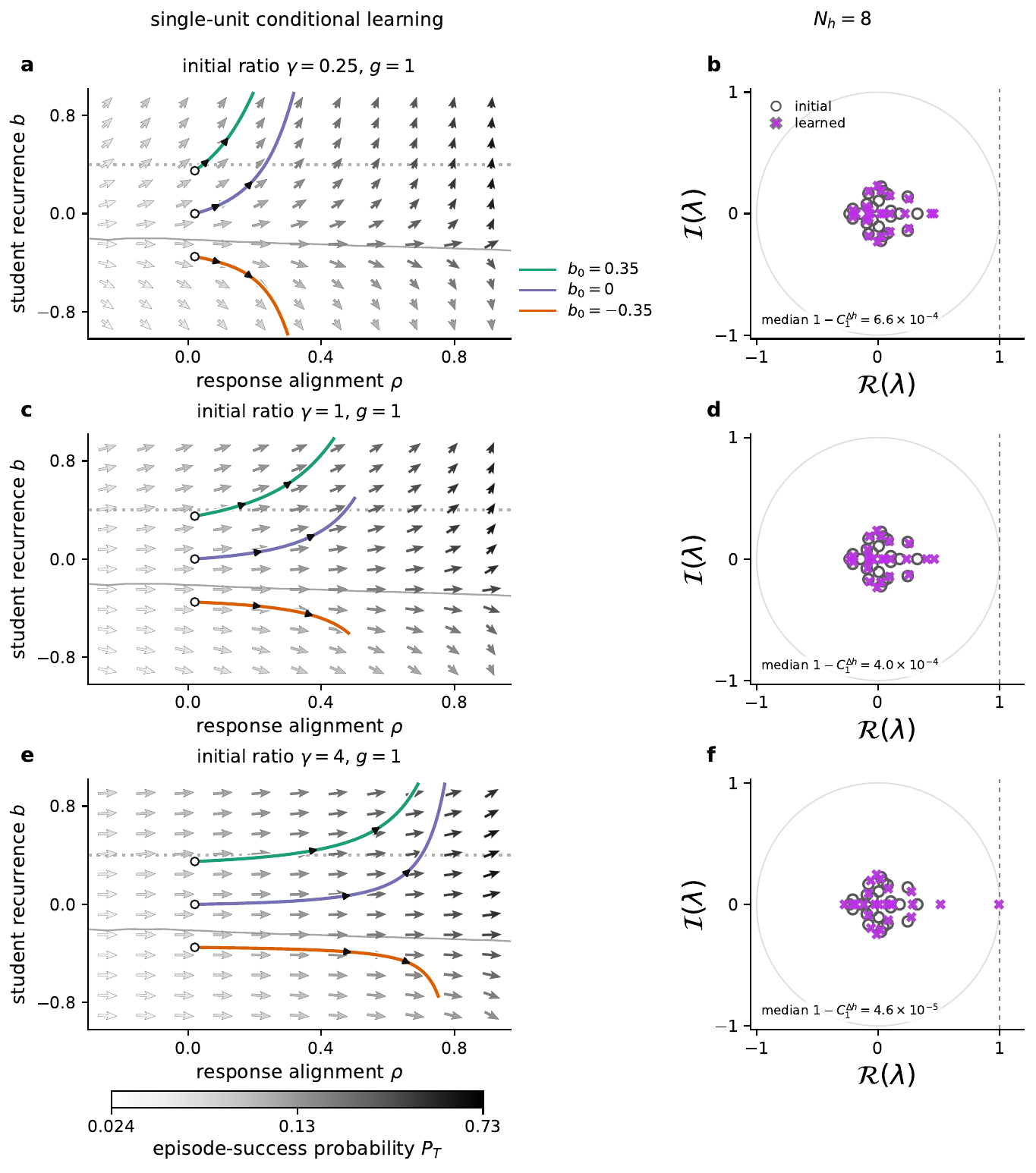}

    \caption{
      \textbf{Input--readout imbalance changes learning despite identical
      initial response vectors.}
      Rows compare initial norm ratios $\gamma=0.25,1,4$ at fixed
      initial response gain $g=1$, with $T=4$, teacher recurrence
      $\beta=0.4$, and pure success reward.
      \textbf{(a,c,e,)} Single-unit conditional learning fields and trajectories,
      with $\gamma=c/\|\mathbf{w}_x\|$ and $g=c\|\mathbf{w}_x\|$.
      Reciprocal changes in the initial input norm and readout preserve
      the student's temporal responses but change the relative rates
      of response alignment and recurrent adaptation.
      Coloured arrows show the instantaneous field at the initial
      $(g,\gamma)$ of each row; their common logarithmic colour
      scale indicates $P_T$, and their lengths are normalised.
      Black trajectories evolve the input weights, readout, and recurrence
      jointly, so neither gain nor imbalance is held fixed.
      We follow same colouring and marker conventions as in
      Fig.~\ref{fig:dynsys_supplement}.
      The probability colours are unchanged across rows, whereas the
      field directions and subsequent learning paths differ.
      \textbf{(b,d,f,)} Recurrent spectra from three paired
      initialisations of a multi-unit recurrent network with $N_h=8$ and $N_x=24$.
      Here we vary $\gamma=\|c\|/\|\mathbf{w}_x\|_F$ 
      by reciprocal
      input-readout scaling, while the gain
      $\|c^\top \mathbf{w}_x\|=1$ remains fixed.
      Within each pair, this transformation preserves the initial
      response vector.
      Hollow grey circles and purple crosses denote initial and learned eigenvalues,
      respectively, at the  rescaled time
      $\sigma\simeq0.435$.
      Together, these comparisons distinguish the parameters determining
      current behaviour from those determining its evolution during learning.
      }
      \label{fig:imbalance_phase_spectra}
 \end{figure}

 \begin{figure}[t]
  \centering
  \includegraphics[width=0.9\linewidth]{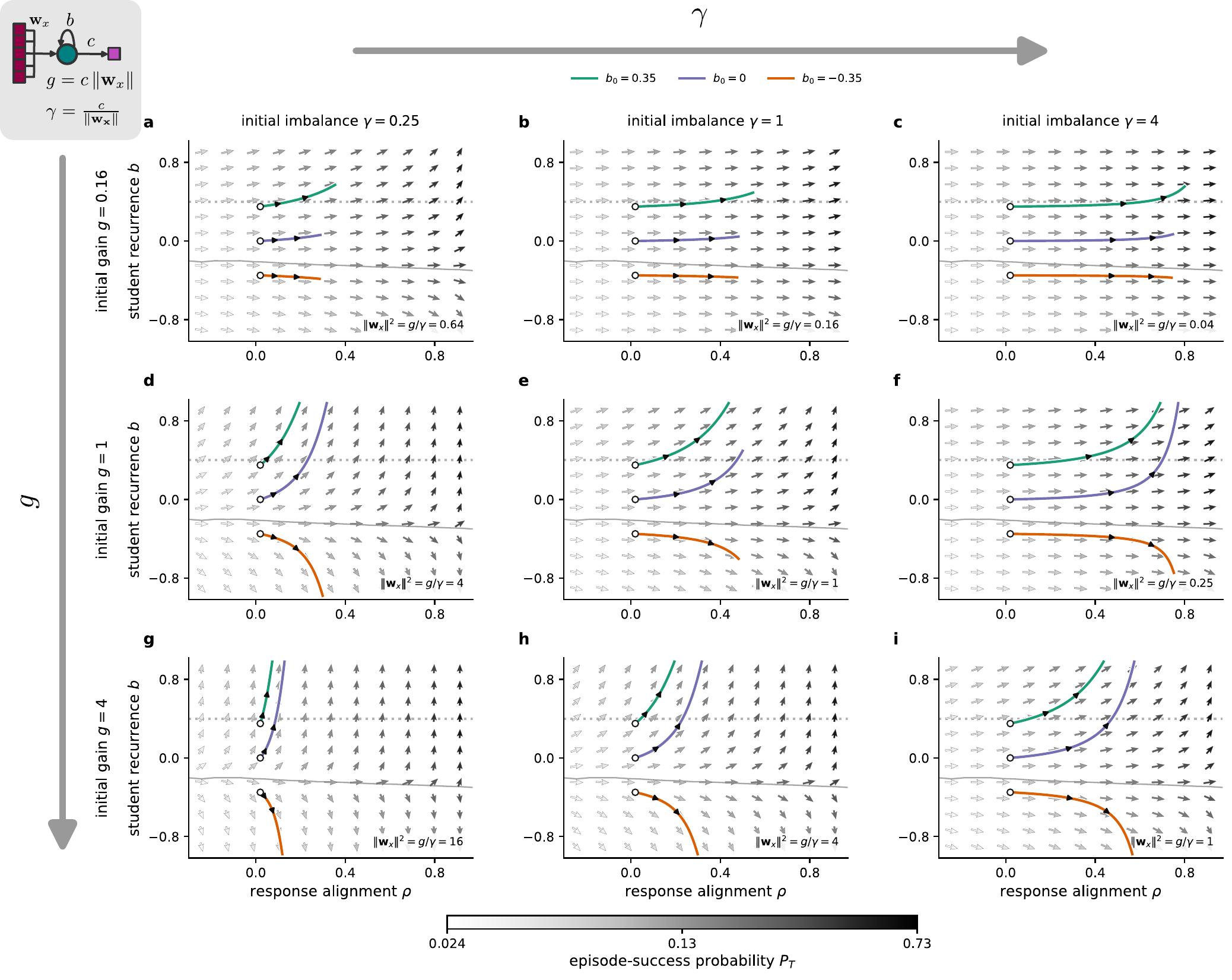}
  \caption{
\textbf{Jointly varying gain and input-output imbalance reveals that the input weight norm
determines the learning trajectory for the single-unit networks.}
Learning trajectories for initially matched, feedforward and opposed single-unit
teacher-student arangement for different initial input-output gain
values (rows) and initial input-output imbalance $\gamma$. 
In this setting their fraction equals the initial squared input weight norm. 
These results reveal that in this setting
the conditional learning paths (up to time parametrisation) are determined by the input weight norm. Colour conventions and markers
same as in Fig.~\ref{fig:dynsys_supplement}.
}
\label{fig:joint_gain_imbalance}

\end{figure}

 \paragraph{Single-unit trajectories.}
 We studied learning in a student network with a single 
 recurrent unit and two input coordinates. The student has an input 
 weight vector $\mathbf w_x\in\mathbb R^2$, a scalar readout $c$, 
 and recurrent coefficient $b$. The teacher has recurrence $\beta=0.4$,
  input vector $(1,0)$, and unit readout. We consider episodes of length $T=4$ with pure success reward.
 
 To understand how recurrence interacts with response learning, 
 we studied the conditional learning field in the plane of input–output 
 alignment $\rho$ and student recurrence $b$. 
 We evaluated the field over $\rho\in[-0.3,0.95]$ and $b\in[-0.9,0.9]$, 
 fixing $c=|\mathbf w_x|=1$. We then integrated the learning dynamics 
 from $\rho(0)=0.02$, $c(0)=|\mathbf w_x(0)|=0.4$, and $b(0)\in{0.35,0,-0.35}$, 
 using a rescaled-time step $\Delta\sigma=0.01$. 
 All three sets of parameters evolve jointly according to 
 Eq.~\eqref{eq:ds_scalar_closed}.
 
 The resulting trajectories show how the initial recurrence shapes the 
 acquisition of input–output alignment. 
 The conditional learning field contains regions where recurrence 
 increases or decreases, separated by a recurrent nullcline. 
 Because the input norm and readout evolve alongside recurrence, 
 the trajectories need not follow the two-dimensional 
 field evaluated at fixed gain.
 
 \paragraph{Dependence on initial response gain.}
 We next asked how the magnitude of the input–output 
 response affects learning. We introduced the response 
 gain $g=c|\mathbf w_x|$ and compared initial values $g_0\in{0.16,1,4}$, 
 with balanced input and readout magnitudes, $c_0=|\mathbf w_{x,0}|$. 
 All networks start with the same input direction and recurrent coefficients. 
 Changing the positive gain therefore leaves the initial 
 policy and reward probability unchanged, while altering the 
 subsequent learning dynamics.
 
 At low gain, learning primarily increases response vector alignment, 
 with relatively little change in recurrence (Fig.~\ref{fig:dynsys_supplement}a,c,e). 
 As the gain increases, recurrent changes becomes more pronounced, 
 and trajectories reach the imposed recurrent stability boundary before 
 attaining the learning threshold. Thus, networks with identical initial policies 
 can follow different learning trajectories, 
 as the response gain changes the relative evolution of response alignment and recurrence.
 
 We also examined recurrent connectivity changes 
 in unrestricted multi-unit networks with $N_h=8$ and $N_x=24$, 
 comparing the initial and learned recurrent spectra at the 
 same rescaled learning time (Fig.~\ref{fig:dynsys_supplement}b,d,f). At higher initial gain, 
 individual recurrent eigenvalues undergo larger displacements, 
 while the accumulated recurrent update remains strongly 
 concentrated along its leading singular direction.

 \paragraph{Dependence on input–readout imbalance.}
 We then studied whether learning depends only on the overall response 
 gain or also on how this gain is distributed between input and readout weights. 
 We defined the \textbf{input-readout imbalance} $\gamma=c/|\mathbf w_x|$ and varied $\gamma\in{0.25,1,4}$ 
 while keeping the initial gain value constant $g(0)=1$. 
 These initialisations produce identical input–output responses and therefore 
 have the same initial reward statistics, i.e. the networks at initialisaiton
 have the same response vectors, same pre-activations, produce the same actions, 
 and thereby have also the same reward probabilities.
 
 Despite this equivalence, their learning trajectories differ (Fig.~\ref{fig:imbalance_phase_spectra}). 
 In the single recurrent unit networks, smaller initial imbalance favoured changes in recurrence 
 relative to response vector alignment, while larger imbalance ($\gamma=4$)
 allowed alignment to increase further before comparable 
 recurrent changes developed.

 Changing the input-output imbalance leaves the initial response vectors unchanged. 
 Indeed, reciprocal rescaling of the input weights and readout preserves 
 their product, and therefore the initial output pre-activations and 
 reward statistics in this setting. 
 The different learning trajectories arise from the sensitivity
of the output to changes in the weights (Fig.~\ref{fig:joint_gain_imbalance}). In particular,
$\partial_{\mathbf w_x}\lambda_t=c\,\mathbf z_t$,
with ${\mathbf z_t=\sum_{k=0}^{t-1}b^k\mathbf x_{t-k}}$.
A larger readout therefore amplifies input-weight updates,
while a smaller input norm makes these updates produce
larger changes in the represented input direction.

Instead, the imbalance determines how strongly the parameter updates affect the output. 
In the single-unit model, a larger readout increases the effect of 
input-weight changes, while a smaller input norm makes the input  
more sensitive to rotations induced by transverse updates.

\paragraph{Why input-readout imbalance affects learning.}
For the single-unit student network, the output depends on the input
weights and scalar readout through their product $c\mathbf w_x$.
With equal learning rates and pure success reward, we have for the expected update conditioned on 
success
   $$\mathbf m_T =\frac{1}{T}\Bigg \langle \sum_{t=1}^{T}y_t  \sum_{k=0}^{t-1}b^k\mathbf x_{t-k}
        \,\Big|\, \mathcal I_T=1  \Bigg \rangle.$$

In rescaled learning time, the updates are
$\de\mathbf w_x/\de\sigma=c\mathbf m_T$ and
$\de c/\de \sigma=\mathbf w_x^\top\mathbf m_T$.
Their combined effect on the lag-zero response vector is
\begin{equation}
    \frac{\de\boldsymbol\varphi_0^\top}{\de\sigma}  = \frac{\de(c\mathbf w_x)}{\de\sigma}
    = c\frac{\de\mathbf w_x}{\de\sigma} +\mathbf w_x\frac{\de c}{\de\sigma}
    = \underbrace{c^2\mathbf m_T}_{\text{input update}} + \underbrace{\mathbf w_x\mathbf w_x^\top\mathbf m_T}
    _{\text{readout update}}.
\end{equation}

Since the readout $c$ is a scalar and $\boldsymbol\varphi_0^\top=c\mathbf w_x$,
its contribution to the response change is
    $$\mathbf w_x\frac{\de c}{\de\sigma}  = \mathbf w_x \mathbf w_x^\top\mathbf m_T = 
    \frac{\mathbf w_x^\top\mathbf m_T}{c}\,\boldsymbol\varphi_0^\top.$$
This is a scalar multiple of the  response vector, and thus
all its components change by the same relative amount.
For $c>0$, changing the readout at fixed input weights
therefore changes only the response magnitude, but cannot rotate
its direction, and thus makes no direct contribution
to the change in normalised teacher-student alignment.

On the other hand, the term that corresponds to the input contribution can
also change its direction. Differentiating the normalised
teacher-student response overlap therefore results into
\begin{equation}
  \greenmath{
    \frac{\de\rho_0}{\de\sigma} =  \gamma  \left(
        \frac{\boldsymbol \varphi_0^\ast}{\|\boldsymbol \varphi_0^\ast\|}   -\rho_0\frac{\boldsymbol \varphi_0}{\|\boldsymbol \varphi_0\|}
    \right)\mathbf m_T,  \qquad
    \gamma=\frac{c}{\|\mathbf w_x\|}.}
\end{equation}
At fixed initial gain $g=c\|\mathbf w_x\|$, input direction,
and recurrence, both the response vectors and the conditional
moment $\mathbf m_T$ are identical across imbalance conditions.
Nevertheless, their alignment velocities differ through
$\gamma$, while the initial recurrent velocity, proportional
to $g$, remains unchanged. Input-readout imbalance therefore changes the relative
evolution of response vector alignment and recurrence despite identical
initial behaviour.

 Together, these results show that identical initial temporal 
 responses do not imply identical learning dynamics. 
 Both the overall response gain and its distribution 
 between input and readout weights influence how recurrent connectivity evolves. 
 This suggests that their combined effect must be considered to understand 
 the emergence of recurrence during learning.

\paragraph{Accumulated changes in unrestricted recurrent connectivity.}
In the multi-unit unrestricted networks, 
 the recurrent spectra also showed different degrees of eigenvalue displacement, 
 even though reciprocal rescaling of input and 
 readout weights preserves the initial zero-lag response vectors.
 
We used an unrestricted student with
$N_h=8$, $N_x=24$, and $T=4$, trained against a teacher of recurrence
$\beta=0.5$ (Fig.~\ref{fig:dynsys_supplement}b). 
The teacher input direction is a normalised Gaussian vector.
 Student input entries are Gaussian with standard
deviation $0.35\sqrt{N_h/N_x}$, readout entries have standard deviation $0.35$,
and recurrent entries have standard deviation $0.3/\sqrt{N_h}$.

We advanced the unrestricted weight dynamics in $\sigma$ with step $0.01$.

We compared the initial spectrum with
the spectrum at rescaled learning time $\sigma=0.6$.
For the accumulated change $\Delta W_h=W_h(\sigma)-W_h(0)$, we measured
\begin{equation}
 C_1^{\Delta h}=\frac{\sigma_1(\Delta W_h)^2}{\|\Delta W_h\|_F^2},
 \qquad
 a_c^{\Delta h}=\frac{|\mathbf u_1(\Delta W_h)^\top c(\sigma)|}{\|c(\sigma)\|},
 \label{eq:ds_accumulated_diagnostics}
\end{equation}
where $\mathbf u_1$ is the leading left singular vector. 
These identify an approximately
rank-one, readout-aligned \textbf{accumulated change} 
in the recurrent connectivity. 
It should be mentioned that this measured quantity is different
from the instantaneous joint-field statistic $C_1$ 
in the main-text shared-subspace comparison.


\begin{figure}[h]
  \centering
  \includegraphics[width=\linewidth]{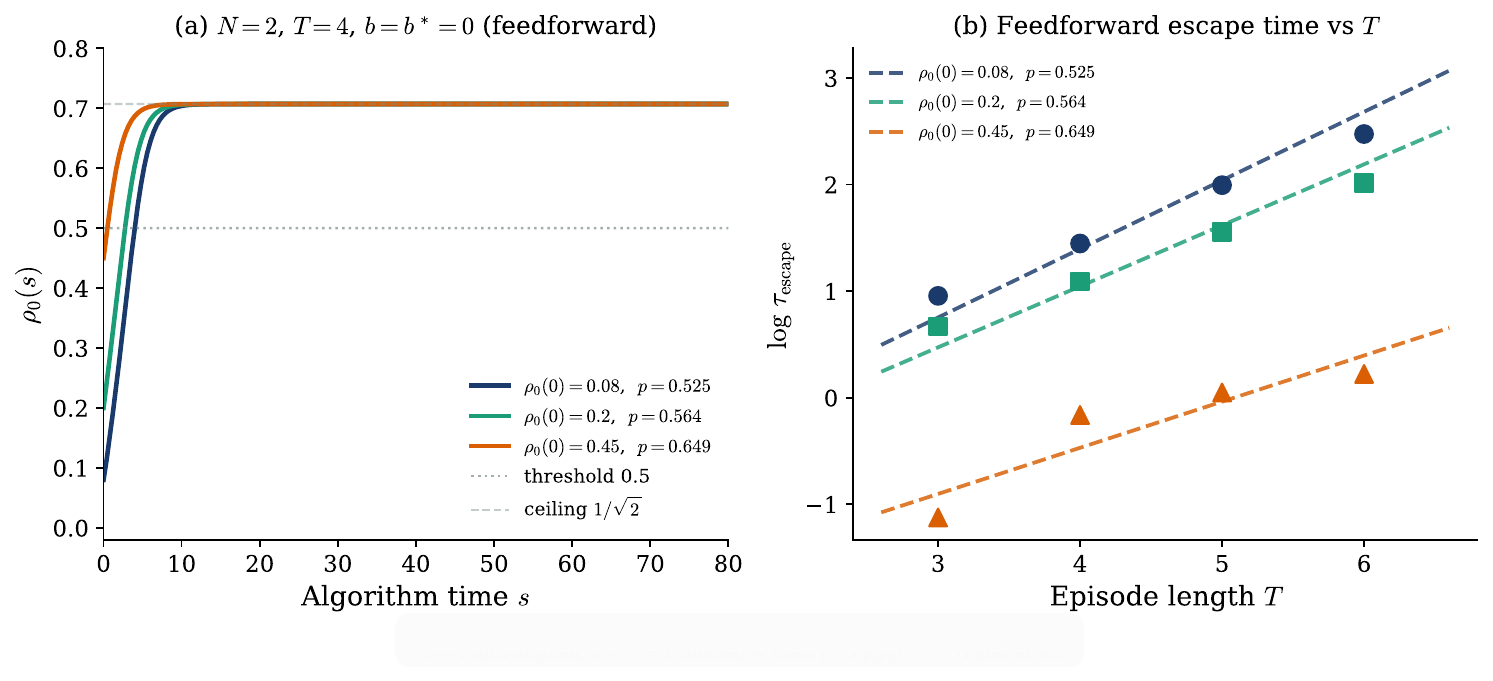}
  \caption{%
    \textbf{Feedforward limit.}
    Setting \(b=b^\ast=0\) recovers factorised feedforward sparse-reward
    statistics. 
    (a) Alignment trajectories for three initial \(\rho_0(0)\) values in the
    two-mode anti-aligned construction.
    (b) Escape-time slopes follow
    \(\tau\propto \mathfrak p(\rho_0(0))^{-(T-1)}\).}
  \label{fig:patel_recovery}
\end{figure}


\begin{figure}[h]
  \centering
  \includegraphics[width=\linewidth]{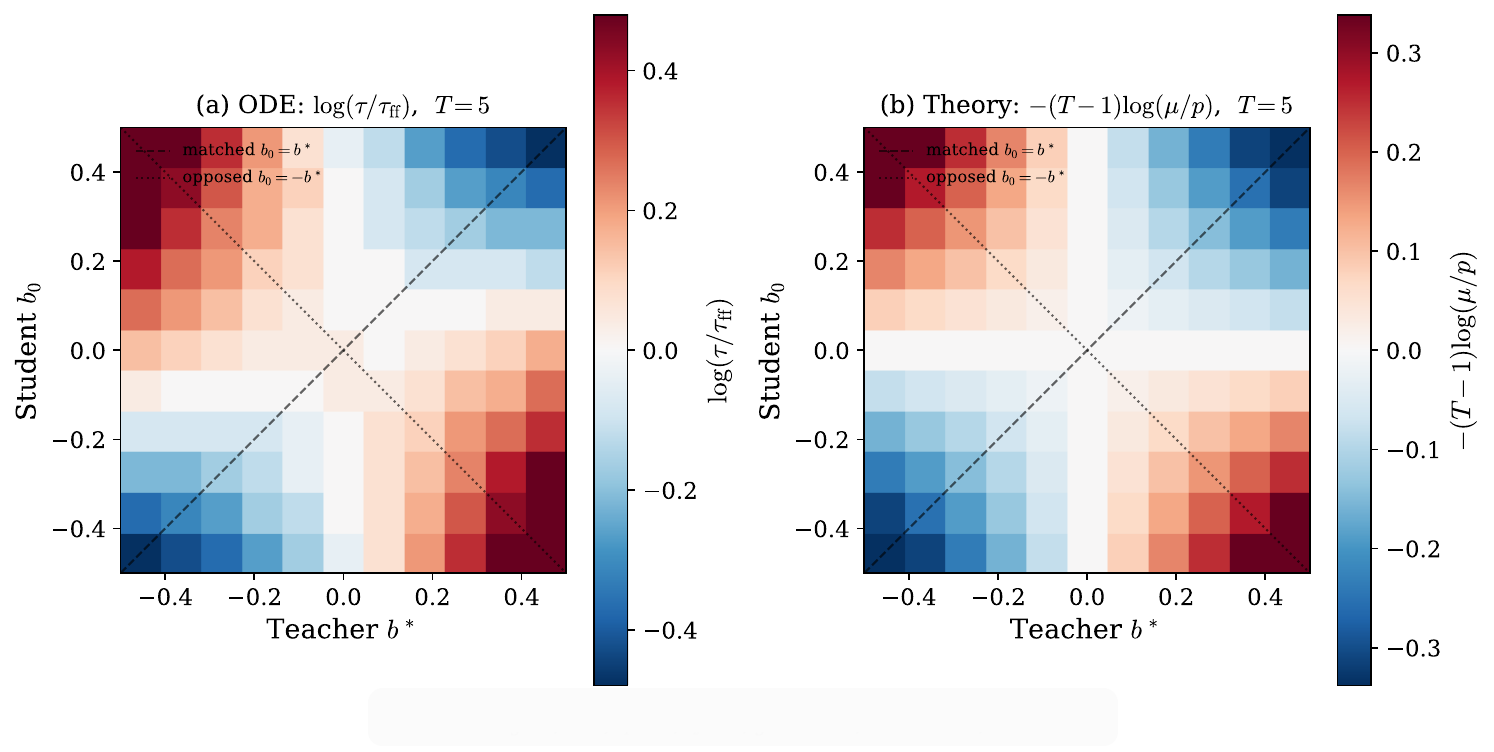}
  \caption{%
    \textbf{Plateau-escape phase diagram in the \((b_0,b^\ast)\) plane.}
    Blue indicates faster escape than feedforward; red indicates slower escape.
    The matched diagonal \(b_0=b^\ast\) accelerates learning, while the opposed
    diagonal \(b_0=-b^\ast\) slows it. The approximately hyperbolic contours
    reflect the perturbative bilinear structure \(\mathcal J\propto b_0b^\ast\)
    in the symmetric two-mode setting.}
  \label{fig:phase_diagram}
\end{figure}

\newpage

\begin{figure}[h]
  \centering
  \includegraphics[width=\linewidth]{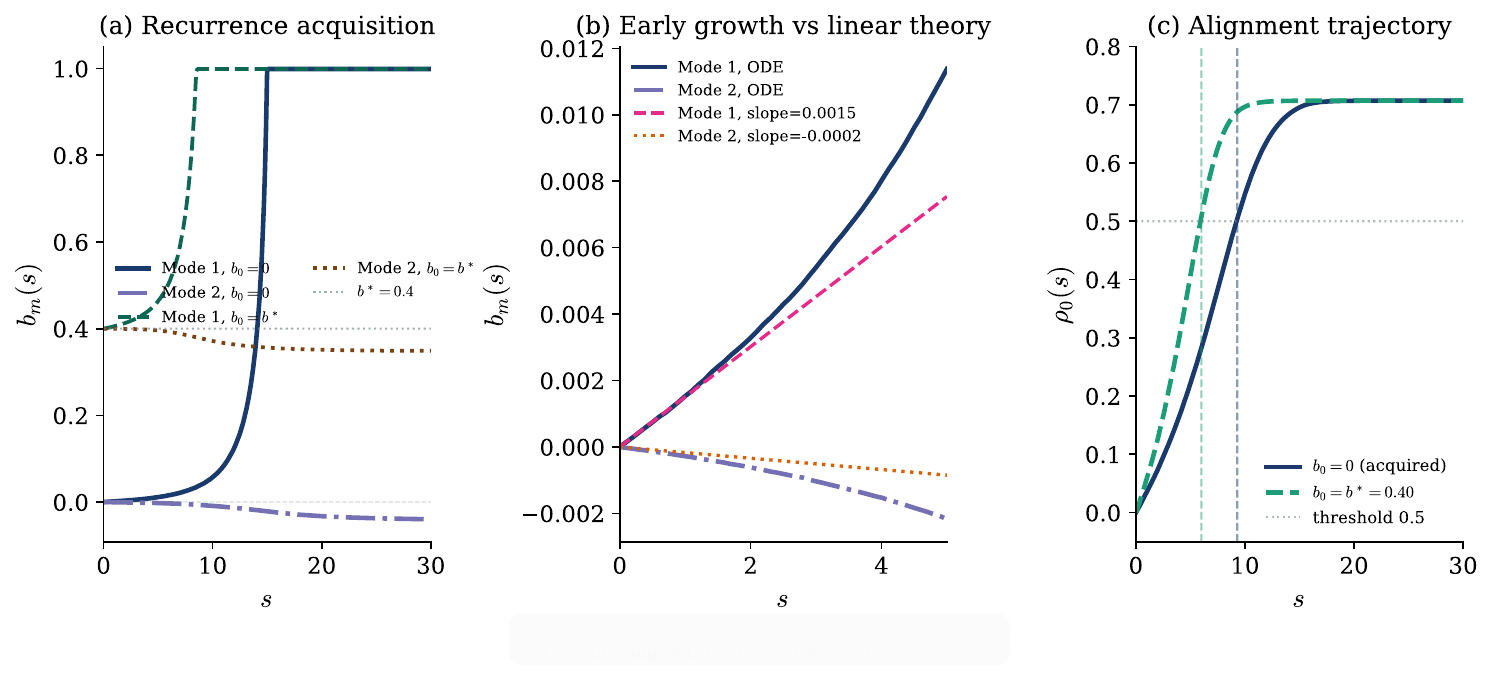}
  \caption{%
    \textbf{Sparse reward can induce recurrent-mode growth.}
    Starting from \(b_0=0\), the teacher-aligned recurrent mode grows during
    learning.
    (a) Recurrent eigenvalues over learning time.
    (b) Early growth agrees with the source term.
    (c) A matched recurrent initialisation escapes earlier than a feedforward
    initialisation, consistent with the plateau-rate correction.}
  \label{fig:memory_acquisition}
\end{figure}


\begin{figure}[h]
  \centering
  \includegraphics[width=\linewidth]{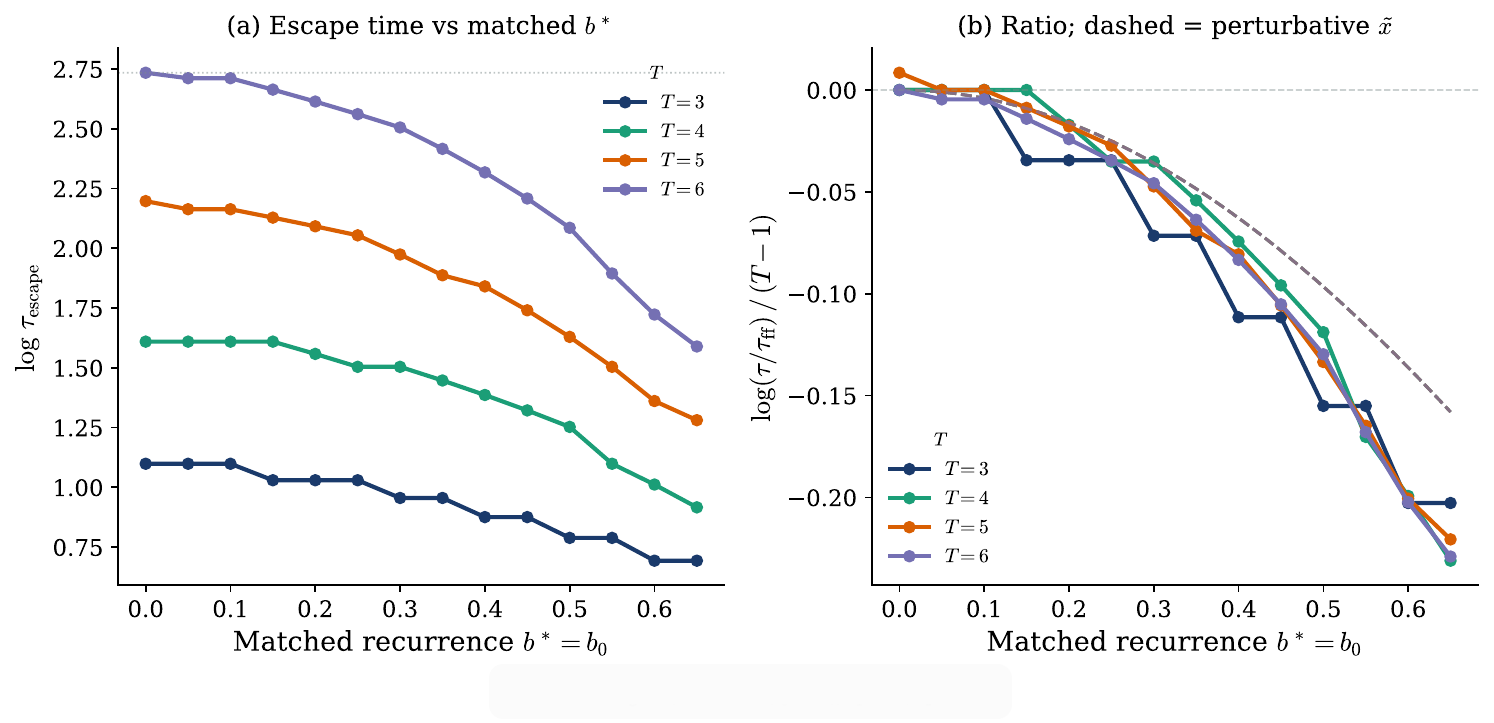}
  \caption{%
    \textbf{Matched recurrence accelerates plateau escape in the perturbative regime.}
    (a) Escape time decreases as the matched recurrent eigenvalue \(b_0=b^\ast\)
    increases over the range shown.
    (b) Ratio-normalised escape times collapse across episode lengths; dashed
    curves show the perturbative prediction.}
  \label{fig:bstar_sweep}
\end{figure}

\newpage



%


\begin{figure}[h]
  \centering
  \includegraphics[width=\linewidth]{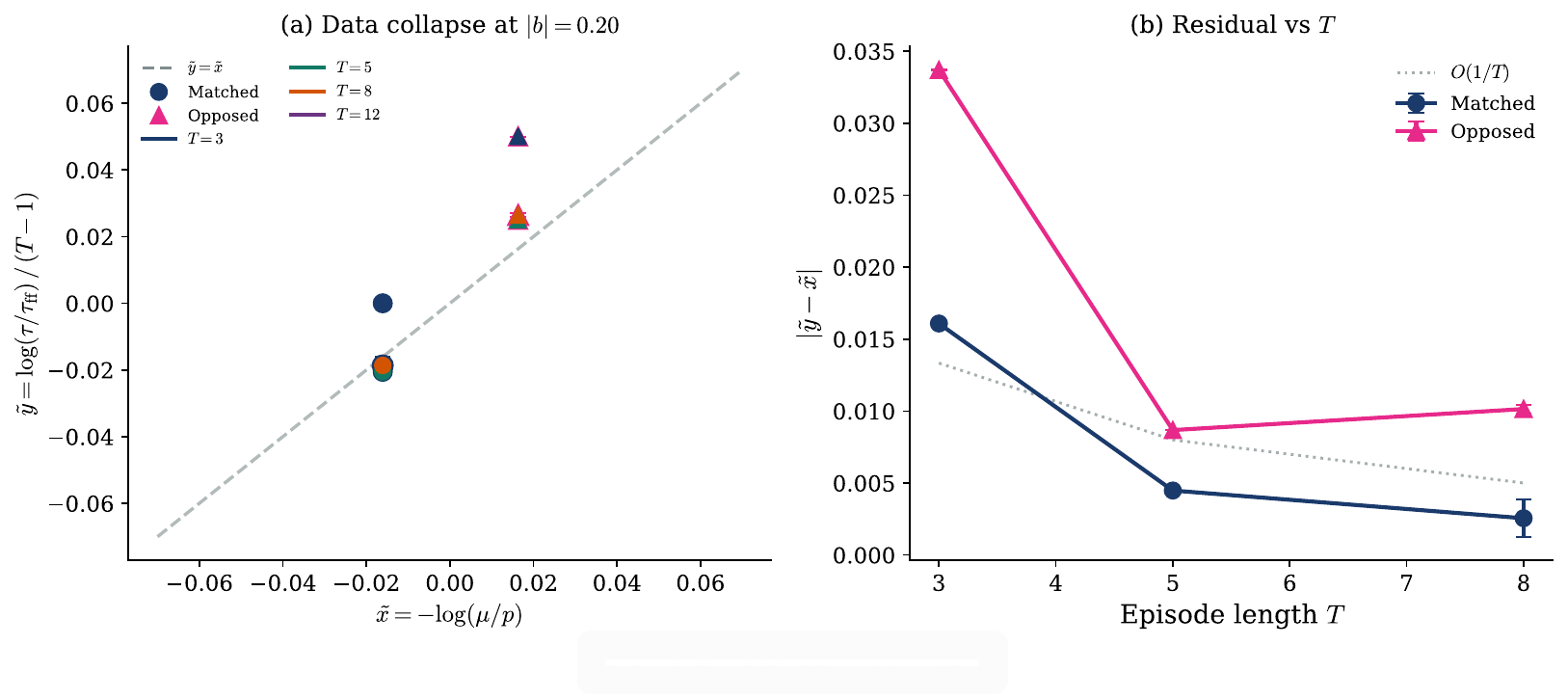}
  \caption{%
    \textbf{Data collapse convergence with episode length $T$.}
    $N=2$ anti-aligned, $|b|=0.20$, matched and opposed configurations.
    (a)~$\tilde{y}$ vs $\tilde{x}$; the two configurations lie on opposite sides
    of the diagonal, consistent with the sign-indeterminate $\mathcal{J}$.
    Points at different $T$ overlap because $\tilde{x}$ is evaluated at
    fixed initial order parameters.
    (b)~Residual $|\tilde{y}-\tilde{x}|$ vs $T$; the matched configuration
    decays approximately as $O(1/T)$ (dotted), consistent with the
    perturbative analysis.}
  \label{fig:data_collapse_T}
\end{figure}

\newpage

\section{ Order parameters and the reduction to low-dimensional dynamics}

In the following section, we present step-by-step the reduction of the learning dynamics 
for the considered RL-$\ell$RNN teacher-student setting. 
We start in Section~\ref{appsec:Intro1} with the presentations of the 
relevant equations for the general learning problem without considering any reduction. 
We introduce the two-time correlation kernels that are relevant for this formulation, 
and discuss the issues they create for closing the equations self-consistently. 
In Section~\ref{app_sec:rl_reduced}, we study the structure of the weight derivatives 
and introduce a reduced representation of the connectivity that separates the diagonal coefficients 
from factorised off-diagonal interactions. 
We then derive the learning equations for the reduced model description 
in Section~\ref{app:rl:projection} and show how to assess their evolution 
using the Gaussian trajectory statistics.

\subsection{The general setting }

\subsubsection{Output pre-activations as Gaussian functionals}\label{appsec:Intro1}

We assume a network that receives inputs $\mathbf{x}_t^{(\mu)} \in \mathbb{R}^{N_x}$, 
has recurrent state $\mathbf{h}_t^{(\mu)} \in \mathbb{R}^{N_h}$, 
and coupling parameters ${W_x \in \mathbb{R}^{N_h \times {N_x}}}$, $W_h \in \mathbb{R}^{N_h \times N_h}$, $W_y \in \mathbb{R}^{1\times N_h}$. 
The student output pre-activation at time $t$ is
\begin{equation}
\lambda_t^{(\mu)} = W_y^\top \mathbf{h}_{t+1}^{(\mu)} = \sum_{s=1}^t W_y^\top W_h^{t-s}W_x \mathbf{x}_s^{(\mu)}.
\end{equation}

For convenience, we define the vector
\begin{equation}
\boldsymbol{\varphi}_t \equiv \big(W_x^\top W_h^{(t-1)\top}W_y, W_x^\top W_h^{(t-2)\top}W_y, \ldots, W_x^\top W_y\big) \in \mathbb{R}^{{N_x}\,t},
\end{equation}
so that the output pre-activation can be expressed in terms of $\boldsymbol \varphi_t$ as $\lambda_t^{(\mu)} = \boldsymbol{\varphi}_t^\top \mathbf{x}_{1:t}^{(\mu)}$, 
where ${\mathbf{x}_{1:t}^{(\mu)} = (\mathbf{x}_1^{(\mu)},\ldots,\mathbf{x}_t^{(\mu)}) \in \mathbb{R}^{{N_x}\,t}}$ denotes the trajectory of the received inputs. 
The output pre-activation is a linear combination of i.i.d. Gaussian random variables, 
and therefore $\lambda_t^{(\mu)}$ is itself Gaussian for a fixed weight configuration.

In a similar vein, we have for the teacher output pre-activation 
$\nu_t^{(\mu)} = {\boldsymbol{\varphi}}_t^{*\top} \mathbf{x}_{1:t}^{(\mu)}$. 
The joint distribution of the output pre-activations for the teacher 
and student $Z^{(\mu)}\dot=(\lambda_{1:T}^{(\mu)}, \nu_{1:T}^{(\mu)})$ is a zero-mean $(2\,T)$-dimensional Gaussian distribution.

\subsubsection{Covariance kernels of output pre-activation as order parameters}\label{appsec:Intro2}

The joint Gaussian distribution is fully specified by the $(2\,T) \times (2\,T)$ covariance matrix with entries
$\begin{pmatrix}
\Lambda_{tt'} & M_{tt'}  \\
M_{t't}  & N_{tt'}
\end{pmatrix}.$
We define each entry of the covariance matrix as follows
\begin{align}\label{appeq:Lambda_tt}
\Lambda_{tt'} &\equiv \langle\lambda_t^{(\mu)}\lambda_{t'}^{(\mu)}\rangle = \sum_{s=1}^{\min(t,t')} W_y^\top W_h^{t-s}W_x W_x^\top (W_h^{t'-s})^\top W_y,\\ \label{appeq:N_tt}
N_{tt'} &\equiv \langle\nu_t^{(\mu)}\nu_{t'}^{(\mu)} \rangle = \sum_{s=1}^{\min(t,t')}  W_y^{*\top}  W_h^{*t-s} W^*_x W_x^{*\top} ( W_h^{*t'-s})^\top  W^*_y,\\ \label{appeq:M_tt}
M_{tt'} &\equiv \langle\lambda_t^{(\mu)}\nu_{t'}^{(\mu)} \rangle = \sum_{s=1}^{\min(t,t')} W_y^\top W_h^{t-s}W_x  W_x^{*\top} (W_h^{*t'-s})^\top  W^*_y.
\end{align}

In the previous equations we have taken into account the input statistics 
$\langle \mathbf{x}_i^{(\mu)}(\mathbf{x}_j^{(\mu)})^\top \rangle=\delta_{ij} \mathrm{I}_{N_x} $, 
i.e. independence of the inputs across dimensions. 
These three $T\times T$ matrices can be viewed as the {natural order parameters} for studying learning 
dynamics in this system, since they fully characterise the joint teacher-student output pre-activation distribution 
at each parameter configuration.

In Eq.~\ref{appeq:Lambda_tt}-\ref{appeq:M_tt} we have the products of the input matrices
\begin{equation}
\mathcal{W}^{(xx)} = W_x W_x^\top \in \mathbb{R}^{N_h\times N_h},\qquad \mathcal{W}^{(x^*x^*)} =  W^*_x  W_x^{*\top},\qquad \mathcal{W}^{(x x^*)} = W_x  W_x^{*\top},
\end{equation}
which are $N_h\times N_h$ matrices. As $N_x\to\infty$ with $N_h$ finite, these quantities still depend only on the finite parameters and do not depend on the input realization. 

We can rewrite the entries of the covariance matrix in terms of these input matrices
\begin{equation}
\Lambda_{tt'} = \sum_{s=1}^{\min(t,t')} W_y^\top W_h^{t-s}\mathcal{W}^{(xx)}(W_h^{t'-s})^\top W_y,\qquad M_{tt'} = \sum_{s=1}^{\min(t,t')} W_y^\top W_h^{t-s}\mathcal{W}^{(x^* x)}( W_h^{*t'-s})^\top  W^*_y,
\end{equation}
and similarly for $N_{tt'}$.

With this rewritting, 
it is evident that we can describe the dynamical state of the system at any learning time point $\varsigma$ by\\
 \textbf{(i)} the matrices $\mathcal{W}^{(xx)}, \mathcal{W}^{(x^* x)}, \mathcal{W}^{(x^*x^*)}$, which are all $N_h\times N_h$ ($ N_h^2$ scalars each, $ 3N_h^2$ total with $\mathcal{W}^{(x^*x^*)}$ fixed),\\ \textbf{(ii)} the recurrent matrices $W_h, W^*_h$, which are $N_h\times N_h$ ($ 2N_h^2$ scalars with $ W^*_h$ fixed), and\\
\textbf{(iii)}   the readouts $W_y,  W^*_y$, which are $N_h$-dimensional ($2N_h$ scalars with $W^*_y$ fixed).

Thus the dynamical order parameters of the problem are an $N_h\times N_h$ matrix triplet ($\mathcal{W}^{(xx)}, \mathcal{W}^{(x^* x)},W_h$) plus an $N_h$-dimensional vector ($W_y$). These comprise a finite-dimensional state that doesn't grow with dimension $N_x$ or time $T$, but grows quadratically with the size of the recurrent network $N_h$.

\textbf{However, the kernels $\Lambda_{tt'}, N_{tt'}, M_{tt'}$ are \emph{not} themselves independent dynamical variables.} They are quantities resulting from the matrices above. The number of independent entries in the kernels would be $\sim T^2$, 
but the parametrisation shows they are determined by $\sim N_h^2$ scalars.

\subsubsection{Closure of the dynamics in the general formulation}\label{appsec:Intro3}

To obtain order-parameter ODEs for the evolution of the afformentioned weight parameters
we have to take into account the linearised REINFORCE update and self-averaging. The increments to $\mathcal{W}^{(xx)}, \mathcal{W}^{(x^* x)}, W_h, W_y$ per episode are computable, in the $N_x\to\infty$ limit they become deterministic, and have the general form
\begin{equation}
\frac{\de \mathcal{W}^{(xx)}}{\de \varsigma} = \mathcal{F}_1(\mathcal{W}, W_h, W_y; \text{input statistics}),
\end{equation}
and similarly for the other matrices, 
where the right-hand sides involve trajectory expectations under the joint Gaussian 
determined by the kernels $\Lambda_{tt'}, N_{tt'}, M_{tt'}$. 
Although this closure is conceptually straightforward, 
it is nevertheless computationally heavy with $\sim 3N_h^2 + 2N_h^2 + 2N_h \sim 5N_h^2$ coupled ODEs. 
This makes it impractical even for a moderately sized $N_h$.

\subsection{Model assumptions and learning rule}
\label{appsec:assumptions}

Here we outline the essential assumptions for our theory, and introduce the considered 
learning rule.


\paragraph{Assumption 1 (whitened input process).}
We assume that the input sequence is whitened both across input dimensions and across time $t$ within
a learning episode and across episodes $\mu$,
\begin{equation}
  \mathbf x_t^{(\mu)}\overset{\mathrm{iid}}{\sim} \mathcal N(0,I_{N_x}),\qquad
  \Big \langle \mathbf x_t^{(\mu)}\mathbf x_{t'}^{(\mu')\top}\Big\rangle =\delta_{tt'}\delta_{\mu\mu'}I_{N_x}.
  \label{app_eq:iid_inputs}
\end{equation}

\paragraph{Assumption 2 (linear recurrent dynamics and episode resets).}
Within each learning episode, the student and teacher state evolves according to
linear dynamical equations
\begin{equation}
 \begin{aligned}
  \mathbf h_{t+1}&=W_h\mathbf h_t+W_x\mathbf x_t,&\qquad \mathbf h_1&=0,\qquad \lambda_t=\mathbf c^\top\mathbf h_{t+1},\\
  \mathbf h_{t+1}^*&=W_h^*\mathbf h_t^*+W_x^*\mathbf x_t,&\qquad \mathbf h_1^*&=0,\qquad \nu_t= (\mathbf c^*)^\top\mathbf h_{t+1}^*
 \end{aligned}
 \label{app_eq:upd_state_dynamics}
\end{equation}
and resets at the begining of it. In the previous equations we write for brevity $\mathbf c=W_y^\top$

Their associated actions are thereby
\begin{equation}
 y_t=\operatorname{sgn}(\lambda_t),\qquad y_t^*=\operatorname{sgn}(\nu_t).
 \label{app_eq:upd_outputs}
\end{equation}
The student weights remain fixed within each episode and update between episodes, 
while the
teacher weights remain fixed throughout learning.

\paragraph{Reward.}

We consider a setting, where the student does not observe
the teacher's individual actions. The only feedback it receives regarding the
correctness of their actions is the scalar reward $G$.

For a task where the all student actions have to match those of the teacher,
 we define the \textbf{episode-success indicator} $\mathcal I^{(\mu)}_T$ 
and \textbf{reward} $G^{(\mu)}$ obtained at episode $\mu$
\begin{equation}
 \mathcal I^{(\mu)}_T=\prod_{t=1}^T\Theta(\lambda^{(\mu)}_t\nu^{(\mu)}_t), \qquad
 G^{(\mu)}=(r_1+r_2)I^{(\mu)}_T-r_2,  \qquad r_1,r_2\geq0.
 \label{app_eq:lr_reward}
\end{equation}
Here $\Theta(z)$ denotes the indicator of $z>0$, and $r_1 \ge 0$ stands 
for the reward obtained for reporting matching decisions over all timesteps $[1,T]$, 
while $r_2 \ge 0$ is the penalty for non-matching ones. 

A successful episode thereby has probability
\begin{equation}
 \mathrm{P}_T(S^{(\mu)})=\Big\langle \mathcal I^{(\mu)}_T \Big\rangle_Z =\mathbb P(\lambda_t\nu_t>0\text{ for all }t),
 \label{app_eq:lr_success}
\end{equation}
where $S^{(\mu)}$ denotes the system state at episode $\mu$.
Its domain is a union of $2^T$ orthants in the joint trajectory space, one orthant
for each common action sequence. The agreement of the teacher and the student 
can persist while both their actions change sign, i.e. from $(+1,+1)$ to $(-1,-1)$. 



\subsubsection{Linearised reward-modulated update rule}

The hard-sign deterministic policy we consider for the student is 
unfortunately not differentiable. Following the linearised REINFORCE/perceptron analogue used in~\citet{patel2025rl}, 
we replace the derivative of the sign function by the derivative of the preactivation.

Collecting all weight parameters into one variable $\theta=(W_x,W_h,W_y)$, 
the reward-modulated surrogate amounts to
\begin{equation}
  \greymath{
 \Delta\theta^{(\mu)}=\frac{\eta G^{(\mu)}}{T}\sum_{t=1}^T y_t^{(\mu)}\nabla_\theta\lambda_t^{(\mu)}.
 }
 \label{app_eq:reinforce_update}
\end{equation}
We consider the derivatives at the pre-update weights, and apply the same learning
rate for the three weight matrices. 

This is the learning rule we consider for the rest of the analysis. In the following sections we 
first study the weight derivatives of the general system, and then introduce a model reduction
and study the reduced population learning field.


\subsection{Response representation and Gaussian trajectory statistics}
\label{app:impulse_gaussian_trajectories}

For arbitrary weight matrices $W_x, W_h, w_y$ and $W^*_x, W^*_h, w^*_y$ 
the output pre-activations $\lambda_t$ and $\nu_t$ are linear 
functionals of the input history of the network. Their joint law $Z = \left(\lambda_{1:T}, \nu_{1:T} \right)$
is therefore Gaussian, and it depends on the networks only through their 
impulse responses.

To determine the episode statistics at a fixed network state $\mathcal S$ we introduce the 
(impulse) response vectors for the teacher and the student that indicate how
an observation received at time step $t$ influences the network output at lag $k$, 
i.e. at timestep $t+k$.

\paragraph{Lag-dependent response vectors.}
By unrolling the state equations (Eq.~\ref{app_eq:upd_state_dynamics}) we express the student and teacher output pre-activations 
in terms of powers of the recurrent connectivity matrices as follows
\begin{equation}
    \lambda_t=\sum_{j=1}^{t}W_yW_h^{t-j}W_x\mathbf x_j,
    \qquad
    \nu_t=\sum_{j=1}^{t}W_y^*(W_h^*)^{t-j}W_x^*\mathbf x_j.
    \label{app_eq:unrolled_preactivations}
\end{equation}
We introduce the \textbf{lag-$k$ response vectors} for the student and the teacher
\begin{equation}
  \lavmath{
    \boldsymbol\varphi_k=W_yW_h^kW_x \,\,\in \mathbb R^{1\times N_x},\qquad
    \boldsymbol\varphi_k^*=W_y^*(W_h^*)^kW_x^* \,\,\in \mathbb R^{1\times N_x},\qquad k\geq0,
    \label{app_eq:impulse_responses} }
\end{equation}
where the subscript integer $k$ denotes a
temporal lag, i.e., $\boldsymbol\varphi_k\mathbf x_{t-k}$ is the contribution
of an input received $k$ steps earlier to the current output action at timestep $t$. Consequently, we express
the output pre-activations in terms of the response vetors as
\begin{equation}
    \lambda_t=\sum_{k=0}^{t-1}\boldsymbol\varphi_k\mathbf x_{t-k},\qquad
    \nu_t=\sum_{k=0}^{t-1}\boldsymbol\varphi_k^*\mathbf x_{t-k}.
    \label{app_eq:impulse_output_sum}
\end{equation}
Notice that the row vectors $\boldsymbol\varphi_k$ 
are invariant under invertible changes of recurrent-state coordinates, i.e. a 
transformation $(W_x,W_h,W_y)\mapsto(SW_x,SW_hS^{-1},W_yS^{-1})$.
Since $(SW_hS^{-1})^k=SW_h^kS^{-1}$, the transformed response vector satisfies~\citep{kalman1963mathematical}
 \begin{equation}
 \begin{aligned}
 \widetilde{\boldsymbol\varphi}_k &=W_yS^{-1}(SW_hS^{-1})^kSW_x\\
 &=W_yS^{-1}SW_h^kS^{-1}SW_x\\
 &=W_yW_h^kW_x =\boldsymbol\varphi_k.
 \end{aligned}
 \end{equation}
 This invariance implies that different recurrent-state representations 
 can generate identical input-output responses, and thereby
 the response vectors $\boldsymbol \varphi$ characterise the network input-to-output
 mapping independent of the specific recurrent representations. 

\paragraph{Joint Gaussian trajectory.} We define the vector comprising the concatenation of the 
output pre-activations of the student and the teacher over all timesteps
\begin{equation}
    Z=(\lambda_1,\ldots,\lambda_T,\nu_1,\ldots,\nu_T)^\top.
\end{equation}
For fixed student weights, this vector is  jointly Gaussian,
\begin{equation}
    Z\sim\mathcal N(0,\Sigma),\qquad
    \Sigma=\begin{pmatrix}
      \Lambda_{tt'} & M_{tt'}\\
      M_{tt'}^\top & N_{tt'}
    \end{pmatrix}.
    \label{app_eq:output_covariance_block}
\end{equation}

The entries of the covariance matrix of this jointly Gaussian distribution result from impulse-response
overlaps as follows
\begin{align}
    \Lambda_{tt'} \;&\equiv\; \langle\lambda_t\lambda_{t'}\rangle 
    =\sum_{j=1}^{\min(t,t')}\boldsymbol\varphi_{t-j}\boldsymbol\varphi_{t'-j}^\top,
   \nonumber\\
    N_{tt'} \;&\equiv\; \langle\nu_t\nu_{t'}\rangle 
    =\sum_{j=1}^{\min(t,t')}\boldsymbol\varphi^*_{t-j}\boldsymbol\varphi_{t'-j}^{*\top},
    \label{app_eq:app_cross_cov}\\
    M_{tt'} \;&\equiv\; \langle\lambda_t\nu_{t'}\rangle
     =\sum_{j=1}^{\min(t,t')}\boldsymbol\varphi_{t-j} \boldsymbol\varphi_{t'-j}^{*\top}.
    \nonumber 
\end{align}
These sums contain full response overlaps, and the inner products are taken over input coordinates. 
 A singular covariance $\Sigma$ defines a Gaussian measure
on its support and is in general allowed.

\paragraph{Lagged response overlaps.}
For later use, we introduce here the \textbf{lagged response overlaps} as follows
\begin{equation}
 \mathcal Q_{jk}=\boldsymbol\varphi_j\boldsymbol\varphi_k^\top,
 \quad
 \mathcal R_{jk}=\boldsymbol\varphi_j(\boldsymbol\varphi_k^*)^\top,
 \quad
 \mathcal Q^*_{jk}=\boldsymbol\varphi_j^*(\boldsymbol\varphi_k^*)^\top,
 \qquad 0\leq j,k<T.
 \label{app:rl:response_overlaps}
\end{equation}
Thereby we can rewrite the entries of the covariance matrix in terms of these lagged overlaps
$\Lambda_{tt'}=\sum_{s=1}^{\min(t,t')}\mathcal Q_{t-s,t'-s}$,\\
$M_{tt'}=\sum_{s=1}^{\min(t,t')}\mathcal R_{t-s,t'-s}$, and\\
$N_{tt'}=\sum_{s=1}^{\min(t,t')}\mathcal Q^*_{t-s,t'-s}$.

Although the Gaussian inputs are independent across input dimensions and time, 
this independence does not generally carry over to the recurrent states or output 
pre-activations. 
The input and recurrent weight matrices combine contributions from different input 
dimensions, while the recurrent dynamics introduce temporal dependencies because outputs 
at successive time steps have shared input history. For instance,
$\operatorname{Cov}(\lambda_1,\lambda_2)=\boldsymbol\varphi_0\boldsymbol\varphi_1^\top,$
which is generally nonzero. The dynamics are still linear in the Gaussian inputs, 
so the student and teacher output trajectories remain jointly Gaussian. 
Their covariance kernels thus fully characterise the trajectory statistics 
needed for the subsequent learning calculations.

\subsection{Learning dynamics}
\label{app_sec:rl_reduced}

In the following we first
formulate the microscopic learing dynamics and identify the
shared directions of its matrix components. Inspired by this observation,
we then introduce a structured
connectivity representation and consequently 
formulate the reduced learning dynamics 
through a tangent-space least-squares principle.

\subsubsection{Weight derivatives and the population learning dynamics}
\label{app_sec:rl-derivatives}

\paragraph{Output weights derivatives.}
We define the \textbf{backward readout vectors}
\begin{equation}
 \mathbf d_k=(W_h^\top)^k W_y = (W_h^\top)^k \mathbf c,\qquad k\geq0,
 \label{app_eq:rl-backward}
\end{equation}
that determine how the network output depends on perturbations 
of the recurrent state that occured $k$ steps earlier. Here we have for brevity set $W_y = \mathbf c$.

For an infinintesimal perturbation of the input matrix, by unrolling the state results in
${\delta\lambda_t=\sum_{j=1}^t\mathbf d_{t-j}^\top\delta W_x\mathbf x_j}$, while
an infinintesimal perturbation of the recurrent state follows
${\delta\mathbf h_{j+1}=W_h\delta\mathbf h_j+\delta W_h\mathbf h_j}$.
By propagating this infinitesimal perturbation to the readout results in
\begin{equation}
 \greymath{
 \nabla_{W_x}\lambda_t=\sum_{j=1}^t\mathbf d_{t-j}\mathbf x_j^\top,
 \qquad
 \nabla_{W_h}\lambda_t=\sum_{j=1}^t\mathbf d_{t-j}\mathbf h_j^\top,
 \qquad
 \nabla_{\mathbf c}\lambda_t=\mathbf h_{t+1}.}
 \label{app_eq:rl-gradients}
\end{equation}
The $j=1$ term in the recurrent gradient is zero. At fixed weights, all gradients
are linear functions of the within-episode observations.

\paragraph{Population field and learning time.}
We denote $\mathcal F(\theta;\mathbf x_{1:T})$ as the episode update in
Eq.~\ref{app_eq:reinforce_update} divided by $\eta$, and introduce the learning gradient
fields for each weight matrix
\begin{equation}
 \begin{aligned}
 F_x(\theta)=\frac1T \Bigg\langle G\sum_{t=1}^T y_t\nabla_{W_x}&\lambda_t\mid\theta\Bigg \rangle, \qquad
 F_h(\theta)=\frac1T \Bigg\langle G\sum_{t=1}^T y_t\nabla_{W_h}\lambda_t\mid\theta \Bigg \rangle,\\
 \mathbf f_c(\theta)&=\frac1T \Bigg\langle G\sum_{t=1}^T  y_t\mathbf h_{t+1}\mid\theta \Bigg \rangle.
 \end{aligned}
 \label{app_eq:rl-population}
\end{equation}
We introduce the learning time by $\varsigma=\mu\eta$, and by taking the
continuous-time limit we obtain the population flow
$\dot\theta=F(\theta)=(F_x,F_h,\mathbf f_c)$ for $\eta\to0$ at fixed dimensions
and horizon~\citep{benaim1996dynamical}.

\paragraph{Shared left update directions.}
The two matrix fields $F_x$ and $F_h$ in Eq.~\ref{app_eq:rl-population} are sums of outer products
with left factors within the subspace~\citep{antoulas2005approximation}
\begin{equation}
 \mathcal K_T(W_h,\mathbf c) =\operatorname{span}\{\mathbf c,W_h^\top\mathbf c,\ldots,
 (W_h^\top)^{T-1}\mathbf c\}.
 \label{app:rl:Krylov}
\end{equation}
Since these vectors are fixed during an episode, the column space of $[F_x\ F_h]$ belongs into
the subspace $\mathcal K_T$
\begin{equation}
 \operatorname{col}[F_x\ F_h]\subseteq\mathcal K_T(W_h,\mathbf c),
 \qquad \dim\mathcal K_T\leq\min(T,N_h).
 \label{app:rl:shared_directions}
\end{equation}
The input and recurrent derivatives therefore suggest a shared left factor,
while the right factors can be distinct. 

\subsubsection{Structured connectivity and reduced variables}
\label{app:rl:parameterization}

The shared left directions of the weight derivatives motivate a
shared factorisation of the input and recurrent matrices. However,
this structure does not account for their diagonal entries. We
therefore choose to represent the recurrent self-connections and
a set of direct input connections separately, allowing them to
evolve independently of the shared interactions. We consider this
decomposition as defined in a fixed coordinate system.

To properly formalise this separation, we denote the minimum dimension $r=\min(N_h,N_x)$ and define
the rectangular diagonal embedding
$\mathcal D_x:\mathbb R^r\to\mathbb R^{N_h\times N_x}$ by
\begin{equation}
[\mathcal D_x(\mathbf a)]_{i\alpha} = \begin{cases}
a_i, & i=\alpha\leq r,\\
0, & \text{otherwise}.
\end{cases}
\end{equation}

We denote by $\operatorname{diag}_x(Z)=(Z_{11},\ldots,Z_{rr})^\top$
the vector of selected diagonal entries of a rectangular matrix $Z$,
and by $\operatorname{diag}(Y)$ the diagonal of a square matrix $Y$.
Conversely, $\operatorname{Diag}(\mathbf v)$ denotes the square
diagonal matrix with diagonal entries $\mathbf v$.

We then introduce the \textbf{othogonal projection operators} under the Frobenius inner product
\begin{equation}
\mathcal P_x(Z)=Z-\mathcal D_x(\operatorname{diag}_x(Z)),
\qquad
\mathcal P_h(Y)=Y-\operatorname{Diag}(\operatorname{diag}(Y)).
\label{app:rl:masks}
\end{equation}
These operators set the selected diagonal entries to zero, while
leaving all other entries unchanged.

For $N_x\geq N_h$, the rectangular diagonal embedding reduces to
$$\mathcal D_x(\mathbf a)=[\operatorname{Diag}(\mathbf a)\ \ 0].$$
Unlike recurrent self-connections, the selected entries of the
input matrix have no intrinsic significance, they correspond to
a particular pairing of input and hidden coordinates. 
 Initial weights must be representable in the
chosen family or initialised with an explicitly quantified approximation.

We now represent the student weight matrices at state $S_L=(\mathbf a,\mathbf b,\mathbf c,U,A,B)$ as
\begin{equation}
 \greenmath{
 \begin{aligned}
 W_x(S_L)&=\mathcal D_x(\mathbf a)+\mathcal P_x(UA^\top),\\
 W_h(S_L)&=\operatorname{Diag}(\mathbf b)+\mathcal P_h(UB^\top),\\
 W_y(S_L)&=\mathbf c^\top,
 \end{aligned}}
 \qquad U^\top U=I_L,
 \label{app:rl:ansatz}
\end{equation}
where
\begin{equation}
 \mathbf a\in\mathbb R^r,\quad
 \mathbf b,\mathbf c\in\mathbb R^{N_h},\quad
 U,B\in\mathbb R^{N_h\times L},\quad
 A\in\mathbb R^{N_x\times L}.
\end{equation}
 The products $UA^\top$ and $UB^\top$ before the projection have rank at most $L$,
 while their projected counterparts 
 and the full weight matrices do not need to necessarily 
 be rank deficient.

\paragraph{The state of the reduced model.}
The evolving state of the reduced model after emplying Eq.~\ref{app:rl:ansatz} is
\begin{equation}
 S_L=(\mathbf a,\mathbf b,\mathbf c,U,A,B),
 \qquad 
 \Psi(S_L)=(W_x(S_L),W_h(S_L),\mathbf c).
 \label{app:rl:state}
\end{equation}
The number of required parameters to be tracked over learning is $$r+2N_h+(2N_h+N_x)L,$$ 
and for $N_x\geq N_h$, this is
$3N_h+(2N_h+N_x)L$. When considering this reduced description we evaluate all response vectors
 and Gaussian
moments at $\theta=\Psi(S_L)$ \textbf{without the need to formualte the full system trajectory}.

\subsubsection{Variational projection and master equations}
\label{app:rl:projection}

\paragraph{Formulation of admissible velocities.}
We differentiate Eq.~\ref{app:rl:ansatz} and obtain the update equations
\begin{equation}
 \begin{aligned}
 \dot W_x&=\mathcal D_x(\dot{\mathbf a})
 +\mathcal P_x(\dot U A^\top+U\dot A^\top),\\
 \dot W_h&=\operatorname{Diag}(\dot{\mathbf b})
 +\mathcal P_h(\dot U B^\top+U\dot B^\top).
 \end{aligned}
 \label{app:rl:tangent}
\end{equation}
We impose the constraints $U^\top\dot U=0$, in order to remove redundant rotations within the current
basis. At each system state over learning, we choose the admissible velocity
that minimises
\begin{equation}
 \|F_x-\dot W_x\|_F^2+\|F_h-\dot W_h\|_F^2 +\|\mathbf f_c-\dot{\mathbf c}\|^2.
 \label{app:rl:variational}
\end{equation}
This applies the tangent-projection principle of a dynamical model reduction
\citep{feppon2018geometric} to our structured connectivity representation.
In practice, we approximate the population learning field by its orthogonal 
projection onto the admissible instantaneous weight changes of the 
considered reduced representation. 
The resulting dynamics therefore follow, at each learning point, 
the direction that most closely approximates the 
learning update of the full system, 
while still remaining compatible with the chosen connectivity representation.

\paragraph{Projected learning dynamics.}
The diagonal and off-diagonal components are orthogonal under the
Frobenius inner product, and consequently, by minimizing the difference
between the full and reduced learning velocities results in the
evolution of the diagonal coefficients and readout 
\begin{equation}
\dot{\mathbf a}=\operatorname{diag}_x F_x,\qquad
\dot{\mathbf b}=\operatorname{diag} F_h,\qquad
\dot{\mathbf c}=\mathbf f_c.
\end{equation}
However, the evolution equations of the interaction factors $UA^\top$ and $UB^\top$ are more involved,
because the input and recurrent matrices share the same left
factor $U$. Changes in $U$ therefore affect both matrices
simultaneously, and therefore their velocities must be determined jointly.

To express this projection, we define the linear map
\begin{equation}
\mathcal J_{S_L}(Q,C_A,C_B) =
\left( \mathcal P_x(Q A^\top+UC_A^\top), \mathcal P_h(Q B^\top+UC_B^\top)\right),
\qquad U^\top Q=0,
\label{app:rl:tangent_map}
\end{equation}
which maps the changes in the factors to the corresponding changes
in the input and recurrent matrices. Here $Q$, $C_A$,
and $C_B$ have the same dimensions as $U$, $A$, and $B$,
respectively.

The resulting reduced learning dynamics are
\begin{equation}
\greenmath{
\begin{aligned}
\dot{\mathbf a} &=\operatorname{diag}_x F_x(\Psi(S_L)),\\
\dot{\mathbf b} &=\operatorname{diag} F_h(\Psi(S_L)),\\
\dot{\mathbf c} &=\mathbf f_c(\Psi(S_L)),\\
(\dot U,\dot A,\dot B) &=\mathcal J_{S_L}^{\dagger}
\left( \mathcal P_x F_x(\Psi(S_L)), \mathcal P_h F_h(\Psi(S_L))\right).
\end{aligned}}
\label{app:rl:master}
\end{equation}
The pseudoinverse determines the factor velocities that best
approximate the off-diagonal learning field in the
least-squares sense. In underconstrained settings, when several factor velocities 
would produce
the same matrix changes, we select the solution with minimum
norm $\|Q\|_F^2+\|C_A\|_F^2+\|C_B\|_F^2$, subject to
$U^\top Q=0$.

\paragraph{Coupled normal equations.}
 To determine the evolution of the interaction factors, 
 we minimise the difference between the learning field and the weight changes 
 generated by the reduced representation. We define the residual matrices
\begin{equation}\label{app_eq:rl:residuals}
E_x=\mathcal P_x(F_x-\dot U A^\top-U\dot A^\top),\qquad
E_h=\mathcal P_h(F_h-\dot U B^\top-U\dot B^\top).
\end{equation}
These residuals describe the components of the input and recurrent learning 
fields that are not reproduced by the factor velocities.

At the least-squares minimum, the residuals must be orthogonal 
to all admissible changes of the factors. Since the projection operators are 
self-adjoint under the Frobenius inner product, this results in
\begin{equation}
E_x^\top U=0,\qquad
E_h^\top U=0,\qquad
(I-UU^\top)(E_xA+E_hB)=0,
\qquad U^\top\dot U=0.
\end{equation}
The first two conditions determine the updates of the right factors \(A\) and \(B\), 
while the third determines the evolution of their shared left factor \(U\). 
Because changes in \(U\) affect both weight matrices, these equations must be solved jointly.

The projected equations form an autonomous dynamical system in which the current 
reduced state determines the network weights, 
the population learning field, and its projection onto the admissible weight changes. 
Thus, the reduced dynamics are evolved without reference to the full system learning trajectory.

The projection uniquely specifies the instantaneous changes in the represented 
weight matrices, but the corresponding factor velocities are not necessarily unique. 
We resolve this ambiguity by using the pseudoinverse to select the minimum-norm solution. 
For the factors to evolve smoothly, the tangent map must maintain constant rank. 
In particular, when $A=B=0$, variations in $U$ have no first-order effect on the weight matrices. 
Therefore, a positive-rank model with initially vanishing interaction factors requires either a prescribed initial basis 
$U(0)$ or an explicit rank-adaptive initialisation procedure.
Importantly, the products $UA^\top$ and $UB^\top$ have rank at most $L$ before projection,
but their off-diagonal parts can have larger rank after the projection.

\subsubsection{Gaussian evaluation of the population learning field}
\label{app:rl:moments}

\paragraph{Weight derivatives and their correlations with the output trajectories.}

As stated above, the covariance matrix $\Sigma$ characterises the joint
Gaussian distribution of the student and teacher outputs, and
therefore determines the probability of receiving a reward.
To evaluate the learning dynamics, however, we also need
the correlations between these outputs and their derivatives
with respect to the student weights. These correlations determine
how the different weight parameters contribute to the
reward-modulated update.

We consider a scalar entry $w$ of the full-system student
weight matrices or readout vector. By differentiating the
response representation of $\lambda_t$ results in
\begin{equation}
e_{t,w}=\frac{\partial\lambda_t}{\partial w}
=\sum_{j=1}^{t}\frac{\partial\boldsymbol\varphi_{t-j}}{\partial w}\,\mathbf x_j.
\label{app:rl:marked}
\end{equation}
Here we take the derivative with respect to the original
weight parameter, that is, before imposing the reduced connectivity
representation. 

At fixed network weights, both $e_{t,w}$ and the output
trajectory vector $Z$ are linear functions of the same
Gaussian input sequence. They are therefore jointly Gaussian.
To characterise their correlations, we introduce the
cross-covariance row vector
\begin{equation}
C_{t,w}=\operatorname{Cov}(e_{t,w},Z\mid\theta)
\in\mathbb R^{1\times 2T},
\end{equation}
and by exploiting the independence of the inputs at different time steps,
we express its entries in terms of the
impulse responses
\begin{align}
(C_{t,w})_v &=\sum_{j=1}^{\min(t,v)}
\frac{\partial\boldsymbol\varphi_{t-j}}{\partial w} \boldsymbol\varphi_{v-j}^{\top},
\\
(C_{t,w})_{T+v} &=\sum_{j=1}^{\min(t,v)} \frac{\partial\boldsymbol\varphi_{t-j}}{\partial w}
(\boldsymbol\varphi_{v-j}^{*})^{\top}.
\label{app:rl:marked_cov}
\end{align}
The first expression describes correlations with the student
outputs, while the second describes correlations with the
teacher outputs. Of course, we differentiate only the student responses, 
since the teacher remains fixed over learning.

These quantities are different from the derivatives of the output
covariance matrix. For example, differentiating the student
output variance results in
\begin{equation}
\frac{\partial\Lambda_{tt}}{\partial w}=2(C_{t,w})_t,
\end{equation}
because the derivative acts on both factors in
$\Lambda_{tt}=\langle\lambda_t^2\mid\theta \rangle$.
Thus, although the output covariance determines the reward
statistics, the cross-covariances $C_{t,w}$ provide the
additional information required to evaluate the learning field.
They are computed entirely from the current network weights
and their response derivatives.

\paragraph{Gaussian moments associated with successful episodes.}

We first consider the contribution to learning from episodes
in which the student agrees with the teacher at every time
step. This event corresponds to the agreement region
\begin{equation}
\mathcal A_T =\left\{z\in\mathbb R^{2T}:z_tz_{T+t}>0,\quad t=1,\ldots,T\right\},
\end{equation}
with the associated success indicator  $I_T$.

The  contribution to the update of a parameter
$w$ involves the expectation
$\langle I_Ty_te_{t,w}\mid\theta \rangle$.
To directly evaluate this expectation would require integrating
over both the output trajectories and their weight derivatives.
However, the joint Gaussian property allows us to eliminate the latter.

We first introduce the vector that can be understood as the the action-weighted first moment over 
successful trajectories
\begin{equation}
\mathbf v_t(\Sigma) =\Bigg \langle Z I_Ty_t\mid\theta \Bigg \rangle
= \int_{\mathcal A_T}z\,\operatorname{sgn}(z_t)\,\mathrm d\gamma_\Sigma(z),
\label{app:rl:vmark}
\end{equation}
where $\gamma_\Sigma$ denotes the centered Gaussian measure
with covariance $\Sigma$.

Since $(e_{t,w},Z)$ are jointly Gaussian, their conditional
mean is linear in $Z$
\begin{equation}
\langle e_{t,w}\mid Z,\theta \rangle =C_{t,w}\Sigma^\dagger Z.
\end{equation}
Here $\Sigma^\dagger$ denotes the Moore-Penrose
pseudoinverse, which also covers singular covariance matrices.
For nonsingular $\Sigma$, it reduces to the ordinary inverse.

Taking the expectation over the successful trajectories~\citep{marsaglia1964conditional}
therefore gives
\begin{align}
\langle \mathcal I_Ty_te_{t,w}\mid\theta \rangle
&= \langle \mathcal I_Ty_t\, \langle e_{t,w}\mid Z,\theta \rangle \mid\theta \rangle \nonumber\\
&= C_{t,w}\Sigma^\dagger \langle Z \mathcal I_Ty_t\mid\theta \rangle \nonumber\\
&= C_{t,w}\Sigma^\dagger\mathbf v_t(\Sigma).
\label{app:rl:marked_integral}
\end{align}

This expression separates the two ingredients of the
reward-modulated update. The vector $\mathbf v_t(\Sigma)$
captures the statistics of the trajectories satisfying the
agreement condition, while $C_{t,w}$ determines how a
particular weight parameter contributes to the output
trajectory. Importantly, the calculation uses the original
Gaussian distribution restricted to the agreement region;
the distribution conditioned on successful episodes is
generally not itself Gaussian.

\paragraph{Complete population learning field.}

The reward contains both a contribution from successful
episodes and a constant penalty
$$G=(r_1+r_2)I_T-r_2.$$
Consequently, the population learning field contains two
expectations. The first has been obtained above. For the
second, Gaussian conditioning on the scalar output
$\lambda_t$ yields
\begin{equation}
\Big\langle y_te_{t,w}\mid\theta \Big\rangle=
\sqrt{\frac{2}{\pi}}\, \frac{(C_{t,w})_t}{\sqrt{\Lambda_{tt}}},
\end{equation}
provided $\Lambda_{tt}>0$.

Combining these results, the population learning field for
each scalar weight parameter $w$ becomes
\begin{equation}
\greymath{
F_w =\frac{1}{T}\sum_{t=1}^{T}
\left[ (r_1+r_2) C_{t,w}\Sigma^\dagger\mathbf v_t(\Sigma) -r_2\sqrt{\frac{2}{\pi}}\,
\frac{(C_{t,w})_t}{\sqrt{\Lambda_{tt}}}\right].
}
\label{app:rl:full_moment}
\end{equation}

The first term describes the update associated with
successful episodes, while the second arises from the
constant reward penalty. For the learning rule we consider
here, the latter is generally nonzero because the output
sign and its weight derivative are correlated.

Eq.~\ref{app:rl:full_moment} determines every
component of the full population learningfields
$F_x$, $F_h$, and $\mathbf f_c$, and by evaluating these fields
at the weights specified by the reduced representation
and applying the tangent-space projection results in the
reduced learning equations derived above.

The remaining quantities are Gaussian expectations over
the output trajectories. Their numerical evaluation, by
quadrature or sampling, is separate from the approximation
we introduced by the reduced connectivity representation.

\subsubsection{Learning observables and consistency checks}
\label{app:rl:observables}

\paragraph{Performance from the output correlations.}

The reduced learning equations describe the evolution of
the network weights. To relate these dynamics to task
performance, we reconstruct the student responses
at each reduced state and employ them to compute the joint
student-teacher covariance matrix.

The correlation between the student and teacher outputs
at time $t$ is
\begin{equation}
\rho_t =\frac{M_{tt}}{\sqrt{\Lambda_{tt}N_{tt}}}.
\end{equation}
For jointly Gaussian outputs with nonzero variances,
the probability that their signs agree is
\begin{equation}
p_t =\mathbb P(y_t=y_t^*\mid\theta) =\frac12+\frac{1}{\pi}\arcsin\rho_t.
\end{equation}
We use the mean agreement probability
\begin{equation}
\bar p=\frac1T\sum_{t=1}^{T}p_t
\label{app:rl:accuracy}
\end{equation}
as a measure of average prediction accuracy within an episode.

Notice that these marginal probabilities do not, in general, determine
the probability of success over the entire episode. Since
recurrence introduces correlations between outputs at
different time points, the probability of agreement at every
step must be evaluated from their joint distribution.

\paragraph{Response alignment and episode success.}

We also monitor the alignment between the student and
teacher responses at zero time-lag
\begin{equation}
\rho_0 = \frac{ \boldsymbol\varphi_0 (\boldsymbol\varphi_0^*)^\top }
{\|\boldsymbol\varphi_0\| \|\boldsymbol\varphi_0^*\|}.
\label{app:rl:rho0}
\end{equation}
With zero initial recurrent states, the output at the first
time step depends only on the current input, so that
$\rho_0=\rho_1$. The subscript in $\rho_0$ denotes the
response lag, rather than learning time.

The episode success probability is
\begin{equation}
P_T=\mathbb P(\mathcal I_T=1\mid\theta).
\end{equation}
For $P_{T-1}>0$, the ratio
$$\frac{P_T}{P_{T-1}}$$
gives the conditional probability of agreement at the
final step, given agreement at all preceding steps.
We evaluate both probabilities on the same network
weights. For a finite episode length, this ratio is not
necessarily equal to an asymptotic persistence eigenvalue.

To quantify the escape from an initially low-performance
regime, we specify an observable $\mathcal O$ and a
threshold $\mathcal O_{\rm th}$, and define the \textbf{escape
time} as
\begin{equation}
\tau = \inf\left\{ \varsigma: \mathcal O(S_L(\varsigma)) \geq\mathcal O_{\rm th} \right\}.
\end{equation}
If the threshold is never reached, we set $\tau=\infty$.
This definition allows us to compare escape times
consistently across the full and the reduced models.

\paragraph{Diagonal observables and their relation to the scalar theory.}

The diagonal components of the reduced representation
also allow us to keep track of the quantities used in the
$L=0$ family of models, that admits a mode-wise description. 
For each directly driven
coordinate $m=1,\ldots,r$, we define
\begin{equation}
g_m=a_mc_m,\qquad
Q_m=g_m^2,\qquad
R_m=g_mg_m^*,\qquad
\Delta_m=c_m^2-a_m^2,
\label{app:rl:diagonal_obs}
\end{equation}
where
$$g_m^*=(W_x^*)_{mm}c_m^*$$
is a fixed teacher quantity defined in the chosen
coordinates.

The product $g_m$ quantifies the contribution of the
diagonal input coefficient and readout weight to the
output. The quantities $Q_m$ and $R_m$ respectively
describe its squared magnitude and its overlap with
the corresponding teacher reference coefficient,
while $\Delta_m$ measures the difference between the
squared readout and input weights.

These quantities provide a direct connection with the
diagonal theories encountered in supervised settings~\citep{proca2025learning,williamsdynamics}, but their interpretation changes when
the factorised interactions are present. The full
response vectors then depend on both the diagonal
and factorised components, and not on the diagonal
elements of the matrix that would constitute its eigenvalue. 
Moreover, when the teacher
is not diagonal, $g_m^*$ is only a coordinate-specific
reference quantity, rather than the complete teacher
response to input coordinate $m$.

The diagonal quantities therefore are useful
observables, but they do not form an autonomous
set of order parameters under the considered reward-driven learning update.

Their evolution follows directly from the projected
learning equations
\begin{equation}
\begin{aligned}
\dot g_m &=c_m(F_x)_{mm}+a_m(\mathbf f_c)_m,\\
\dot Q_m &=2g_m\dot g_m,\\
\dot R_m &=g_m^*\dot g_m,\\
\dot\Delta_m &=2c_m(\mathbf f_c)_m-2a_m(F_x)_{mm}.
\end{aligned}
\label{app:rl:obs_drift}
\end{equation}
These expressions allow the diagonal observables to
be monitored alongside the full response statistics.
At positive factor rank, $\Delta_m$ does not remain
conserved.

\paragraph{Recovery of the diagonal model.}

We can recover a diagonal description akin to ~\cite{saxe2013exact,williamsdynamics} as the $L=0$
member of the reduced representation. To make the
connection explicit, we consider first $N_x\geq N_h$,
so that
$$W_x=\mathcal D_x(\mathbf a),
\qquad
W_h=\operatorname{Diag}(\mathbf b).$$
The output pre-activation then separates into
independent input-history contributions,
\begin{equation}
\lambda_t=\sum_{m=1}^{N_h}g_m\zeta_t^m,
\qquad
\zeta_t^m=\sum_{j=1}^{t}b_m^{t-j}x_{j,m}.
\end{equation}
The derivative of each input-history term with
respect to the recurrent coefficient is
\begin{equation}
\dot \zeta_t^m =\frac{\partial\zeta_t^m}{\partial b_m}
=\sum_{j=1}^{t-1}(t-j)b_m^{t-j-1}x_{j,m}.
\end{equation}

Consequently, the derivatives of the output with
respect to the diagonal parameters are
\begin{equation}
\frac{\partial\lambda_t}{\partial a_m}=c_m\zeta_t^m,\qquad
\frac{\partial\lambda_t}{\partial c_m}=a_m\zeta_t^m,\qquad
\frac{\partial\lambda_t}{\partial b_m}=a_mc_m\dot \zeta_t^m.
\end{equation}
By introducing the reward-weighted moments
\begin{equation}
E_m=\Bigg\langle G\sum_{t=1}^{T}y_t\zeta_t^m \Bigg\rangle,
\qquad
J_m=\Bigg \langle G\sum_{t=1}^{T}y_t\dot \zeta_t^m \Bigg \rangle,
\end{equation}
we obtain
\begin{equation}
\dot a_m=\frac{c_m}{T}E_m,\qquad
\dot c_m=\frac{a_m}{T}E_m,\qquad
\dot b_m=\frac{a_mc_m}{T}J_m.
\label{app:rl:L0}
\end{equation}

An immediate consequence is that
\begin{equation}
\frac{\de}{\de\varsigma}(c_m^2-a_m^2)=2c_m\dot c_m-2a_m\dot a_m=0.
\end{equation}
Thus, the quantity $\Delta_m$ is conserved in
the diagonal model.

For the particular initialisation $a_m=c_m$,
this equality is preserved by the dynamics.
In this case $g_m=a_m^2=\sqrt{Q_m}$, and the
equations reduce further to
\begin{equation}
\dot Q_m=\frac{4Q_m}{T}E_m,\qquad
\dot R_m=\frac{2R_m}{T}E_m,\qquad
\dot b_m=\frac{\sqrt{Q_m}}{T}J_m.
\end{equation}

The condition $\Delta_m=0$ alone is not sufficient
to select this branch, since it also allows
$a_m=-c_m$. More generally, the signed gain
$g_m=a_mc_m$ must be retained.

This establishes the diagonal equations as a
limiting case of our considered projected model. 
However, under the considered linearised REINFORCE
update the diagonal description is not preserved over learning.

\paragraph{Feedforward limit.}

We can evaluate our theory when
both the student and teacher recurrent matrices
vanish, $W_h=W_h^*=0$, which is similar in vein to ~\cite{patel2025rl}. 
Their outputs then depend
only on the current inputs
\[
\lambda_t=\mathbf c^\top W_x\mathbf x_t,
\qquad
\nu_t=(\mathbf c^*)^\top W_x^*\mathbf x_t.
\]
Since the inputs are independent across time,
the teacher-student output pairs are also
independent across time. The agreement probability
is constant, and the episode success probability
factorises similar to ~\cite{patel2025rl} 
\begin{equation}
P_T=\mathfrak p^T,\qquad
\mathfrak p=\frac12+\frac{1}{\pi}\arcsin\rho_0.
\end{equation}

This simplification of the output statistics does
not imply that the derivatives with respect to
recurrent weights vanish. Indeed, for $t\geq2$,
\begin{equation}
\nabla_{W_h}\lambda_t
=\mathbf c(W_x\mathbf x_{t-1})^\top.
\end{equation}
The derivative describes the effect of introducing
a recurrent connection, even when the current
recurrent matrix is zero.

Nevertheless, when both networks are feedforward,
the corresponding population update vanishes.
The agreement event is invariant under a
simultaneous sign reversal of the student and
teacher outputs within any one time step,
whereas the preceding input changes sign.
Averaging over the independent Gaussian inputs
therefore cancels the recurrent update.

Thus, the feedforward limit provides a check
on the reward statistics and the population
learning field. 

\paragraph{Assessing the accuracy of the reduced dynamics.}

Finally, we evaluate the projected model
against the full network learning dynamics.

At any reduced state, the residual
matrices $E_x$ and $E_h$ defined in
Eq.~\eqref{app_eq:rl:residuals} quantify the
components of the population learning field
that cannot be reproduced by the admissible
factor velocities. We define a normalised projection
residual  as
\begin{equation}
\epsilon_{\rm proj}=\frac{\left(\|E_x\|_F^2+\|E_h\|_F^2\right)^{1/2}}{
\left(\|F_x\|_F^2+\|F_h\|_F^2+\|\mathbf f_c\|_2^2\right)^{1/2}},
\end{equation}
whenever the denominator is nonzero.
This quantifies the fraction of the instantaneous
population learning field discarded (not accounted for in) by the
projection.

We therefore compare independently integrated
reduced and unrestricted trajectories using
the full response vectors, the agreement
probabilities $\bar p$ and $P_T$, and escape
times defined by the same threshold criterion.

Approximating the
full-model weight matrices at selected learning
times quantifies how well the reduced representation
can describe an existing trajectory. On the other hand, integrating
the projected equations and comparing their
predictions with unrestricted learning tests
whether the reduced dynamics provide an
accurate autonomous description.

\subsection{Invariant balances and the diagonal sign constraint}
\label{app:dynsys_balance}

\paragraph{A conserved matrix of the unrestricted flow.}
For an invertible hidden-coordinate change,
\begin{equation}
 (W_x,W_h,\mathbf c)\longmapsto(SW_x,SW_hS^{-1},S^{-\top}\mathbf c),
 \label{eq:ds_similarity}
\end{equation}
every episode's preactivations are unchanged. We differentiate this invariance at
$S=I+\epsilon K$ and weight the resulting identity by the episode coefficients of
the linearised update, treating these coefficients as constant during differentiation.
Because $K$ is arbitrary, the episode field and its population average satisfy
\begin{equation}
 W_xF_x^\top+W_hF_h^\top-F_h^\top W_h-\mathbf f_c \mathbf c^\top=0.
 \label{eq:ds_balance_identity}
\end{equation}
Adding its transpose gives
\begin{equation}
 \mathcal M=W_xW_x^\top+W_hW_h^\top-W_h^\top W_h-\mathbf c\mathbf c^\top,
 \qquad \dot{\mathcal M}=0.
 \label{eq:ds_conserved_matrix}
\end{equation}
This conservation law follows from output invariance and the use of a 
common Euclidean learning metric, without requiring $F$ to be the gradient 
of expected reward. It also holds for finite-batch updates computed 
from exact output derivatives. However, a finite Euler step introduces 
an $O(\eta^2)$ change in the conserved balance. Using different learning 
rates across weight blocks, or introducing regularisation, 
clipping, or inexact projection, can also break these identities.

The projected shared-subspace dynamics do not necessarily conserve the 
full matrix $\mathcal M$. However, the represented family remains invariant 
under diagonal rescalings of the hidden coordinates, whose generators lie 
in the admissible tangent space. Because the exact projection residual is 
orthogonal to these directions, 
the projected dynamics conserve $\operatorname{diag}\mathcal M$ 
and therefore $\operatorname{tr}\mathcal M=|W_x|F^2-|\mathbf c|^2$. 
At positive factor rank, 
this does not imply conservation of each $c_m^2-a_m^2$, 
since the diagonal entries $\mathcal M{mm}$ 
also depend on off-diagonal row and column norms.

\paragraph{The balanced diagonal sign constraint.}
For $L=0$, the recurrent connectivity is diagonal and
$\mathcal M_{mm}=a_m^2-c_m^2=-\Delta_m$ on directly driven coordinates.
The scalar equations already given for this family conserve $\Delta_m$.
On the positive balanced branch $a_m=c_m$, they further preserve
\begin{equation}
 g_m=a_mc_m=a_m^2\geq0.
 \label{eq:ds_positive_gains}
\end{equation}
The boundary $a_m=c_m=0$ is invariant, and independent diagonal retuning cannot
produce a negative gain from this branch.
If the teacher gain $g^*$ has at least one positive entry, 
the zero-lag alignment consequently
satisfies
\begin{equation}
 \rho_0\leq\max_{g\geq0,\,g\neq0} \frac{g^\top g^*}{\|g\|\|g^*\|}
       =\frac{\|(g^*)_+\|}{\|g^*\|}.
 \label{eq:ds_sign_ceiling}
\end{equation}
The bound follows from $g^\top g^*\leq g^\top(g^*)_+$ and Cauchy--Schwarz,
with equality attained for $g$ proportional to $(g^*)_+$.
For $g^*=(1,-1)^\top$ this gives $1/\sqrt2$.
It is a constraint on this balanced diagonal branch, not on every diagonal
initialisation. The benchmark threshold $\rho_0=0.5$ lies below this ceiling.
Allowing unrestricted input directions removes this particular nonnegative-gain
constraint, but does not by itself prove convergence to perfect imitation.

\subsection{Response-equivalent networks and a matrix-state transformation}
\label{app:dynsys_realization}

The invariance in Eq.~\ref{eq:ds_similarity} preserves the response vectors,
 reward statistics, and action sequences for any given observation history. 
 However, networks with identical responses do not necessarily follow 
 the same learning trajectories. 
 Indeed, the full network population field at the transformed state satisfies
\begin{equation}
 F_x'=S^{-\top}F_x,\qquad
 F_h'=S^{-\top}F_hS^\top,\qquad
 f_c'=Sf_c.
 \label{eq:ds_metric_transform}
\end{equation}
These inverse-transpose transformations generally differ 
from the pushforward of weight velocities under 
Eq.~\ref{eq:ds_similarity}, 
with equivariance guaranteed only for orthogonal transformations $S$. 
Thus, networks with identical input–output mappings can have different 
output derivatives and follow different learning trajectories. 
This distinction explains why the population learning field must 
account for 
cross-covariances between outputs and their weight derivatives.

\subsection{The quadratic correction in response coordinates}
\label{app:general_J}

We consider the common scaling $W_h=\epsilon\overline W_h$ and
$W_h^*=\epsilon\overline W_h^*$, with fixed input maps and readouts.
Then the response vector of the student is of order $\epsilon^k$ $\boldsymbol\varphi_k=O(\epsilon^k)$ and likewise for the teacher.
Let $q=\|\boldsymbol\varphi_0\|^2>0$,
$q_*=\|\boldsymbol\varphi_0^*\|^2>0$, and
$\rho_0=\boldsymbol\varphi_0(\boldsymbol\varphi_0^*)^\top/\sqrt{qq_*}$,
with $|\rho_0|<1$. We define the \textbf{dominant adjacent-time correlations}
\begin{equation}
 \begin{aligned}
 \kappa_1&=\frac{\boldsymbol\varphi_0\boldsymbol\varphi_1^\top}{q},&
 \kappa_2&=\frac{\boldsymbol\varphi_0(\boldsymbol\varphi_1^*)^\top}{\sqrt{qq_*}},\\
 \kappa_3&=\frac{\boldsymbol\varphi_0^*\boldsymbol\varphi_1^\top}{\sqrt{qq_*}},&
 \kappa_4&=\frac{\boldsymbol\varphi_0^*(\boldsymbol\varphi_1^*)^\top}{q_*}.
 \end{aligned}
 \label{app:general_lag1}
\end{equation}
These are the $O(\epsilon)$ parts of the correlations of
$(\lambda_t,\nu_t)$ with $(\lambda_{t+1},\nu_{t+1})$, in that order.
The $O(\epsilon^2)$ within-time correlation shift is
\begin{equation}
 \delta\rho = \frac{\boldsymbol\varphi_1(\boldsymbol\varphi_1^*)^\top}{\sqrt{qq_*}}
 -\frac{\rho_0}{2}\left( \frac{\|\boldsymbol\varphi_1\|^2}{q} 
 +\frac{\|\boldsymbol\varphi_1^*\|^2}{q_*}\right).
 \label{app:general_delta}
\end{equation}
For zero resets this shift occurs at each $t\geq2$ to the order considered, while
there is no shift at $t=1$. Thhis shift does not necessarily vanish when $\rho_0=0$.

To obtain the contribution from adjacent time blocks, we define the indicator
$g(z)=\mathbf{1}_{\{z_1z_2>0\}}$ and consider a normalised
zero-recurrence output pair $z\sim\mathcal N(0,R_\rho)$, where
$$R_\rho= \begin{pmatrix}1&\rho\\ \rho&1\end{pmatrix},
\qquad
K= \begin{pmatrix}\kappa_1&\kappa_2\\ \kappa_3&\kappa_4\end{pmatrix}.$$
Here $K$ is the dominant cross-covariance between neighboring
normalised output pairs. Gaussian covariance distributional differentiation
\citep{voigtlaender2017general} results in
$$H_\rho=\langle \nabla^2g(z) \rangle =\frac{1}{\pi\sqrt{1-\rho^2}}
\begin{pmatrix}-\rho&1\\1&-\rho\end{pmatrix}.$$
Equivalently, we may first smooth $g$ and remove the smoothing
after Gaussian integration. Since $\langle\nabla g(z) \rangle=0$,
the first-order cross-block contribution vanishes. The quadratic
contribution at $\rho=\rho_0$ is
$$\mathcal J_{\mathrm{temp}} =\frac12\sum_{i,j,k,l=1}^{2}
K_{ij}K_{kl}(H_{\rho_0})_{ik}(H_{\rho_0})_{jl}
=\frac12\operatorname{tr} \!\left(H_{\rho_0}K H_{\rho_0}K^\top\right).$$
The within-time shift changes the marginal agreement probability
by $\delta\mathfrak p=\delta\rho/(\pi\sqrt{1-\rho_0^2})$.
Combining this contribution with the adjacent-time term gives
$\mathcal J=\mathfrak p\,\delta\mathfrak p+
\mathcal J_{\mathrm{temp}}$, namely

\begin{equation}
 \mathcal J=\frac{\mathfrak p\,\delta\rho}{\pi\sqrt{1-\rho_0^2}}
 +\frac{\mathcal F(\boldsymbol\kappa,\rho_0)}{\pi^2(1-\rho_0^2)},
 \qquad \mathfrak p=\frac12+\frac{\arcsin\rho_0}{\pi},
 \label{app:general_J_formula}
\end{equation}
where
\begin{equation}
 \mathcal F(\boldsymbol\kappa,\rho)=
 \frac{\rho^2}{2}\sum_{i=1}^4\kappa_i^2+\kappa_1\kappa_4+\kappa_2\kappa_3
 -\rho(\kappa_1\kappa_2+\kappa_1\kappa_3+  \kappa_2\kappa_4+\kappa_3\kappa_4).
 \label{app:general_polynomial}
\end{equation}

\paragraph{Agreement-weighted geometry of the quadratic correction.}
To understand how lag-one responses influence reward availability, 
we express $\mathcal J$ in terms of how the preceding input contributes 
to the current student and teacher outputs. 
Under the weak-recurrence assumptions introduced above, 
we reproduce here the agreement
indicator and define \textbf{the agreement-weighted input covariance} $\Omega$
\begin{equation}
\chi_0(\mathbf x)=\mathbf 1\!\left\{(\boldsymbol \varphi_0\mathbf x)(\boldsymbol \varphi_0^*\mathbf x)>0\right\},
\qquad
\Omega=\left\langle\chi_0(\mathbf x)\mathbf x\mathbf x^\top\right\rangle.
\label{eq:agreement_weighted_input_moment}
\end{equation}
Here $\mathbf x\sim\mathcal N(0,I_{N_x})$, and $\chi_0$ selects inputs 
that produce agreement in the feedforward network. 
By sign symmetry, their conditional mean vanishes, so the agreement-weighted input covariance is
$\Omega=\mathfrak p\,\operatorname{Cov}(\mathbf x\mid\chi_0=1)$.

With dynamics resetting to zero at the begining of each episode, 
the first decision agrees whenever $\chi_0(\mathbf x_1)=1$. 
Conditioned on $\mathbf x_1$, the normalised second-step preactivations 
$\lambda_2/\sqrt q$ and $\nu_2/\sqrt{q^*}$ have unit variances, 
correlation $\rho_0$, and means
\begin{equation*}
m=\frac{\boldsymbol \varphi_1\mathbf x_1}{\sqrt q},
\qquad
m^*=\frac{\boldsymbol \varphi_1^*\mathbf x_1}{\sqrt{q^*}}.
\end{equation*}
Expanding their agreement probability around zero means results in
\begin{equation*}
\begin{aligned}
\mathbb P(\lambda_2\nu_2>0\mid\mathbf x_1)
={}\mathfrak p+\frac{mm^*-\frac{\rho_0}{2}\bigl(m^2+(m^*)^2\bigr)}
{\pi\sqrt{1-\rho_0^2}}+O\!\left((|m|+|m^*|)^4\right).
\end{aligned}
\end{equation*}
Odd orders vanish under simultaneous reversal of both means. 
We multiply by $\chi_0(\mathbf x_1)$ and average which results in
$P_2=\mathfrak p^2+\mathcal J+O(\epsilon^4)$, with

\begin{equation}
\mathcal J= \frac{1}{\pi\sqrt{1-\rho_0^2}}
\left[ \textcolor{crosscolor}{\frac{\boldsymbol\varphi_1\Omega(\boldsymbol\varphi_1^*)^\top}{\sqrt{qq^*}}}
-\frac{\rho_0}{2}\left(\textcolor{studentcolor}{\frac{\boldsymbol\varphi_1\Omega\boldsymbol\varphi_1^\top}{q}}
+ \textcolor{teachercolor}{\frac{\boldsymbol\varphi_1^*\Omega(\boldsymbol\varphi_1^*)^\top}{q^*}}
\right) \right].
\label{eq:agreement_weighted_persistence_correction}
\end{equation}
This is the same quadratic coefficient obtained above.
The \textcolor{crosscolor}{cross teacher-student term} captures whether an input 
that led to agreement 
at one time step contributes with the same sign to the 
subsequent student and teacher outputs. 
The \textcolor{studentcolor}{student} and
\textcolor{teachercolor}{teacher quadratic terms} penalise the squared magnitudes 
of these contributions,
 normalised by the instantaneous output variances. 

 \textbf{For $\rho_0>0$, the cross term must outweigh these penalties 
 for $\mathcal J$ to be positive. 
 The correction therefore depends on both the alignment 
 and relative strength of the lag-one responses, 
 weighted by inputs that produced agreement at the preceding step. }

 For nonzero lag-one responses, we define the agreement-weighted magnitudes
 $$R^2 = \frac{\boldsymbol\varphi_1 \Omega \boldsymbol\varphi_1^\top}{q},
 \qquad
 (R^*)^2 = \frac{\boldsymbol\varphi_1^* \Omega (\boldsymbol\varphi_1^*)^\top}{q^*},$$
 and their normalised overlap
 $$\alpha_\Omega =\frac{\boldsymbol\varphi_1 \Omega (\boldsymbol\varphi_1^*)^\top}
 {\sqrt{(\boldsymbol\varphi_1 \Omega \boldsymbol\varphi_1^\top)
 (\boldsymbol\varphi_1^* \Omega (\boldsymbol\varphi_1^*)^\top) }}.$$
 In terms of these quantities, the correction is positive if 
 \begin{equation}
  \greenmath{
 \mathcal J > 0 \quad\Longleftrightarrow\quad \alpha_\Omega > \frac{\rho_0}{2}
 \left(\frac{R}{R^*}+\frac{R^*}{R}\right).}
 \label{eq:persistence_alignment_criterion}
 \end{equation}
 When the zero-lag overlap is positive $\rho_0>0$, a difference
  between the lag-one
 response magnitudes imposes the requirement of Eq.~\ref{eq:persistence_alignment_criterion} on their alignment.
 However, when these magnitudes are equal, the positive correction condition simplifies into
 $\alpha_\Omega>\rho_0$, i.e. into a comparison of the zero-lag response
 alignment with the cross teacher-student term.
 Thereby, the effect of weak recurrence on response availability depends both
 on how closely aligned the teacher and student responses are, but also on the
 relative strength with which the preceding
 input contributes to their outputs.

\paragraph{Extension to a finite horizon.}
With zero recurrent connectivity, the joint trajectory distribution factorises
over the pairs $(\lambda_t,\nu_t)$, since each pair depends only
on the independent input $\mathbf x_t$. The agreement indicator
for each pair is invariant under
$(\lambda_t,\nu_t)\mapsto(-\lambda_t,-\nu_t)$.
The $O(\epsilon)$ covariance correction introduces correlations 
between preactivation pairs at successive time steps, 
$(\lambda_t,\nu_t)$ and $(\lambda_{t+1},\nu_{t+1})$. 
However, its first-order contribution vanishes by the sign symmetry of each pair. 
At second order, corrections involving two distinct intervals, 
$(t,t+1)$ and $(s,s+1)$ with $t\ne s$, also vanish. 
Indeed, their integrands are odd under simultaneous sign reversal of the preactivations 
in at least one pair, 
including when the two intervals share a time step. 
The same symmetry eliminates the linear contribution from lag-two covariance corrections, 
which are themselves of order $O(\epsilon^2)$.
The surviving terms are the square of each
adjacent-time perturbation and the within-time shift at $t=2,\ldots,T$.
There are $T-1$ of each, with the same coefficients to this order, giving
\begin{equation}
 P_T=\mathfrak p^T+(T-1)\mathfrak p^{T-2}\mathcal J+O_T(\epsilon^4).
\end{equation}

\paragraph{Sign reversal of recurrent connectivity.}
For fixed input weights and readouts, by replacing $W_h$
with $-W_h$ results into
$\boldsymbol \varphi_k(-W_h)=(-1)^k\boldsymbol \varphi_k(W_h)$. This equality holds for arbitrary
recurrent matrices. Since the i.i.d.\ Gaussian input
law is invariant under $x_t\mapsto(-1)^t x_t$,
the success probability also satisfies
$$P_T(W_h,W_h^*)=P_T(-W_h,-W_h^*),
\qquad
P_T(W_h,-W_h^*)=P_T(-W_h,W_h^*),$$
with all other network parameters are fixed.
This symmetry eliminates odd powers of $\epsilon$
in Eq.~\ref{eq:persistence_alignment_criterion}. To compare a student with its
sign-reversed counterpart, we introduce \textbf{the sign-reversal persistence log ratio}
\begin{equation}
\begin{aligned}
D_T &=\log\frac{P_T(W_h,W_h^*)}
              {P_T(-W_h,W_h^*)}\\
&=\frac{2(T-1)}{\pi\mathfrak p^2\sqrt{1-\rho_0^2}}\,
\frac{\boldsymbol \varphi_1\Omega(\boldsymbol \varphi_1^*)^\top}{\sqrt{qq^*}}+O_T(\epsilon^4).
\end{aligned}
\end{equation}
Here we evaluate $\boldsymbol \varphi_1$ at $W_h$, and consider the expansion for a specific $T$ under the common
weak-recurrence scaling we used above. The terms
involving the individual lag-one response magnitudes
in Eq.~\ref{eq:agreement_weighted_persistence_correction} cancel, and leave only the
agreement-weighted cross-response overlap. Its sign
determines which one from the sign-reversed pair
has higher reward probability to leading order.

\paragraph{Contributions at zero-lag orthogonality.}
For $\rho_0=0$, the expression in Eq.~\ref{eq:agreement_weighted_persistence_correction}
reduces to
\begin{equation}
\mathcal J= \frac{\kappa_1\kappa_4}{\pi^2} +\frac{\kappa_2\kappa_3}{\pi^2}
+\frac{\boldsymbol \varphi_1(\boldsymbol \varphi_1^*)^\top} {2\pi\sqrt{qq^*}}.
\end{equation}
The first term couples the
autocorrelations of adjacent-time steps of the student and teacher outputs,
the second couples the two cross-network adjacent-time
correlations, while the last one couples their
lag-one response overlaps to the same past input.
For the homogeneous initilisation $W_h=bI$,
$W_h^*=b^*I$ with $\rho_0=0$, only the first
term does not vanish, resulting into $\mathcal J=bb^*/\pi^2$.
For more general recurrent matrices all three terms
contribute, therefore matching or reversing recurrent
coefficients does not by itself determine the sign of the
persistence correction. Future work will specify conditions under which
general recurrent matrices result into a positive persitence correction.

\paragraph{Special cases.}
When $W_h=bI$ and $W_h^*=b^*I$, the coefficients are
${(\kappa_1,\kappa_2,\kappa_3,\kappa_4)=(b,\rho_0b^*,\rho_0b,b^*)}$ and
$\delta\rho=-\rho_0(b-b^*)^2/2$.

For $b=b^*$, $\mathcal J=(1-\rho_0^2)b^2/\pi^2$.
For $\rho_0=0$, $\mathcal J=bb^*/\pi^2$.

More generally, for this homogeneous initialisation setting, the aforementioned quadratic
correction takes the form
\begin{equation}
\mathcal J=\frac{B(\rho_0)bb^* -\frac{\rho_0 A(\rho_0)}{2}(b^2+(b^*)^2) }{\pi\sqrt{1-\rho_0^2}},
\end{equation}
where we have introduced
$$A(\rho_0)=\mathfrak p+ \frac{\rho_0\sqrt{1-\rho_0^2}}{\pi},
\qquad
B(\rho_0)=\rho_0\mathfrak p+ \frac{\sqrt{1-\rho_0^2}}{\pi}.$$
For a zero-lag response alignment $0<\rho_0<1$, maximising $\mathcal J$ with respect
to the student recurrence results into the oprimal recurrent student strength $b_{\mathrm{opt}}$
\begin{equation}
b_{\mathrm{opt}} = \frac{B(\rho_0)}{\rho_0 A(\rho_0)}b^*
= b^*\left[ 1+ \frac{(1-\rho_0^2)^{3/2}} {\rho_0\bigl(\pi\mathfrak p+ \rho_0\sqrt{1-\rho_0^2}\bigr)}
\right].
\label{eq:persistence_optimal_recurrence}
\end{equation}
Notice, that the magnitude of the optimal student recurrence
exceeds that of the teacher $|b_{\mathrm{opt}}|>|b^*|$ whenever $b^*\ne0$.

Interestingly, notice also that this optimum does not coincide with the one
we obtain by the maximising the marginal decision accuracy. To see this more closely,
we consider the same-time preactivation correlation,
\begin{equation}
\rho_t= \rho_0 \frac{\sum_{k=0}^{t-1}(bb^*)^k}
{\sqrt{ \sum_{k=0}^{t-1}b^{2k} \sum_{k=0}^{t-1}(b^*)^{2k} }} \leq \rho_0,
\end{equation}
where the inequality follows from Cauchy-Schwarz inequality.
For $T\ge2$, the mean marginal accuracy $\bar p$ is therefore
maximal when $b=b^*$, while as derived above to maximise the quadratic correction to
episode-success probability we need $b=b_{\mathrm{opt}}$.

This difference reflects the role of temporal dependence in
episode success. Unlike marginal accuracy, episode success
requires agreement to have been established at the preceding
step. Conditioning on this agreement changes how the lag-one
responses contribute to the probability of maintaining it.
As a result, the recurrent coupling that favours reward
availability need not be the one that maximises the accuracy
of individual decisions.

\textcolor{mymaroon}{Importantly, the difference between these two optimal
values of student recurrent magnitude do not
arise from the linearised REINFORCE approximation or the REINFORCE update itself, 
but from
the joint statistics of the student and teacher outputs and
from the requirement that agreement should be maintained throughout the
episode. The episode-level reward constraint can thereby
favour recurrent responses that are different from those responses that maximise
the mean decision accuracy, regardless of the learning rule.
The learning rule only determines whether and how the network evolves
towards either configuration.}

This conclusion however applies at fixed zero-lag responses and to
quadratic order in weak recurrence.

\if False
\subsection{Transfer operator for general recurrent matrices}
\label{app:general_transfer}

At fixed weights, set
\begin{equation}
 z_t=\begin{pmatrix}\mathbf h_{t+1}\\\mathbf h_{t+1}^*\end{pmatrix},\quad
 \mathsf A=\begin{pmatrix}W_h&0\\0&W_h^*\end{pmatrix},\quad
 \Gamma=\begin{pmatrix}W_x\\W_x^*\end{pmatrix}.
\end{equation}
Then $z_{t+1}=\mathsf A z_t+\Gamma\mathbf x_{t+1}$,
$z_1=\Gamma\mathbf x_1$, and $\pi_1=\mathcal N(0,\Gamma\Gamma^\top)$.
Define
$\chi(z)=\mathbf1\{(\mathbf c^\top z_s)((\mathbf c^*)^\top z_*)>0\}$,
where $z_s,z_*$ denote the two recurrent-state blocks. The bounded-measurable
backward operator is
\begin{equation}
 (\mathcal T f)(z)=\chi(z)\,
 \mathbb E_{\mathbf x\sim\mathcal N(0,I_{N_x})}
 [f(\mathsf A z+\Gamma\mathbf x)].
\end{equation}
Iterating the conditional-survival recursion gives exactly
$P_T=\langle\pi_1,\mathcal T^{T-1}\chi\rangle$.
This identity needs neither stability nor a nonsingular one-step covariance.

The reachable space is
$\mathcal H=\operatorname{span}\{\mathsf A^k\operatorname{range}\Gamma:k\geq0\}$.
The covariance added over $\ell$ steps is
\begin{equation}
 W_\ell=\sum_{k=0}^{\ell-1}
 \mathsf A^k\Gamma\Gamma^\top(\mathsf A^\top)^k.
\end{equation}
The first $\ell$ for which this is positive definite on $\mathcal H$ need
not be two. All spectral statements must be made on this reachable space.

For stable $\mathsf A|_{\mathcal H}$, the free process has stationary
Gaussian law $\pi=\mathcal N(0,\Sigma_\infty)$ on $\mathcal H$, with
$\Sigma_\infty=W_\infty$. Work on $L^2(\pi)$, where multiplication by
$\chi$ is bounded. For a controllability index $\ell$, whitening gives
$C_\ell=\Sigma_\infty^{-1/2}\mathsf A^\ell\Sigma_\infty^{1/2}$ and
\[
 I-C_\ell C_\ell^\top
 =\Sigma_\infty^{-1/2}W_\ell\Sigma_\infty^{-1/2}\succ0.
\]
All inverses are taken on $\mathcal H$. Thus the singular values of
$C_\ell$ are less than one, and the free $\ell$-step Gaussian transition
has a square-integrable density relative to $\pi\otimes\pi$.
The nonnegative killed kernel is bounded above by that density, so
$\mathcal T^\ell$ is Hilbert--Schmidt. This establishes power compactness,
not uniqueness of the dominant surviving mode.

For the stated single-exponential asymptotic we additionally require a
simple positive leading eigenvalue $\mu$ separated in modulus from the
remaining spectrum and nonzero overlaps with the survival data. These
properties are conditions on the killed process, not consequences of the
free controllability calculation alone. They must be justified for the
configurations to which the asymptotic is applied.

The reset law can initially be singular relative to $\pi$. To use the
$L^2(\pi)$ spectral expansion, choose $m$ such that $W_m\succ0$ on
$\mathcal H$, and let $\nu_m$ be the law of $z_m$ weighted by survival at
times $1,\ldots,m-1$. Then
$\nu_m\leq\mathcal N(0,W_m)$ and $W_m\preceq\Sigma_\infty$, so its
density relative to $\pi$ belongs to $L^2(\pi)$. For $T\geq m$,
\[
 P_T=\langle\nu_m,\mathcal T^{T-m}\chi\rangle.
\]
The assumed isolated dominant eigenvalue now yields
$P_T=C\mu^{T-1}[1+o(1)]$, with the finite initial segment absorbed into
$C$. This avoids pairing arbitrary $L^2$ representatives directly with a
singular reset law. It also avoids the earlier continuous-function-space
problem: multiplication by the discontinuous indicator generally does not
preserve continuous functions on the full reachable space.

\fi

\section{The transfer operator construction for the persistence rate}
\label{sec:transfer-operator-mu}

The finite-horizon analysis above describes the episode-success probability $P_T$ 
through a 
Gaussian trajectory integral and its expansion in the weak-recurrence regime. 
We now take a different approach, expressing the same probability 
 as the survival probability of a killed Gaussian Markov 
process~\citep{nardo2005connection, maoutsa2022deterministic, maoutsa2021deterministica, azzimonti2018estimating}. 
This formulation applies to arbitrary student and teacher connectivity matrices.

\textbf{Throughout this section, we keep the network parameters fixed, so that the transfer operator describes the trajectory statistics of a given teacher-student pair, 
independently of how their connectivity evolves during learning.}

\subsection{Joint recurrent-state process and survival representation}
\label{sec:transfer-feynman-kac}

\paragraph{Joint Markov state.}
We collect the student and teacher recurrent states associated with the output at
time $t$ into
\begin{equation}
 \boldsymbol \xi_t=\begin{pmatrix}\mathbf h_{t+1}\\
 \mathbf h_{t+1}^* \end{pmatrix} \in\mathbb R^{2N_h}.
 \label{eq:joint_state}
\end{equation}
Using the recurrent dynamics, we have
\begin{equation} 
  \boldsymbol\xi_{t+1}= \mathsf A  \boldsymbol\xi_t+\Gamma\mathbf x_{t+1},
 \qquad
 \mathsf A= \begin{pmatrix}W_h&0\\
                          0&W_h^*
 \end{pmatrix},
 \qquad
 \Gamma =
 \begin{pmatrix}
              W_x\\
              W_x^*
 \end{pmatrix},
 \label{eq:joint_markov}
\end{equation}
where $\mathbf x_{t+1}\sim\mathcal N(0,I_{N_x})$
independently across time. Since both networks are reset at the beginning of
the episode,
\begin{equation}
  \boldsymbol\xi_1=\Gamma\mathbf x_1,
 \qquad
 \pi_1=\mathcal N(0,\Gamma\Gamma^\top)
\end{equation}
on its support.

The student and teacher output pre-activations are linear functions of this joint
state
\begin{equation}
 \lambda( \boldsymbol\xi)=\begin{pmatrix}\mathbf c\\0\end{pmatrix}^{\!\top} \boldsymbol\xi,
 \qquad
 \nu( \boldsymbol\xi)= \begin{pmatrix}0\\\mathbf c^*\end{pmatrix}^{\!\top} \boldsymbol\xi.
 \label{eq:state_preactivations}
\end{equation}
We define the active-set indicator (not killed)
\begin{equation}
 \chi( \boldsymbol\xi)=\mathbf 1\{\lambda( \boldsymbol\xi)\nu( \boldsymbol\xi)>0\},
 \label{eq:alive_indicator}
\end{equation}
which characterises whether student and teacher agree in sign at the current time.

We write then the full-episode success indicator as a product of active set indicators over the  $T$ timesteps
\begin{equation}
  \mathcal I_T=\prod_{t=1}^{T}\chi( \boldsymbol\xi_t).
 \label{eq:indicator}
\end{equation}
Consequently, the probability of success of the episode with length $T$ is expressed as
\begin{equation}
 P_T = \mathbb P\!\left[  \boldsymbol\xi_t\in\mathcal A \text{ for every }t=1,\ldots,T \right],
 \qquad
 \mathcal A = \{ \boldsymbol\xi:\lambda( \boldsymbol\xi)\nu( \boldsymbol\xi)>0\}.
 \label{eq:survival_probability}
\end{equation}
\textbf{Thus episode success is the survival probability of the joint Gaussian
Markov process in the agreement region $\mathcal A$}. The process is killed
when it enters $\mathcal A^{\rm c}$.

\subsection{Killed transfer operator}
\label{sec:killed-transfer-operator}

We denote with $\mathcal L$  the free (unconstrained) Markov propagator,
\begin{equation}
 (\mathcal L f)(\xi) = \Big \langle f(\mathsf A \boldsymbol\xi+\Gamma\mathbf x) \Big \rangle_{\mathbf x},
 \qquad
 \mathbf x\sim\mathcal N(0,I_{N_x}),
 \label{eq:free_markov_operator}
\end{equation}
and let $P_\chi$ denote the multiplication by the agreement indicator $\chi$
\begin{equation}
 (P_\chi f)(\boldsymbol\xi)=\chi( \boldsymbol\xi)f( \boldsymbol\xi).
\end{equation}
The backward killed transfer operator is
\begin{equation}
 \mathcal T=P_\chi\mathcal L, 
 \qquad 
 (\mathcal T f)( \boldsymbol\xi) = \chi( \boldsymbol\xi) 
 \Big \langle f(\mathsf A  \boldsymbol\xi+\Gamma\mathbf x) \Big \rangle_{\mathbf x}.
 \label{eq:transfer_operator}
\end{equation}

To obtain the finite-horizon survival probability for the episode of length $T$, we define
the backward survival function
\begin{equation}
 v_k( \boldsymbol\xi) =
 \Big \langle \prod_{t=k}^{T}\chi( \boldsymbol\xi_t) \,\Big|\,
 \boldsymbol\xi_k= \boldsymbol\xi \Big \rangle_{\mathbf x}.
 \label{eq:backward_survival_function}
\end{equation}
At the terminal time we have $v_T=\chi$, while from the the Markov property we have
\begin{equation}
 v_k=\mathcal T v_{k+1}.
\end{equation}
Therefore, we can re-express the backward survival funciton in terms of repeated applications
 of the killed operator
\begin{equation}
 v_1=\mathcal T^{T-1}\chi,
\end{equation}
and then averaging over the reset distribution results in the identity
\begin{equation}
  \greymath{
 P_T = \left\langle \pi_1,\mathcal T^{T-1}\chi  \right\rangle .
 }
 \label{eq:survival_backward}
\end{equation}

Eq.~\eqref{eq:survival_backward} holds at every finite $T$ without requiring any explicit any
stability assumption. It is simply a reformulation of the same trajectory
orthant probability appearing in the Gaussian description of the outputs.

\subsection{Reachable state space and stationary dynamics}
\label{sec:transfer-functional-analysis}

Because student and teacher are driven by the same observation, the one-step
transition is generally singular in the ambient $2N_h$-dimensional state
space. The appropriate state space is therefore the reachable subspace
\begin{equation}
 \mathcal H = \operatorname{span}
 \left\{ \mathsf A^k\operatorname{range}(\Gamma): k\geq0 \right\}.
 \label{eq:controllable_support}
\end{equation}
All subsequent spectral statements are understood as defined on $\mathcal H$.

The covariance accumulated over $\ell$ transition steps is the
controllability Gramian
\begin{equation}
 W_\ell = \sum_{k=0}^{\ell-1} \mathsf A^k \Gamma\Gamma^\top(\mathsf A^\top)^k.
 \label{eq:finite_gramian}
\end{equation}
We denote by $\ell_c$ a finite controllability index for which
$W_{\ell_c}$ is positive definite on $\mathcal H$.

We assume now that the free joint dynamics are stable on the reachable space,
\begin{equation}
 \rho(\mathsf A|_{\mathcal H})<1,
 \label{eq:stable_recurrence}
\end{equation}
equivalently
$\rho(W_h)<1$ and $\rho(W_h^*)<1$
after restricting to dynamically relevant directions.
The free process then has a unique stationary Gaussian law on $\mathcal H$,
\begin{equation}
 \pi=\mathcal N(0,\Sigma_\infty),
\end{equation}
whose covariance satisfies
\begin{equation}
 \Sigma_\infty = \mathsf A\Sigma_\infty\mathsf A^\top +
 \Gamma\Gamma^\top.
 \label{eq:stationary_lyapunov}
\end{equation}

For any $\ell$,
\begin{equation}
 \Sigma_\infty = \mathsf A^\ell\Sigma_\infty(\mathsf A^\top)^\ell+W_\ell.
 \label{eq:gramian_identity}
\end{equation}
Whitening on $\mathcal H$ gives
\begin{equation}
 C_\ell = \Sigma_\infty^{-1/2} \mathsf A^\ell \Sigma_\infty^{1/2},
\end{equation}
and therefore
\begin{equation}
 I-C_\ell C_\ell^\top = \Sigma_\infty^{-1/2} W_\ell \Sigma_\infty^{-1/2}.
 \label{eq:whitened_gramian}
\end{equation}
For $\ell=\ell_c$, the right-hand side is positive definite, so all
singular values of $C_{\ell_c}$ are strictly below one.

This finite-step smoothing is the operator-theoretic counterpart of
controllability, implying that although the one-step transition may be degenerate, after
$\ell_c$ steps the free Gaussian transition has a nondegenerate density on
the reachable space.

\subsection{Persistence rate}
\label{sec:leading-eigenvalue-persistence}

We consider the free operator and the killed operator on the Hilbert space
$$L^2(\pi)=\left\{f:\mathcal H\to\mathbb C: \int_{\mathcal H}|f(\xi)|^2\,\pi(\de\xi)<\infty\right\},
\qquad
\langle f,g\rangle_\pi=\int_{\mathcal H}\overline{f(\xi)}g(\xi)\,\pi(\de\xi),$$
with measurable functions identified $\pi$-almost everywhere.
Here $\pi=\mathcal N(0,\Sigma_\infty)$ is the stationary Gaussian
law on the reachable subspace $\mathcal H$.
Invariance of $\pi$ and Jensen's inequality imply
$\|Lf\|_{L^2(\pi)}\leq\|f\|_{L^2(\pi)}$.
Multiplication by $\chi$ is also a contraction. Thus
$\mathcal T=P_\chi L:L^2(\pi)\longrightarrow L^2(\pi)$
is a bounded operator with $\|\mathcal T\|\leq1$.

For $\ell\geq\ell_c$, let $k_\ell(\xi,\zeta)$ be the density
of the free $\ell$-step transition relative to $\pi(\de\zeta)$.
The Gaussian kernel and $I-C_\ell C_\ell^\top>0$ give
$$\int_{\mathcal H}\!\int_{\mathcal H}
k_\ell(\xi,\zeta)^2\,\pi(d\xi)\pi(d\zeta) =\det\nolimits_{\mathcal H}
\!\left(I-C_\ell C_\ell^\top\right)^{-1}<\infty.$$

A singular-value decomposition of $C_\ell$ reduces this identity
to a product of one-dimensional Gaussian integrals.
The kernel of $\mathcal T^\ell$ is nonnegative and bounded above
by $k_\ell$, since killing only removes trajectories.
Thus $\mathcal T^\ell$ is a Hilbert-Schmidt operator and
$\mathcal T$ is power compact on $L^2(\pi)$.

We now state the additional spectral conditions needed to obtain a single
asymptotic persistence rate. Power compactness of the transition operator
alone does not guarantee a unique dominant surviving mode. We therefore
assume that, on the alive part of $\mathcal H$, the killed process satisfies
the usual positivity and mixing conditions required for a simple isolated
dominant eigenvalue~\citep{collet2012quasi, champagnat2016exponential}.

Under these conditions, $\mathcal T$ has a real positive eigenvalue
$\mu$ equal to its spectral radius, separated in modulus from the remaining
spectrum
\begin{equation}
 \mathcal T\psi=\mu\psi, \qquad
 \mathcal T^\dagger\widetilde\psi =\mu\widetilde\psi.
 \label{eq:dominant_eigenobjects}
\end{equation}
The corresponding right and left eigenobjects can be chosen positive on the
surviving state space.

The reset distribution $\pi_1$ can be singular with respect to the stationary
law $\pi$. To avoid applying an $L^2(\pi)$ spectral representation directly
to this singular measure, we choose an episode-time index $m\geq\ell_c$ and absorb the first $m-1$
survival steps into the finite measure
\begin{equation}
 \nu_m(B) = \Big \langle \mathbf 1\{\boldsymbol \xi_m\in B\}
 \prod_{t=1}^{m-1}\chi(\boldsymbol \xi_t)\Big\rangle.
\end{equation}
Its free Gaussian envelope has covariance $W_m$, which is nondegenerate on
$\mathcal H$. For $T\geq m$,
\begin{equation}
 P_T = \left\langle \nu_m,\mathcal T^{T-m}\chi \right\rangle .
\end{equation}
The dominant spectral mode then yields
\begin{equation}
 \greymath{
 P_T = C\mu^{T-1} \left[1+o(1)\right], \qquad T\to\infty, }
 \label{eq:transfer_asymptotic}
\end{equation}
where the finite initial segment is absorbed into the positive prefactor $C$.
We assume the normalisation of the operator eigenfunctions
$\langle\widetilde\psi,\psi\rangle_\pi=1$, 
so that the dominant
spectral contribution has the form
$\mathcal T^n f \simeq \mu^n\psi\, \langle\widetilde\psi,f\rangle_\pi,$
i.e. $$  P_T \simeq \mu^{T-m} \langle\nu_m,\psi\rangle \langle\widetilde\psi,\chi\rangle_\pi.  $$
and thereby
the prefactor is
$$C=\mu^{1-m} \langle\nu_m,\psi\rangle \langle\widetilde\psi,\chi\rangle_\pi.$$

We assume that the reset law distribution has nonzero overlap with the
dominant surviving mode, so that $C>0$.

Equivalently,
\begin{equation}
 \greenmath{
 \mu = \lim_{T\to\infty} \frac{P_{T+1}}{P_T}, }
 \label{eq:mu_survival_ratio}
\end{equation}
whenever the stated dominant-eigenvalue conditions hold.

\textbf{Thus $\mu$ is the exponential persistence rate of agreement}. It describes
the large-horizon statistics of a fixed pair of networks and is different from finite-horizon conditional probability unless the latter
has converged to this limit.

\paragraph{Feedforward limit.}
In the absence of recurrent connections, i.e. when
\begin{equation}
 W_h=W_h^*=0,
\end{equation}
the recurrent state at each time depends only on the current observation.
Success events at different times are therefore independent and the episode success probability
\begin{equation}
 P_T=\mathfrak{p}^T, \qquad
 \mathfrak{p}= \frac12+\frac{\arcsin\rho_0}{\pi},
\end{equation}
where
\begin{equation}
 \rho_0  =
 \frac{ \boldsymbol\varphi_0 (\boldsymbol\varphi_0^*)^\top  }{ \|\boldsymbol\varphi_0\|
 \|\boldsymbol\varphi_0^*\| }.
\end{equation}
The killed operator becomes rank one and its unique nonzero eigenvalue is
\begin{equation}
 \mu_0=\mathfrak p.
\end{equation}
Hence the recurrent persistence rate is consistent also with the
feedforward one-step agreement probability.

\subsection{Weak recurrence and connection to the quadratic correction}
\label{sec:transfer-perturbative-link}

We consider the small-recurrence scaling
\begin{equation}
 W_h=\epsilon\overline W_h,
 \qquad
 W_h^*=\epsilon\overline W_h^*,
 \qquad
 |\epsilon|\ll1,
 \label{eq:common_recurrence_scaling}
\end{equation}
with $W_x,W_x^*,\mathbf c,\mathbf c^*$ fixed and $|\rho_0|<1$.

The Gaussian trajectory probability is invariant under simultaneous
sign reversal of both recurrent matrices. Indeed, the
measure-preserving transformation
\begin{equation}
 \mathbf x_t\longmapsto(-1)^t\mathbf x_t
\end{equation}
implies
\begin{equation}
 \lambda_t(W_h) \longmapsto (-1)^t\lambda_t(-W_h),
 \qquad
 \nu_t(W_h^*) \longmapsto(-1)^t\nu_t(-W_h^*),
\end{equation}
so the agreement products are unchanged. Therefore,
\begin{equation}
 P_T(W_h,W_h^*) = P_T(-W_h,-W_h^*)
 \label{eq:finite_T_sign_symmetry}
\end{equation}
for every finite $T$. For sufficiently
small $\epsilon$, 
the dominant persistence factor is analytic
and inherits this symmetry, i.e.,
\begin{equation}
 \mu(W_h,W_h^*) = \mu(-W_h,-W_h^*).
 \label{eq:mu_joint_sign_symmetry}
\end{equation}
\textbf{All odd powers of the common perturbation parameter 
therefore vanish.}

The finite-horizon calculation of
Appendix~\ref{app:general_J} results in
\begin{equation}
 P_T = \mathfrak p^T +(T-1)\mathfrak p^{T-2}\mathcal J+O_T(\epsilon^4),
 \label{eq:transfer_finite_weak}
\end{equation}
where $\mathcal J=O(\epsilon^2)$ is expressed entirely through the full
zero-lag and lag-one response vectors. 
The finite-horizon expansion suggests an associated
correction to the persistence factor. Formally matching
the term proportional to $T-1$ with the dominant spectral
contribution $P_T\simeq C(\epsilon)\mu(\epsilon)^{T-1}$ results in
\begin{equation}
 \violetmath{
 \mu=\mathfrak p+\frac{\mathcal J}{\mathfrak p}+O(\epsilon^4).
 }
 \label{eq:mu_J_operator}
\end{equation}
This matching assumes that the dominant spectral contribution
admits a regular weak-recurrence expansion with sufficient
uniformity in the episode length $T$, while the fixed-$T$ remainder
in Eq.~\ref{eq:transfer_finite_weak} does not by itself establish this uniformity.
Eq.~\ref{eq:mu_J_operator} therefore gives the formal perturbative
prediction for the persistence factor.

\subsection{Numerical evaluation}
\label{sec:transfer_numerics}

We obtain the direct numerical estimate of the persistence rate from
the physical survival probabilities,
\begin{equation}
 \widehat\mu_T = \frac{\widehat P_{T+1}}{\widehat P_T}.
 \label{eq:numerical_mu_ratio}
\end{equation}
We can estimate these probabilities directly by simulating the full
teacher-student recurrent activity with fixed weights. This procedure provides the natural reference for validating
any transfer-operator discretisation.

For explicit operator calculations, we can reduce 
the Gaussian innovation to
its effective dimension. Let
\begin{equation}
 \Gamma\Gamma^\top=LL^\top,
\end{equation}
where the columns of $L$ span $\operatorname{range}\Gamma$ and
$r_\Gamma=\operatorname{rank}\Gamma$. 
Then we can write the transition as
\begin{equation}
  \boldsymbol\xi_{t+1} =\mathsf A\boldsymbol\xi_t+L\boldsymbol\eta_{t+1},
 \qquad
 \boldsymbol\eta_t\sim\mathcal N(0,I_{r_\Gamma}),
\end{equation}
and therefore
\begin{equation}
 (\mathcal T f)(\boldsymbol\xi)=\chi(\boldsymbol\xi)\mathbb E_{\boldsymbol\eta}
 \left[f(\mathsf A \boldsymbol\xi+L\boldsymbol\eta)\right].
 \label{eq:reduced_noise_operator}
\end{equation}
For sufficiently small $r_\Gamma$ we can evaluate this expectation by
Gauss-Hermite or sparse-grid quadrature, or otherwise through Monte Carlo evaluation.

In the low-dimensional aligned examples used for the operator
validation, this general construction reduces to the mode-wise representation
used in the simulations. We therefore retain those experiments as a
special-case numerical check of the operator theory, rather than as an
assumption required by the transfer-operator formulation.

The numerical validation uses three complementary validations
\begin{enumerate}
 \item in the feedforward limit, $\mu=\mathfrak p$
 \item the finite-horizon ratios $P_{T+1}/P_T$ converge with increasing
 horizon whenever a dominant rate is present
 \item in the symmetric two-mode reference configuration,
 the measured weak-recurrence coefficient agrees with the analytic
 specialisation derived below.
\end{enumerate}

\subsection{Non-perturbative use and relation to learning}
\label{sec:transfer_nonperturbative_use}

The transfer-operator construction itself does not require weak recurrence.
For every fixed stable configuration satisfying the preceding
assumptions,
\begin{equation}
 P_T=C\mu^{T-1}+O(\mu_{\rm sub}^{T-1})
\end{equation}
at large $T$, even when the perturbative approximation
$\mu=\mathfrak p+\mathcal J/{\mathfrak p}+\cdots$
is no longer quantitatively accurate.

The persistence rate nevertheless characterises reward availability at fixed
weights. For a pure success reward setting,
$r_2=0$, we can rewrite the population field as
\begin{equation}
 F(\theta)=r_1 P_T(\theta)V_T(\theta),
\end{equation}
where
\begin{equation}
 V_T(\theta)=\frac{1}{T}\Big\langle\sum_{t=1}^{T} 
 y_t\nabla_\theta\lambda_t\,\Big|\,\mathcal I_T=1,\theta \Big\rangle
\end{equation}
is \textbf{the conditional mean update given a successful episode}

If the response statistics and conditional learning progress change slowly over the main 
plateau interval, without introducing any additional exponential dependence on $T$, 
the persistence rate suggests the following scaling for reward-limited learning
\begin{equation}
\tau_T \simeq A_T\mu_{\rm pl}^{-(T-1)}.
\label{eq:escape_exponential_rate}
\end{equation}
Here, $A_T$ accounts for the boundary prefactor, the progress made following a successful 
episode, and the criterion used to define plateau escape. Taking the logarithm gives
\begin{equation}
  \frac{\log\tau_T}{T-1} = -\log\mu_{\rm pl} +\frac{\log A_T}{T-1}.
 \end{equation}
Thus, the persistence rate determines the leading dependence of escape time on sequence 
length only when the contribution from $A_T$ is subleading.

The transfer operator alone is therefore not sufficient to determine the optimal recurrent 
matrix or the optimal strength of recurrence. 
At finite horizons, both the prefactor and subleading spectral modes contribute, 
while during learning the network parameters and derivative-weighted moments continue to evolve. 
Determining which recurrent configuration minimises the overall learning time consequently 
requires solving the projected 
master equations or examining the unrestricted learning dynamics through simulations.



\section{Dynamical structure of reward-modulated learning}
\label{app:dynsys}

The population learning field allows us to distinguish how often the network receives 
a reward from how its connectivity changes following successful episodes. 
We use this distinction to investigate the origin of learning plateaus and 
how recurrent interactions emerge during learning. 
We then examine a single recurrent unit example and derive balance relations associated 
with changes of recurrent-state coordinates. 


\subsection{Conditional learning paths and sucess-dependent time rescaling}
\label{app:dynsys_clock}

\paragraph{Time resscaling.}

As outlined in Section~\ref{sec:transfer_nonperturbative_use} for a pure success reward setting ($r_2=0$) 
the population learning equation is the product of two factors, $\frac{\de \theta}{\de \varsigma}=r_1\,P_T(\theta)\,V_T(\theta)$.
$P_T$ is \textbf{the probability that an episode is rewarded}, that is, 
\textbf{how often the student receives a learning signal
at all}, while $V_T$ is \textbf{the average update produced by one rewarded episode}, 
that is, \textbf{what a student learns from a single successful episode}.
On a reward-limited plateau,
 $P_T$ is exponentially small in $T$, while
$V_T$ permits
escape without introducing an additional exponential slowing. 
The scarcity of successful episodes in that regime therefore sets the leading
exponential growth of the escape time.
To separate the effect of the reward probability
from the changes in the connectivity following success dictated by $V_T$, 
we rescale time 
by the episode success probability at each learning time step. To that end we introduce along any learning trajectory with  non-zero
episode success probability $P_T(\theta)>0$ the \textbf{(reward-)rescaled learning time} $\sigma$,
\begin{equation}
 \sigma(\varsigma)=r_1\int_0^{\varsigma}P_T(\theta(s))\,\de s .
 \label{eq:ds_clock}
\end{equation}

This time rescaling results in the dynamical equations
\begin{equation}
 \frac{\de\theta}{\de\sigma}=V_T(\theta),
 \qquad \frac{\de\varsigma}{\de\sigma}=\frac{1}{r_1P_T(\theta)}.
 \label{eq:ds_reparam}
\end{equation}
These two equations transverse the same parameter-space path at different speeds. 
For a fixed horizon and initial state, changing the
positive reward amplitude $r_1$ changes only the rescaled learning time.

The same construction applies to the projected shared-subspace model. At a
 state $\widehat\theta=\Psi(S_L)$, the projection is linear in the field,
so that
\begin{equation}
 \dot{\widehat\theta}=r_1P_T(\widehat\theta)\Pi_{S_L}V_T(\widehat\theta),
 \qquad \frac{\de\widehat\theta}{\de\sigma}=\Pi_{S_L}V_T(\widehat\theta).
 \label{eq:ds_projected_clock}
\end{equation}

These identities hold for fixed $T$. Changing the episode horizon changes the success probability
and can also change $V_T$, although in the examines scenarios presented in the main text and in Section A
we observed a collapse of the performance curves for different horizons starting from identical
initial weight configurations.

\paragraph{Feedforward configuration as reference.}
When both recurrent matrices vanish, input--readout updates depend only on the
current observation, and agreement events at different times are independent.
Recall that  $\mathfrak p$ denotes the single-step agreement probability. We define the 
single-step input-readout moment as
$\mathfrak{m}(\theta)=\langle \chi\,y\nabla_\theta\lambda |\theta \rangle$. 
The recurrent population field vanishes by the independent
sign symmetry of different time steps. The remaining parameters satisfy
\begin{equation}
 F_T=r_1 \mathfrak p^{T-1}\mathfrak m,\qquad P_T= \mathfrak p^T,\qquad V_T=\frac{\mathfrak m}{\mathfrak p}.
 \label{eq:ds_ff_clock}
\end{equation}
Thus, for fixed weights, the mean weight update conditional on a successful
episode is independent of the episode length $T$ for this feedforward
reference setting.  In this feedforward limiting setting, 
rescaling the learning time by the episode success probability therefore
removes the dependence of the learning dynamics on episode length.

\paragraph{Two sources of slow observable dynamics.}
For a differentiable observable $O$, we have
\begin{equation}
 \frac{\de O}{\de\varsigma}=r_1P_T\,\nabla O^\top V_T,
 \label{eq:ds_observable_progress}
\end{equation}
with $V_T$ replaced by $\Pi_{S_L}V_T$ in the projected model. A plateau can therefore
reflect rare rewards, small progress per rewarded update, or both. 

\subsection{Escape as an integral of the rescaled time}
\label{app:dynsys_escape}

For an observable $O$ and an associated threshold value $O_{\rm th}$, 
we denote with $\sigma_e$  the first crossing time of the observable through
$O_{\rm th}$
along the reward-conditional (time rescaled) trajectory. 
If the threshold is reached and
$P_T$ remains positive up to it, the associated learning time is 
\begin{equation}
  \greenmath{
 \tau_{\rm esc}=\frac{1}{r_1}\int_0^{\sigma_e}
 \frac{\de\sigma}{P_T(\theta(\sigma))}. }
 \label{eq:ds_clock_integral}
\end{equation}

\paragraph{Local approximation.}
We introduce the notation for the log episode-success probaility at specific rescaled time and
its derivative at the begining of training $f_T(\sigma)=\log P_T(\theta(\sigma))$ and $k_T=f_T'(0)$. 
We approximate this
function by $f_T(0)+k_T\sigma$ over the part of the path that dominates the integral
obtaining
\begin{equation}
 \tau_{\rm loc}=\frac{1-\exp(-k_T\sigma_e)}{r_1P_T(\theta_0)k_T},
 \qquad
 \tau_{\rm loc}\big|_{k_T=0}=\frac{\sigma_e}{r_1P_T(\theta_0)}.
 \label{eq:ds_local_clock}
\end{equation}
This is an approximation to the escape-time integral. 
Its accuracy is determined by the following inequality:
if $|f_T(\sigma)-f_T(0)-k_T\sigma|\leq\delta$ throughout the interval, then
\begin{equation}
 e^{-\delta}\tau_{\rm loc}\leq\tau_{\rm esc}
 \leq e^{\delta}\tau_{\rm loc}.
 \label{eq:ds_clock_error_bound}
\end{equation}
For a positive derivative of the episode success-probability at the start of learning $k_T>0$, a large $k_T\sigma_e$ suppresses dependence on the distant endpoint
\textbf{within} the local approximation. A local endpoint approximation additionally requires small curvature on the
scale $1/k_T$ and no later region of low reward probability that dominates the
integral.


\paragraph{Comparing initial configurations.}
Different initial weight configurations reach the same behavioural threshold at different rescaled times, as depicted 
in Fig.~\ref{fig:dynsys_main}b. 
To better understand this difference, we consider two student networks starting
 at the same value $O_0$ of a differentiable observable, 
 that first reach $O_{\rm th}>O_0$ at their respective rescaled times $\sigma_e$. 
 Along the trajectory of either network, the mean progress per unit of rescaled time is
$$ \frac{1}{\sigma_e}\int_0^{\sigma_e} \frac{\de O(\theta(\sigma))}{\de \sigma}\,\de\sigma
 =\frac{O_{\rm th}-O_0}{\sigma_e}.$$

Thus the student network with the longer $\sigma_e$ will progress on average less
 towards the same behavioural threshold. The instantaneous progress is $\nabla_\theta O\cdot V_T$. 
 This comparison allows progress to vary along the path and even to reverse sign.

To translate this difference into the ordinary learning time, we require also
 the time spent waiting for successful episodes along each learning path. 
 For a reached threshold with a finite, positive escape time, 
 we define the \textbf{effective success probability} as the average episode
 success probability over the learning time interval
 $[0,\tau_{\rm esc}]$
 \begin{equation}
    P_{\rm eff} = \frac{1}{\tau_{\rm esc}} \int_0^{\tau_{\rm esc}} P_T(\theta(\varsigma))\,\de\varsigma
    = \left( \frac{1}{\sigma_e}  \int_0^{\sigma_e}  \frac{\de\sigma}{P_T(\theta(\sigma))} \right)^{-1}.
    \label{eq:effective_success_probability}
\end{equation}
We can thus express the escape time in terms of the effective sucess probability as
\begin{equation}
    \tau_{\rm esc} = \frac{\sigma_e}{r_1 P_{\rm eff}}.
    \label{eq:escape_time_factorisation}
\end{equation}

For an episode length $T$, given a specific reward amplitude $r_1>0$ and behavioural threshold, 
the matched and opposed escape times therefore satisfy
\begin{equation} \violetmath{
 \frac{\tau_{\rm opp}}{\tau_{\rm mat}}={\frac{\sigma_{e,\rm opp}}{\sigma_{e,\rm mat}}}\,
 {\frac{P_{\rm eff,mat}}{P_{\rm eff,opp}}} .}
 \label{eq:escape-init-ratio}
\end{equation}
The first factor quantifies the relative conditional time required to reach 
the behavioural threshold, while the second
is the relative mean waiting time cost per time unit in the rescaled time axis.
Each factor is evaluated along the student's own trajectory up to first passage.
This decomposition allows us to clearly quantify whether the observed differences 
in plateau duration
among different intial connectivity configuraitons can be attributed to differences in the reward availability
or rather to differences in conditional learning progress, or to both reasons simultaneously.



\paragraph{Conditional progress and reward availability.}
If the longer plateau of an opposed student configuration arises entirely 
from the lower probability of receiving a reward, matched and opposed configurations
 would in principle reach the same behavioural threshold at the same reward-rescaled time. 
 We already observed in Fig.~\ref{fig:dynsys_main} that this is not true.
 To probe further into the differences between the different initial configuraiton 
 we followed each student network in the same experiment in both time coordinates. 
 By varying the episode length for each initial configuration, we could further
 determine which factor accounted for the increase in escape time for increasing episode length.

We performed the same learning experiment by integrating the learning dynamics of a network with eight hidden units and eight input dimensions. 
We set the teacher network at $W_h^\star=0.35 I_8$. 
We gave the three student networks identical initial input and readout weights 
and varied only their initial recurrent connectivities, $W_h(0)=0.35 I_8$ (matched), $0$ (initially feedforward), or $-0.35 I_8$ (opposed). 
We then trained all three student network connectivities. 
Within each episode, student and teacher received the same sequence of independent standard Gaussian inputs,
and considered a reward only training setting ($r_1=1$, $r_2=0$).
For each episode length $T\in\{3,4,5,6,8\}$, we trained each student networks 
and measured the mean marginal agreement, $\bar p=T^{-1}\sum_{t=1}^{T}p_t$, over the $T$ decisions of the episodes. 
All trajectories started at $\bar p=1/2$. We identified the first crossing of $\bar p=2/3$ 
by linear interpolation between the two samples bracketing the threshold crossing. 
To obtain the ordinary escape time $\tau_{\rm esc}$, 
we integrated $1/(r_1P_T)$ along the same trajectory up to $\sigma_e$, 
using the success probability at the start of each step and truncating the final step at the crossing.

\begin{figure}[tbp]
\centering
\includegraphics[width=\linewidth]{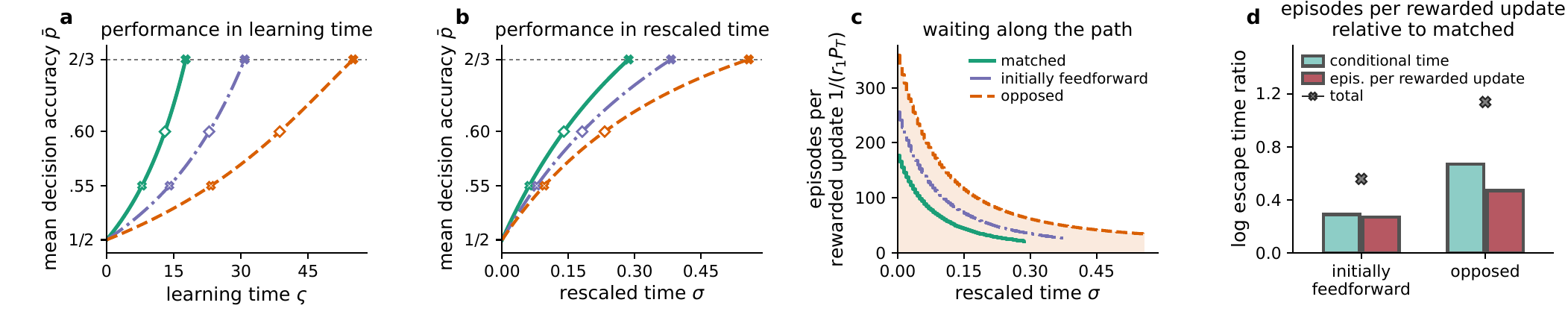}
\caption{\textbf{Initial recurrent connectivity changes both conditional progress and reward availability.}
Eight-unit student networks learn from the same teacher network for episode length $T=8$.
\textbf{a,b,} Mean marginal agreement $\bar p$ along each trajectory against learning time $\varsigma$ (\textbf{a}) 
and against rescaled time $\sigma$ (\textbf{b}). Markers (circles and diamonds) idnetify 
the first crossings of $\bar p = 0.55$ and $\bar p = 0.60$, respectively, and demonstrate the correspondence
of the same network states in the time axes.
\textbf{c,} Learning time per unit of rescaled time, $1/(r_1P_T)$. Since in the experiments we set $r_1=1$, the ordinate value provides
also the mean number of episodes required for the next success at the current weight configuration. The shaded area equals the opposed student's escape time.
\textbf{d,} Log escape-time ratios relative to matched configuration. Light blue and maroon bars demonstrate the contributions 
from $\sigma_e$ and $1/(r_1P_{\rm eff})$, respectively, while crosses identify the sum of these contributions.}
\label{fig:d2-two-clocks}
\end{figure}

At $T=8$, the matched, feedforward and opposed student networks reached the behavioural threshold 
at times $17.66$, $30.83$ and $55.06$, respectively (Fig.~\ref{fig:d2-two-clocks}a). 
The associated rescaled times were $0.286$, $0.382$ and $0.558$ (Fig.~\ref{fig:d2-two-clocks}b), i.e.,
the opposed student required almost double rescaled time compared to the matched for the same increase in mean agreement. 
Successful episodes were also less frequent on average along the learning trajectory of the opposed student. 
The mean time per unit of rescaled time, $1/(r_1P_{\rm eff})$, was larger for opposed student network than 
the matched one (Fig.~\ref{fig:d2-two-clocks}d). 
The expected number of episodes for a success was, as expected, longest early in learning (Fig.~\ref{fig:d2-two-clocks}c).

To compare how the episode length within the same initialisation influences learning time
 we considered the experiments with $T_0=4$ as reference. For a given reward amplitude, 
 we can write the change in escape time as
 $$\log\frac{\tau_{\rm esc}(T)}{\tau_{\rm esc}(T_0)}=\log\frac{\sigma_e(T)}{\sigma_e(T_0)}+
 \log\frac{P_{\rm eff}(T_0)}{P_{\rm eff}(T)} .$$

\begin{figure}[tbp]
\centering 
\includegraphics[width=1.\linewidth]{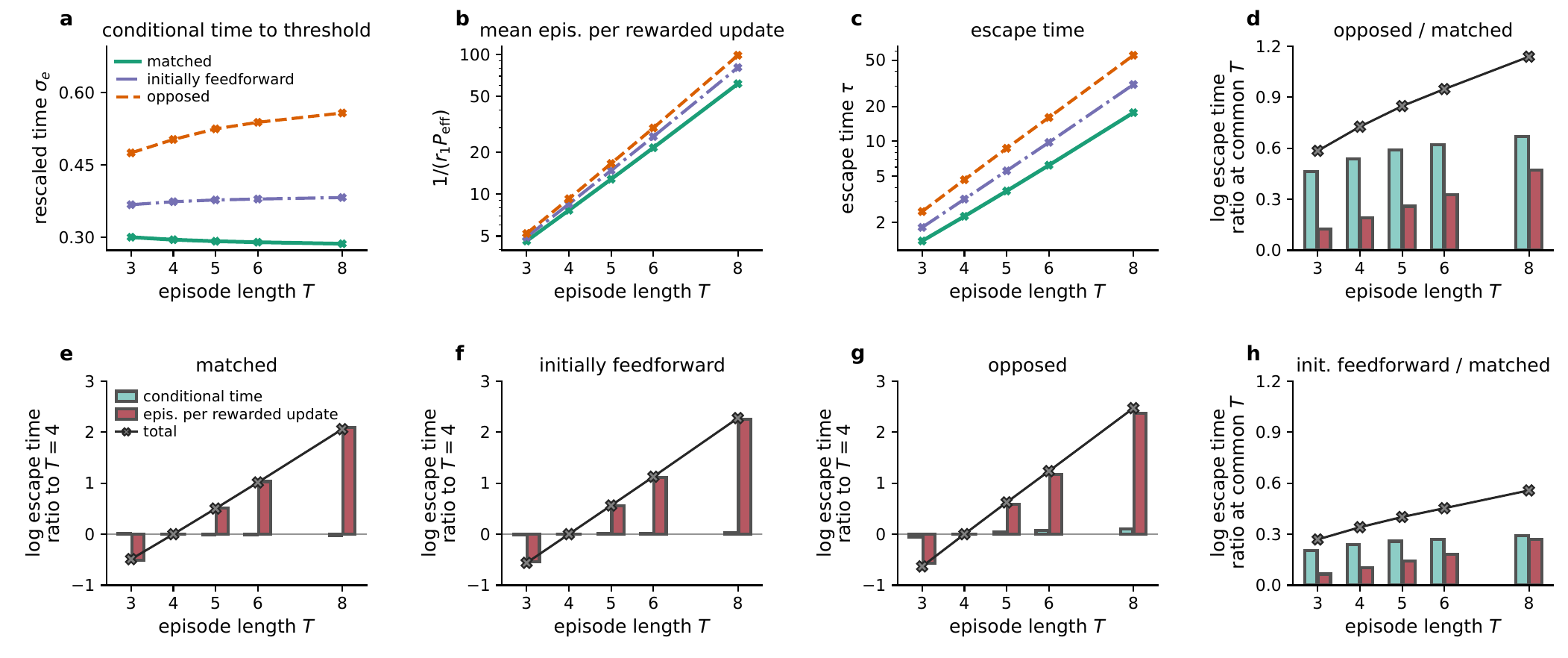}
\caption{\textbf{Dependence of conditional learning and reward availability on episode length.}
First crossing of $\bar p=2/3$ 
for the indicated initialisation and episode lengths.
\textbf{a--c,} Rescaled time to threshold $\sigma_e$ (\textbf{a}), 
mean learning time per unit of rescaled time $1/(r_1P_{\rm eff})$ (\textbf{b}), 
and escape time $\tau_{\rm esc}$ (\textbf{c}).
\textbf{d,h,} Opposed relative to matched configurations (\textbf{d}) and initially feedforward relative to matched configurations (\textbf{h}), compared at the same episode length $T$.
\textbf{e--g,} Comparisons with each initialisation's own $T=4$ trajectory for matched (\textbf{e}), initially feedforward (\textbf{f}), and opposed (\textbf{g}) student networks.
In \textbf{d--h}, light blue and maroon bars indicate the signed log ratios of $\sigma_e$ and $1/(r_1P_{\rm eff})$ under the indicated comparison. 
Grey crosses indicate their sum, which is the log ratio of ordinary escape times. 
For all three settings, increasing
episode length has nearly negligible effect on the conditional time.
}
\label{fig:d2-horizon-costs}
\end{figure}

Increasing the episode length $T$ had little effect on the matched student network's conditional time to threshold. 
The associated mean time per unit of rescaled time increased however, resulting in an increase in escape time (Fig.~\ref{fig:d2-horizon-costs}e). 
In the opposed student configuration, the conditional time factor increased slightly (Fig.~\ref{fig:d2-horizon-costs}g). 
Thus, for all examined configurations, the increase in escape time for increasing episode length
was dominated by the lower availability of successful episodes. The initial connectivity influenced
how much progress these updates produces, but to a much smaller degree.

\paragraph{Relation to the persistence rate.}
For fixed weights, the spectral analysis in App.~\ref{sec:transfer-operator-mu} provided us with the relation
$P_T(\theta)=C(\theta)\mu(\theta)^{T-1}[1+o(1)]$.
This describes reward availability, without directly determining the escape time, since the escape-time integral also depends on
how the network changes along the conditional learning path.

Under the reward-limited plateau approximation of
App.~\ref{sec:transfer_nonperturbative_use}, a representative persistence factor $\mu_{\rm pl}$
describes the part of the trajectory that dominates the
escape-time integral, resulting in
\begin{equation}
    \tau_T \simeq A_T\,\mu_{\rm pl}^{-(T-1)}.
    \label{eq:ds_persistence_escape}
\end{equation}
Here $A_T$ collects the survival prefactor, the reward amplitude,
and the contributions of the conditional learning path and
escape criterion. The persistence factor determines the leading
exponential dependence on episode length only when this plateau
approximation remains valid and $\log A_T=o(T)$.
In particular, conditional learning must reach the threshold
without introducing a competing exponential dependence.

At finite episode times, these additional contributions can differ
between recurrent configurations and do not necessarily cancel in the
escape-time ratios. We therefore use the finite-horizon
escape-time integral and its local approximation to assess
learning times, rather than infer them from $\mu_{\rm pl}$.

\subsection{The linearised REINFORCE update increases the rewarded pre-activation magnitude}
\label{app:dynsys_magnitude}

For an episode with nonzero pre-activations,
\begin{equation}
 \mathcal E_T=\nabla_\theta m_T(\theta;\mathbf x_{1:T}),
 \qquad m_T=\frac1T\sum_{t=1}^T|\lambda_t|.
 \label{eq:ds_magnitude}
\end{equation}
For a successful episode, the infinitesimal update therefore increases that
same episode's preactivation magnitude. 

\paragraph{Gain growth.}
At fixed recurrent connectivity, each output is homogeneous of degree one separately in
$W_x$ and $\mathbf c$. Consequently, for pure success reward,
\begin{equation}
 \langle W_x,F_x\rangle_F=\mathbf c^\top \mathbf f_c
 =\frac{r_1}{T}\Big \langle\mathcal I_T\sum_{t=1}^T|\lambda_t|\Big \rangle.
 \label{eq:ds_gain_identity}
\end{equation}
The squared input and readout norms therefore increase at the same rate. The
right-hand side is strictly positive whenever success has positive probability
and the outputs are nondegenerate. The unrestricted pure-success population
flow thus has no finite stationary point in this region. The same readout
conclusion holds in the projected model because $ \mathbf{ \dot c}=\mathbf f_c$.

 \textbf{Although positive rescaling of the output
leaves a hard-sign policy unchanged, but can change subsequent parameter
velocities. Gain is therefore behaviorally redundant without being dynamically
irrelevant.}

\paragraph{Initial persistence and escape-time asymmetry.}

We  examined to what extent the initial persistence rate predicts differences 
in plateau duration across the different recurrent student configurations. 
We considered networks with $N_h=N_x=8$ units, a teacher with recurrent weights $W_h^\star=0.35I_8$, 
and students initialised at $W_h(0)=b_0I_8$, with $b_0\in\{-0.35,-0.20,-0.10,0,0.10,0.20,0.35\}$. 
All students had identical initial input and readout weights, 
and we subsequently evolved all student weights (input, recurrent and readout). 
For each episode length $T\in\{3,4,5,6,8\}$, we integrated the population learning dynamics 
until the network first crossed the behavioural threshold of mean marginal accuracy $\bar p=2/3$.

To observe the effects of recurrence across episode lengths, 
we quantified the normalised escape-time difference relative to a student initialised without recurrence (initially feedforwar),
$$
\widetilde y=\frac{1}{T-1}\log\frac{\tau(b_0,T)}{\tau(0,T)},
$$
and compared it with the prediction from the initial persistence rate,
$$
\widetilde x=-\log\frac{\mu_0(b_0)}{\mu_0(0)}.
$$
Here we evaluated $\mu_0$ at the initial weights, 
and $\mu_0^{(0)}=1/2$. The reference student network starts without recurrent connectivity
 but learns with from the same recurrent teacher network.

\begin{figure}[t]
    \centering
    \includegraphics[width=\linewidth]{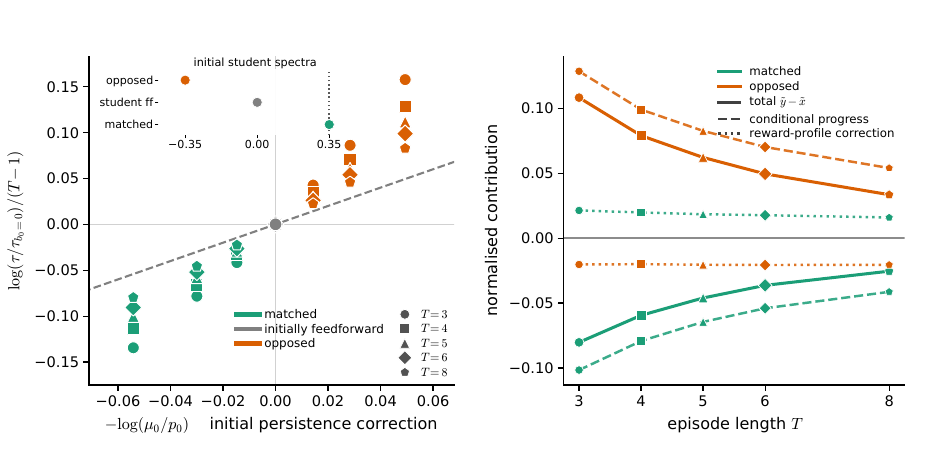}
    \caption{\textbf{Initial persistence and plateau escape.}
    Eight-unit $N_h=N_x=8$ networks trained from a teacher
    $W_h^\star=0.35I_8$ and initial student weight configuration $W_h(0)=b_0I_8$.
    \textbf{a,} Normalised escape-time change
    $\widetilde y=\log[\tau(b_0,T)/\tau(0,T)]/(T-1)$
    against the persistence-rate predicted from the initial weight configuration
    $\widetilde x=-\log[\mu_0(b_0)/\mu_0(0)]$.
    Colours identify initially matching and opposing recurrence, and
    marker shapes indicate episode length $T$.
    The dashed line identifies the line $\widetilde y=\widetilde x$, while the inset demonstrates
    representative initial recurrent eigenvalues.
    \textbf{b,} Deviations of the initial persistence prediction $\widetilde y-\widetilde x$ for matched
    and opposed connectivity. Solid lines show the total deviation,
    dashed lines identify the conditional-learning contribution, and dotted
    lines show the correction from evolving reward availability.}
    \label{fig:initial_persistence_escape}
\end{figure}

The initial persistence rate correctly predicted the ordering of escape times, 
with positive initial recurrence accelerating learning relative to the feedforward network, and 
opposed recurrence delaying it (Fig.~\ref{fig:initial_persistence_escape}a). 

Nevertheless, the observed escape-time differences do not exactly coincide  
with the initial persietence prediction. 
Using the time transformation described previously, we found that 
these deviations reflected both differences in the conditional learning required 
to reach the behavioural threshold 
and changes in the reward availability during learning (Fig.~\ref{fig:initial_persistence_escape},b). 
These two contributions partially compensate, and their normalised sum decreases over the episode lengths considered.

\subsection{Local recurrent learning at the feedforward state}
\label{app:dynsys_local}

We now examine which recurrent directions are generated near $W_h=0$. 
To that end, we keep here $W_x$ and $\mathbf c$ fixed 
when differentiating the recurrent field.
We define
\begin{align}
 q&=\| \boldsymbol\varphi_0\|^2>0,\quad 
 q^*=\| \boldsymbol\varphi_0^*\|^2>0,\quad \nonumber \\
 \mathbf u&= \boldsymbol\varphi_0^\top/\sqrt q,\quad 
 \mathbf u^*= \boldsymbol\varphi_0^{*\top}/\sqrt{q^*},\quad \\
 \rho_0&=\mathbf u^\top \mathbf u^*,\quad \mathfrak p=\frac12+\frac{\arcsin\rho_0}{\pi}, \nonumber
 \label{eq:ds_local_definitions}
\end{align}
with $|\rho_0|<1$. For one observation, the single-step agreement indicator is
$\chi_0=\mathbf1\{(u^\top x)(u^{*\top} x)>0\}$.

\paragraph{The agreement-weighted second moment.}
The moment $\Omega=\langle \chi_0 \mathbf x \mathbf x^\top \rangle$ is unnormalised
. We define the orthonormal directions
\begin{equation}
  \mathbf e_+=\frac{\mathbf u+\mathbf u^*}{\sqrt{2(1+\rho_0)}},\qquad
  \mathbf e_-=\frac{\mathbf u-\mathbf u^*}{\sqrt{2(1-\rho_0)}}.
\end{equation}
In their plane, agreement consists of two opposite wedges of 
total angle $2\pi \mathfrak p$.
Integrating the radial Gaussian moment and the angular second moments gives
\begin{equation}
 \Omega=\mathfrak pI+\frac{\sqrt{1-\rho_0^2}}{\pi}
       (\mathbf e_+\mathbf e_+^\top-\mathbf e_-\mathbf e_-^\top).
 \label{eq:ds_wedge}
\end{equation}
Directions orthogonal to this plane contribute $\mathfrak pI$. The matrix is positive
semidefinite, as also follows directly from its definition. For $|\rho_0|<1$ its
eigenvalues in the plane are $\mathfrak p\pm\sqrt{1-\rho_0^2}/\pi>0$.
\paragraph{A feedforward teacher - transverse recurrent amplification.}
When the teacher is feedforward $W_h^*=0$, 
the recurrent field vanishes at $W_h=0$. Its linearisation is
\begin{equation}
 F_h(W_h)=\kappa_T \mathbf c \mathbf c^\top W_h\Omega_x+O(\|W_h\|_F^2),
 \qquad
 \Omega_x=W_x\Omega W_x^\top,\qquad
 \kappa_T=\frac{r_1(T-1)\mathfrak p^{T-2}}{T\sqrt{2\pi q}}.
 \label{eq:ds_recurrent_jacobian}
\end{equation}
To obtain this expression, we expanded
$\lambda_t= \boldsymbol\varphi_0 \mathbf x_t+\mathbf c^\top W_hW_x \mathbf x_{t-1}+O(\|W_h\|_F^2)$ 
for $t\geq2$. 
The zeroth-order recurrent derivative is $\mathbf c(W_x \mathbf x_{t-1})^\top$.
At zero recurrence the time steps are independent, and all first-order terms
except the adjacent link vanish by an odd sign symmetry in at least one step.
For that link, we use
 $$\mathbf1\{\lambda\nu>0\}\operatorname{sgn}\lambda  =\tfrac12(\operatorname{sgn}\lambda+\operatorname{sgn}\nu).$$
The derivative with respect to a small additive shift in $\lambda$ is
$f_\lambda(0)=1/\sqrt{2\pi q}$, after averaging the current observation. The previous
observation contributes $\Omega_x$, the other $T-2$ time steps contribute
$\mathfrak p^{T-2}$, and the sum contains $T-1$ adjacent links.

If $\Omega_xv_j=s_jv_j$, the frozen-coefficient linear map in
Eq.~\eqref{eq:ds_recurrent_jacobian} has eigen-directions
\begin{equation}
 E_j=\widehat{ \mathbf c}\,v_j^\top,
 \qquad
 \lambda_j=\kappa_T\|c\|^2s_j\geq0,
 \qquad \widehat{ \mathbf c}= \mathbf c/\|\mathbf c\|.
 \label{eq:ds_recurrent_eigendirections}
\end{equation}
It vanishes on perturbations satisfying $\mathbf c^\top E=0$. Positive $s_j$ identify
expanding, rank-one perturbations with a common receiving direction. During
feedforward learning, however, $W_x$ and $\mathbf c$ generally evolve. This is therefore a
transverse linearisation about a feedforward learning trajectory. An exactly zero recurrent matrix
remains zero only for a feedforward teacher, and an initial perturbation or finite-sample
fluctuation is required for its amplification.

\paragraph{A recurrent teacher -- a source at zero student recurrence.}
For an arbitrary recurrent teacher, evaluating the student derivative at $W_h=0$
gives the  identity
\begin{equation}
 F_h\big|_{W_h=0} =\frac{r_1}{T}\mathbf c\sum_{t=2}^T
   \Big \langle \mathcal I_Ty_t(W_xx_{t-1})^\top \Big\rangle.
 \label{eq:ds_exact_source}
\end{equation}
Its rank is at most one. At zero student recurrence the input field also has its
column space in $\operatorname{span}\{\mathbf c\}$, so the instantaneous joint matrix field
has rank at most one. The source need not be nonzero for every teacher, but
recurrent dependence in the reward event removes the independent-block cancellation
that holds for a feedforward teacher.

For a weak teacher recurrence $W_h^*=\epsilon\overline W_h^*$, with input and
readout weights fixed, the leading coefficient is
\begin{equation}
 F_h\big|_{W_h=0} =\kappa_T^* \mathbf  c\left[W_x\Omega( \boldsymbol\varphi_1^*)^\top\right]^\top+O(\epsilon^2),
 \qquad
 \kappa_T^*=\frac{r_1(T-1)\mathfrak p^{T-2}}{T\sqrt{2\pi q^*}}.
 \label{eq:ds_weak_teacher_source}
\end{equation}
The proof follows the adjacent-link calculation above, now differentiating the
teacher preactivation. Its Gaussian density at zero supplies $1/\sqrt{2\pi q^*}$.
The trace of the source is $\kappa_T^* \boldsymbol\varphi_0\Omega( \boldsymbol\varphi_1^*)^\top$ to this order;
it is not generally determined by $ \boldsymbol\varphi_0( \boldsymbol\varphi_1^*)^\top$ alone.

The source establishes a rank-one initial change,
$W_h(\varsigma)=\varsigma F_h(\theta_0)+o(\varsigma)$ when $W_h(0)=0$.
It does not establish an invariant rank-one connectivity family. The readout can
rotate, and higher backward-readout directions emerge as recurrence develops.
Similarly, a rank-one matrix $\mathbf  c \mathbf v^\top$ has $\mathbf c$ as a right eigenvector, whereas a
closed scalar output recurrence requires $W_h^\top c=bc$. A readout-aligned
receiving direction alone does not establish the latter condition.

\subsection{A single-unit example}
\label{app:dynsys_single_unit}

We consider a network with one recurrent unit with input vector $\mathbf  w_x=r \mathbf u$, $r=\|\mathbf w_x\|>0$, 
readout $\mathbf  c>0$,
and recurrence $b$. We also let the teacher have unit input direction $u^*$ and recurrent coupling
$\beta$. We define 
\begin{equation}
 \rho=\mathbf  u^\top \mathbf u^*,\qquad g= \mathbf cr
 \label{eq:ds_scalar_coordinates}
\end{equation}
and use $g$ for the scalar
output gain. Here $\rho$ equals the zero-lag response alignment.

For independent observation times, we let $\xi_t=u^\top x_t$ and
$\xi_t^*=u^{*\top} x_t$ be standard Gaussian innovations with
correlation $\rho$. We define the processes  
\begin{align}
 z_t&=bz_{t-1}+\xi_t,& v_t&=\beta v_{t-1}+\xi_t^*,\\
 \widetilde z_t&=b\widetilde z_{t-1}+\xi_t^*,& d_t&=bd_{t-1}+z_{t-1}.
 \label{eq:ds_scalar_processes}
\end{align}
The student output pre-activation is $\lambda_t=g z_t$, and $d_t=\partial_bz_t$.
The auxiliary process $\widetilde z_t$ filters the inputs using
the student's recurrence and enters the derivative of response alignment.
 We introduce
\begin{align}
 \mathfrak a_T(\rho,b)&=\frac1T \Big\langle \sum_t|z_t|\mid \mathcal I_T=1\Big \rangle,\\
 \mathfrak b_T(\rho,b)&=\frac1T \Big\langle
       \sum_t\operatorname{sgn}(z_t)(\widetilde z_t-\rho z_t)\mid \mathcal I_T=1\Big \rangle,\\
 \mathfrak d_T(\rho,b)&=\frac1T \Big\langle
       \sum_t\operatorname{sgn}(z_t)d_t\mid \mathcal I_T=1\Big \rangle.
 \label{eq:ds_scalar_moments}
\end{align}
 Direct differentiation in
the successful-episode rescaled time results in
\begin{equation}
 \frac{\de r}{\de\sigma}=c\mathfrak a_T,\quad
 \frac{\de c}{\de\sigma}=r\mathfrak a_T,\quad
 \frac{\de\rho}{\de\sigma}=\frac cr\mathfrak b_T,\quad
 \frac{\de b}{\de\sigma}=cr\mathfrak d_T.
 \label{eq:ds_scalar_unbalanced}
\end{equation}
Thus $c^2-r^2$ remains conserved. On the positive balanced branch $c=r$, the autonomous
system closes on three variables
\begin{equation}
 \frac{\de \rho}{\de \sigma}=\mathfrak b_T(\rho,b),\qquad
 \frac{\de b}{\de\sigma}=g\mathfrak d_T(\rho,b),\qquad
 \frac{\de g}{\de\sigma}=2g\mathfrak a_T(\rho,b).
 \label{eq:ds_scalar_closed}
\end{equation}
\textbf{Although the gain does not change the hard-sign policy, it changes the relative
speed of recurrent learning and response alignment.} 

\subsubsection{Agreement persistence in a single recurrent unit}
With initially orthogonal student and teacher input directions ($\rho=0$), 
all three student configurations agree with the teacher with probability $1/2$ at every individual decision
at the beginnig of training. Recurrence influences the probability of repeated agreements.
 Given an agreeing pair of output pre-activations, 
 matched connectivity biases the next pair towards the same sign in the next time step, 
 while opposed connectivity biases it towards opposite signs (Fig.~\ref{fig:scalar-agreement-learning}a,b). 
 Averaging the probability of another agreement over episodes that have 
 agreed through decision of time step $h$ results in $P_{h+1}/P_h$. Its limitting value is $\mu$ (Fig.~\ref{fig:scalar-agreement-learning}c).

During training on two-decision episodes, 
the student input weights progressively align with the teacher's input weights
 and $\mu$ increases in all three different configurations (Fig.~\ref{fig:scalar-agreement-learning}d). 
 At every time step, evaluating $\mu$ with the learned weights reproduces 
 the persistence of the trained student.

\providecommand{\scalarExampleWidth}{0.865\linewidth}
\begin{figure}[!htbp]
\centering
\includegraphics[width=\scalarExampleWidth]{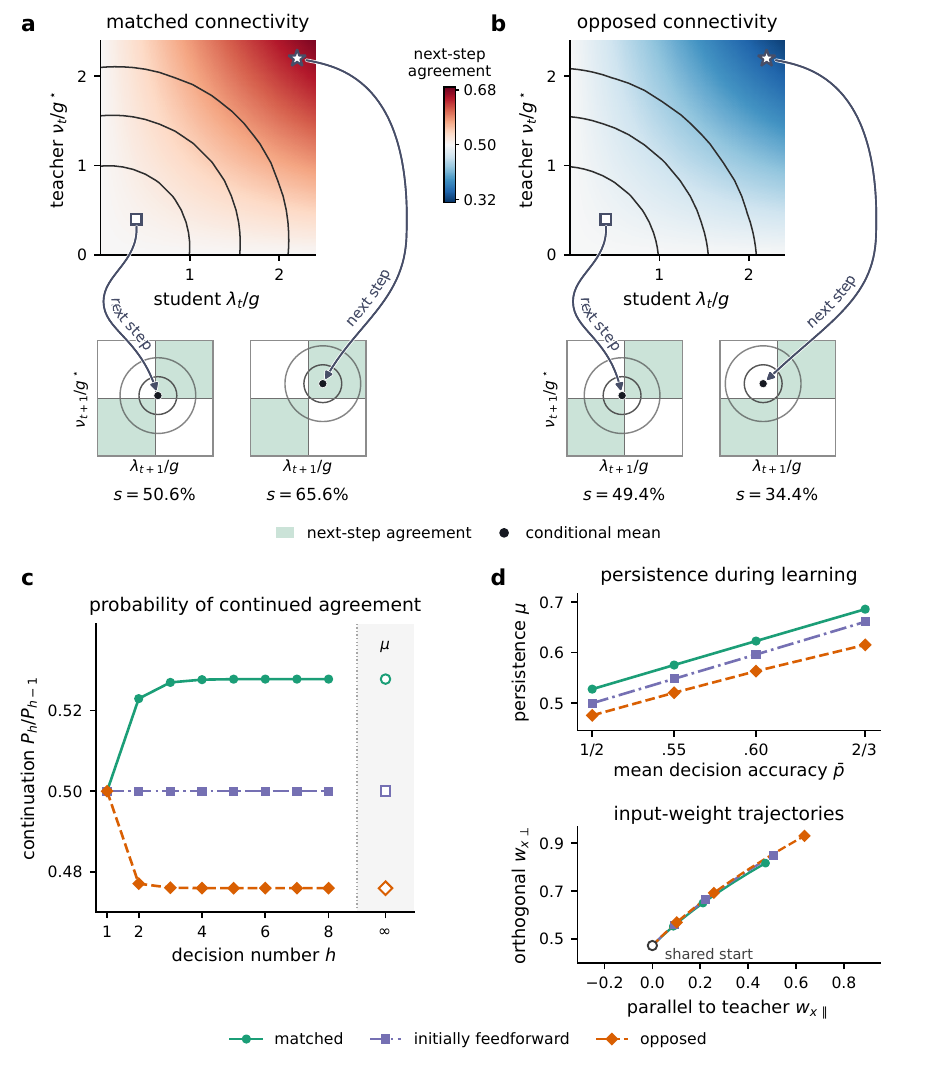}
\caption{\textbf{Agreement persistence before and during learning.}
\textbf{a,b,} Colour indicates the probability of agreement at the next decision 
for matched ($b=\beta$) and opposed ($b=-\beta$) connectivity, 
with teacher weight $\beta=0.35$. Black curves indicate contours of the limiting density of surviving pairs. 
From each indicated values of output pre-activations (star, square), 
the arrow points to the conditional mean of the output pre-activations of the next time step. 
Circles indicate Gaussian density contours, 
and percentages below indicate the probability of agreement in the next step.
\textbf{c,} Filled markers identify $P_h/P_{h-1}$ from reset and open markers indicate its limiting value $\mu$. 
\textbf{d,} Persistence (top) and student input-weight trajectories (bottom). 
Markers indicate initialisation and the first crossings of mean decision accuracy $\bar p=0.55,0.60,2/3$.}
\label{fig:scalar-agreement-learning}
\end{figure}

\paragraph{Nullclines and trajectories.}
Where $g>0$, the memory nullcline is defined by
$\mathfrak d_T(\rho,b)=0$. If we write this curve  $b=b_{\rm n}(\rho)$, then on it
\begin{equation}
 \left.\frac{\de}{\de\sigma}\{b-b_{\rm n}(\rho)\}\right|_{b=b_{\rm n}(\rho)}
 =-b_{\rm n}'(\rho)\mathfrak b_T(\rho,b_{\rm n}(\rho)).
 \label{eq:ds_nullcline_flux}
\end{equation}
This expression generally does not vanish. The nullcline separates signs of the
instantaneous memory drift, not necessarily basins of the full three-variable
system. 

A two-step calculation illustrates the distinction between the linearised REINFORCE
stationarity and successful imitation of the teacher. At $\rho=1$, 
the two networks use the same
spatial responses, and
\begin{equation}
 P_2(b;\beta)=1-\frac{|\arctan b-\arctan\beta|}{\pi}.
 \label{eq:ds_t2_success}
\end{equation}
The success probability is maximal at $b=\beta$. Nevertheless, the recurrent
linearised REINFORCE component in learning time is
\begin{equation}
 F_b=\frac{r_1 g}{2\sqrt{2\pi}}
 \left(\frac{b}{\sqrt{1+b^2}}+ \frac{\beta}{\sqrt{1+\beta^2}}\right).
 \label{eq:ds_t2_drift}
\end{equation}
This follows from the sign identity we used above and
$\langle x_1\operatorname{sgn}(ax_1+x_2) \rangle
=\sqrt{2/\pi}\,a/\sqrt{1+a^2}$.
At matching recurrence,
\begin{equation}
 F_b\big|_{b=\beta} =\frac{r_1 g}{\sqrt{2\pi}}\frac{\beta}{\sqrt{1+\beta^2}},
 \label{eq:ds_t2_matching_drift}
\end{equation}
which is nonzero for $\beta\neq0$. Continued learning beyond matching the teacher weights 
can therefore
reduce success if learning continues. 
Conversely, $b=-\beta$ is a zero of this recurrent component, not a
stationary point of the full state because gain continues to grow.

For fixed finite $T$, preactivations and their derivatives are finite polynomials
in $b$. The boundaries $b=\pm1$ concern stationary infinite-horizon dynamics,
they are not automatically attractors or singularities of the finite-episode
learning field.

\newpage
\section*{Software and reproducibility}
\label{app:software}

All code is written in Python~3 using NumPy.
All simulations are
implemented with vectorised NumPy operations.
All figures can be reproduced with the provided code on a standard laptop CPU.

\section*{Usage of Large Language Models}

During the preparation of the manuscript we employed large language models for brainstorming ideas on how to tackle sub-problems encountered during the formulation of the theory, for polishing of the writing, for plotting simulation results, and for proof-checking milestones of the derivation.

%% file: rebuttal_tables/table_rank_hierarchy.tex
\begin{table}[t]
\centering
\small
\setlength{\tabcolsep}{4pt}

\begin{adjustbox}{max width=\linewidth}
\begin{tabular}{rlrrrrr}
\toprule
$N_h$ & model & $\epsilon_{\mathrm{proj}}$ & $\epsilon_{\mathrm{RV}}$ & $\tau_{\mathrm{mat}}$ & $\tau_{\mathrm{opp}}$ & $\tau_{\mathrm{opp}}/\tau_{\mathrm{mat}}$ \\
\midrule
4 & $L=0$ & 0.863 & 1.000 & \textit{n.r.} & \textit{n.r.} & -- \\
4 & $L=1$ & 0.048--0.049 & 0.021--0.077 & 0.378 & 0.641 & 1.694 \\
4 & $L=2$ & 0.006--0.008 & 0.015--0.034 & 0.378 & 0.640 & 1.690 \\
4 & full & -- & -- & 0.382 & 0.639 & 1.675 \\
8 & $L=0$ & 0.934 & 0.999 & \textit{n.r.} & \textit{n.r.} & -- \\
8 & $L=1$ & 0.057--0.097 & 0.020--0.128 & 0.250 & 0.451 & 1.805 \\
8 & $L=2$ & 0.012--0.013 & 0.016--0.043 & 0.250 & 0.451 & 1.802 \\
8 & full & -- & -- & 0.250 & 0.447 & 1.791 \\
\bottomrule
\end{tabular}
\end{adjustbox}
\par\smallskip
\caption{
    Accuracy of the projected shared-subspace model for different ranks $L$ at $T=4$ and $\rho_0=0.35$.
    The projection residual $\epsilon_{\mathrm{proj}}$ quantifies the component
of the full population learning field that cannot be represented by the
admissible reduced velocity of each considered model. The response vector error
$\epsilon_{\mathrm{RV}}$ measures the discrepancy between the induced
finite-horizon input-output response between the full model and each considered version
of the projected shared-subspace model.
The ranges for $\epsilon_{\mathrm{proj}}$ and
    $\epsilon_{\mathrm{RV}}$ span the matched and opposed conditions, and
    should not be interpreted as confidence intervals. The $L=0$ entries marked as
    \textit{n.r.}\ indicate no recorded plateau escape. 
    }
    \label{tab:rank_hierarchy}
\end{table}

%% file: rebuttal_tables/table_behavioral_rmse.tex
\begin{table}[t]
\centering
\small
\setlength{\tabcolsep}{4pt}
\caption{Trajectory RMSEs for the $L=2$ projected shared-subspace model versus unrestricted learning, with $\rho_0=0.4$ and eight seeds. 
Brackets indicate 95\% confidence intervals.}
\label{tab:behavioral_rmse}
\begin{adjustbox}{max width=\linewidth}
\begin{tabular}{rrlrrr}
\toprule
$N_h$ & $T$ & condition & $\bar p$: RMSE [95\% CI] & $P_T$: RMSE [95\% CI] & $\mu_T^{\mathrm{cond}}$: RMSE [95\% CI] \\
\midrule
4 & 4 & matched & 0.00111 [0.0006, 0.00169] & 0.00196 [0.00129, 0.00271] & 0.000431 [0.000294, 0.000589] \\
4 & 4 & FF & 0.000923 [0.000511, 0.00138] & 0.00161 [0.000973, 0.00234] & 0.000325 [0.000194, 0.000497] \\
4 & 4 & opposed & 0.00219 [0.00104, 0.00357] & 0.016 [0.005, 0.0295] & 0.00185 [0.000708, 0.00326] \\
4 & 6 & matched & 0.00638 [0.00368, 0.00938] & 0.0641 [0.0301, 0.101] & 0.00663 [0.00363, 0.01] \\
4 & 6 & FF & 0.0276 [0.00996, 0.0588] & 0.32 [0.12, 0.678] & 0.0272 [0.00962, 0.0578] \\
4 & 6 & opposed & 0.00942 [0.00506, 0.0146] & 0.115 [0.0568, 0.183] & 0.0102 [0.00544, 0.0163] \\
8 & 4 & matched & 0.00104 [0.000669, 0.0014] & 0.0014 [0.000783, 0.00204] & 0.000309 [0.000175, 0.000459] \\
8 & 4 & FF & 0.00111 [0.000686, 0.00155] & 0.00148 [0.000723, 0.00241] & 0.000292 [0.000159, 0.000459] \\
8 & 4 & opposed & 0.00149 [0.00078, 0.00241] & 0.00697 [0.0021, 0.0154] & 0.00111 [0.00041, 0.00229] \\
8 & 6 & matched & 0.00122 [0.000523, 0.00229] & 0.00914 [0.00255, 0.0209] & 0.00126 [0.000366, 0.00278] \\
8 & 6 & FF & 0.000858 [0.000536, 0.00119] & 0.0047 [0.00314, 0.0064] & 0.000809 [0.000579, 0.00112] \\
8 & 6 & opposed & 0.00564 [0.00413, 0.00779] & 0.0685 [0.0495, 0.0963] & 0.00722 [0.0053, 0.00916] \\
\bottomrule
\end{tabular}
\end{adjustbox}
\par\smallskip
\begin{minipage}{\linewidth}\footnotesize   The finite-horizon conditional survival quantity should not be identified with the asymptotic persistence eigenvalue.\end{minipage}
\end{table}

%% file: rebuttal_tables/table_behavioral_correlations.tex
\begin{table}[t]
\centering
\small
\setlength{\tabcolsep}{4pt}
\caption{Pearson correlations between the same full network and projected shared-subspace model behavioural trajectories. 
}
\label{tab:behavioral_correlations}
\begin{adjustbox}{max width=\linewidth}
\begin{tabular}{rrlrrr}
\toprule
$N_h$ & $T$ & condition & $\bar p$ & $P_T$ & $\mu_T^{\mathrm{cond}}$ \\
\midrule
4 & 4 & matched & 1 & 1 & 1 \\
4 & 4 & FF & 1 & 1 & 1 \\
4 & 4 & opposed & 0.996 & 0.995 & 0.996 \\
4 & 6 & matched & 0.977 & 0.972 & 0.972 \\
4 & 6 & FF & 0.842 & 0.827 & 0.842 \\
4 & 6 & opposed & 0.94 & 0.935 & 0.933 \\
8 & 4 & matched & 1 & 1 & 1 \\
8 & 4 & FF & 1 & 1 & 1 \\
8 & 4 & opposed & 0.998 & 0.997 & 0.996 \\
8 & 6 & matched & 0.998 & 0.998 & 0.996 \\
8 & 6 & FF & 1 & 1 & 0.999 \\
8 & 6 & opposed & 0.967 & 0.961 & 0.939 \\
\bottomrule
\end{tabular}
\end{adjustbox}
\end{table}

%% file: rebuttal_tables/table_escape_ratio_ci.tex
\begin{table}[t]
\centering
\small
\setlength{\tabcolsep}{4pt}
\caption{Full and projected shared-subspace model escape-time ratios from the separate $T=4$ comparison. 
Brackets give the 95\% confidence intervals.}
\label{tab:escape_ratio_ci}
\begin{adjustbox}{max width=\linewidth}
\begin{tabular}{rrrrrr}
\toprule
$N_h$ & $T$ & $\rho_0$ & full [95\% CI] & extended [95\% CI] & extended/full \\
\midrule
4 & 4 & 0.3 & 1.45 [1.18, 1.96] & 1.46 [1.2, 2.01] & 1.01 \\
4 & 4 & 0.4 & 2.05 [1.54, 3.65] & 2.08 [1.59, 3.81] & 1.01 \\
8 & 4 & 0.3 & 1.55 [1.4, 1.75] & 1.54 [1.42, 1.75] & 0.998 \\
8 & 4 & 0.4 & 2.24 [2.16, 3.06] & 2.27 [2.17, 3.04] & 1.02 \\
\bottomrule
\end{tabular}
\end{adjustbox}
\par\smallskip
\end{table}

%% file: rebuttal_tables/table_robustness_compact.tex
\begin{table}[t]
\centering
\small
\setlength{\tabcolsep}{4pt}
\caption{Opposed-to-matched escape-time ratios for selected robustness conditions. Each setting uses eight seeds. 
}
\label{tab:robustness_compact}
\begin{adjustbox}{max width=\linewidth}
\begin{tabular}{lrrrrrr}
\toprule
condition & $N_h=2,T=4$ & $N_h=2,T=6$ & $N_h=2,T=10$ & $N_h=10,T=4$ & $N_h=10,T=6$ & $N_h=10,T=10$ \\
\midrule
diagonal reference & 1.96 & 2.54 & 3.59 & 2.07 & 2.73 & 3.78 \\
full matrices & 1.92 & 2.53 & 3.80 & 2.26 & 2.96 & 4.68 \\
tanh, $s=2.0$ & 1.70 & 2.11 & 2.98 & 1.84 & 2.26 & 3.07 \\
tanh, $s=0.4$ & 1.18 & 1.20 & 1.37 & 1.23 & 1.34 & 1.48 \\
exact REINFORCE, $\beta\,\mathrm{sd}=1$ & 1.74 & 1.93 & 2.24 & 1.75 & 1.93 & 2.21 \\
exact REINFORCE, $\beta\,\mathrm{sd}=3$ & 1.74 & 2.20 & 2.76 & 1.87 & 2.14 & 2.77 \\
AR(1) inputs, $a=0.6$ & 2.74 & 3.67 & 6.50 & 2.73 & 3.78 & 6.88 \\
combined relaxation & 3.03 & 4.87 & 12.09 & 1.56 & 2.18 & 3.41 \\
\bottomrule
\end{tabular}
\end{adjustbox}
\end{table}

%% file: rebuttal_tables/table_robustness_full_N2.tex
\begingroup
\small
\setlength{\tabcolsep}{3pt}
\begin{longtable}{llrrrr}
\caption{Escape-time robustness results for $N_h=2$. 
}
\label{tab:robustness_full_N2}\\
\toprule
condition & $T$ & $\tau_{\mathrm{mat}}$ & $\tau_{\mathrm{FF}}$ & $\tau_{\mathrm{opp}}$ & ratio [95\% CI] \\
\midrule
\endfirsthead
\toprule
condition & $T$ & $\tau_{\mathrm{mat}}$ & $\tau_{\mathrm{FF}}$ & $\tau_{\mathrm{opp}}$ & ratio [95\% CI] \\
\midrule
\endhead
\bottomrule
\endfoot
diagonal reference & 4 & 4.02 & 5.29 & 7.89 & 1.96 [1.83, 2.12] \\
diagonal reference & 6 & 10.97 & 16.15 & 27.84 & 2.54 [2.38, 2.72] \\
diagonal reference & 10 & 92.36 & 177.49 & 331.65 & 3.59 [3.36, 3.81] \\
full matrices & 4 & 3.25 & 4.48 & 6.23 & 1.92 [1.80, 2.06] \\
full matrices & 6 & 8.58 & 12.74 & 21.68 & 2.53 [2.34, 2.76] \\
full matrices & 10 & 70.85 & 138.84 & 269.11 & 3.80 [3.45, 4.18] \\
tanh, $s=2.0$ & 4 & 4.56 & 5.66 & 7.76 & 1.70 [1.60, 1.82] \\
tanh, $s=2.0$ & 6 & 12.78 & 17.07 & 27.01 & 2.11 [1.98, 2.26] \\
tanh, $s=2.0$ & 10 & 111.28 & 184.66 & 331.65 & 2.98 [2.73, 3.27] \\
tanh, $s=0.4$ & 4 & 8.07 & 8.65 & 9.53 & 1.18 [1.12, 1.24] \\
tanh, $s=0.4$ & 6 & 24.41 & 26.20 & 29.32 & 1.20 [1.16, 1.25] \\
tanh, $s=0.4$ & 10 & 217.55 & 255.37 & 298.22 & 1.37 [1.25, 1.50] \\
logistic, $\beta\,\mathrm{sd}=1$ & 4 & 5.36 & 6.75 & 9.33 & 1.74 [1.65, 1.84] \\
logistic, $\beta\,\mathrm{sd}=1$ & 6 & 17.45 & 23.15 & 33.73 & 1.93 [1.82, 2.05] \\
logistic, $\beta\,\mathrm{sd}=1$ & 10 & 177.69 & 264.01 & 391.00 & 2.20 [2.07, 2.35] \\
logistic, $\beta\,\mathrm{sd}=3$ & 4 & 4.18 & 5.68 & 8.22 & 1.97 [1.88, 2.08] \\
logistic, $\beta\,\mathrm{sd}=3$ & 6 & 12.00 & 17.45 & 29.76 & 2.48 [2.31, 2.67] \\
logistic, $\beta\,\mathrm{sd}=3$ & 10 & 107.76 & 196.80 & 365.73 & 3.39 [3.13, 3.70] \\
exact REINFORCE, $\beta\,\mathrm{sd}=1$ & 4 & 3.91 & 4.65 & 6.80 & 1.74 [1.65, 1.84] \\
exact REINFORCE, $\beta\,\mathrm{sd}=1$ & 6 & 12.78 & 16.19 & 24.67 & 1.93 [1.83, 2.03] \\
exact REINFORCE, $\beta\,\mathrm{sd}=1$ & 10 & 130.91 & 185.40 & 293.25 & 2.24 [2.10, 2.39] \\
exact REINFORCE, $\beta\,\mathrm{sd}=3$ & 4 & 2.21 & 2.55 & 3.85 & 1.74 [1.63, 1.86] \\
exact REINFORCE, $\beta\,\mathrm{sd}=3$ & 6 & 6.07 & 8.00 & 13.39 & 2.20 [2.05, 2.38] \\
exact REINFORCE, $\beta\,\mathrm{sd}=3$ & 10 & 55.71 & 82.95 & 153.91 & 2.76 [2.59, 2.95] \\
AR(1) inputs, $a=0.6$ & 4 & 1.62 & 2.56 & 4.43 & 2.74 [2.64, 2.85] \\
AR(1) inputs, $a=0.6$ & 6 & 2.90 & 5.30 & 10.64 & 3.67 [3.43, 3.94] \\
AR(1) inputs, $a=0.6$ & 10 & 9.61 & 24.04 & 62.52 & 6.50 [6.01, 7.08] \\
combined relaxation & 4 & 0.78 & 1.20 & 2.36 & 3.03 [2.85, 3.24] \\
combined relaxation & 6 & 1.82 & 3.39 & 8.87 & 4.87 [4.62, 5.12] \\
combined relaxation & 10 & 9.30 & 29.63 & 112.40 & 12.09 [11.43, 12.79] \\
\end{longtable}
\endgroup

%% file: rebuttal_tables/table_robustness_full_N10.tex
\begingroup
\small
\setlength{\tabcolsep}{3pt}
\begin{longtable}{llrrrr}
\caption{Escape-time robustness results for $N_h=10$. Intervals indicate 95\% confidence level. 
}\label{tab:robustness_full_N10}\\
\toprule
condition & $T$ & $\tau_{\mathrm{mat}}$ & $\tau_{\mathrm{FF}}$ & $\tau_{\mathrm{opp}}$ & ratio [95\% CI] \\
\midrule
\endfirsthead
\toprule
condition & $T$ & $\tau_{\mathrm{mat}}$ & $\tau_{\mathrm{FF}}$ & $\tau_{\mathrm{opp}}$ & ratio [95\% CI] \\
\midrule
\endhead
\bottomrule
\endfoot
diagonal reference & 4 & 8.68 & 11.92 & 17.95 & 2.07 [1.92, 2.22] \\
diagonal reference & 6 & 23.51 & 36.74 & 64.16 & 2.73 [2.59, 2.86] \\
diagonal reference & 10 & 203.72 & 401.86 & 770.83 & 3.78 [3.55, 4.03] \\
full matrices & 4 & 2.01 & 2.94 & 4.55 & 2.26 [2.05, 2.51] \\
full matrices & 6 & 5.73 & 9.22 & 16.95 & 2.96 [2.62, 3.32] \\
full matrices & 10 & 42.17 & 91.92 & 197.30 & 4.68 [3.94, 5.67] \\
tanh, $s=2.0$ & 4 & 10.51 & 13.82 & 19.36 & 1.84 [1.74, 1.96] \\
tanh, $s=2.0$ & 6 & 29.52 & 42.04 & 66.85 & 2.26 [2.17, 2.36] \\
tanh, $s=2.0$ & 10 & 256.41 & 446.75 & 786.27 & 3.07 [2.92, 3.22] \\
tanh, $s=0.4$ & 4 & 33.44 & 36.60 & 41.14 & 1.23 [1.20, 1.26] \\
tanh, $s=0.4$ & 6 & 97.20 & 110.47 & 130.60 & 1.34 [1.31, 1.38] \\
tanh, $s=0.4$ & 10 & 911.35 & 1097.40 & 1347.90 & 1.48 [1.43, 1.52] \\
logistic, $\beta\,\mathrm{sd}=1$ & 4 & 11.81 & 14.76 & 20.43 & 1.73 [1.66, 1.80] \\
logistic, $\beta\,\mathrm{sd}=1$ & 6 & 35.51 & 49.40 & 72.41 & 2.04 [1.97, 2.12] \\
logistic, $\beta\,\mathrm{sd}=1$ & 10 & 380.01 & 579.12 & 897.14 & 2.36 [2.22, 2.53] \\
logistic, $\beta\,\mathrm{sd}=3$ & 4 & 9.27 & 12.24 & 18.35 & 1.98 [1.88, 2.08] \\
logistic, $\beta\,\mathrm{sd}=3$ & 6 & 26.38 & 38.67 & 62.86 & 2.38 [2.25, 2.53] \\
logistic, $\beta\,\mathrm{sd}=3$ & 10 & 229.49 & 409.13 & 1015.08 & 4.42 [3.30, 6.47] \\
exact REINFORCE, $\beta\,\mathrm{sd}=1$ & 4 & 18.95 & 22.80 & 33.20 & 1.75 [1.70, 1.81] \\
exact REINFORCE, $\beta\,\mathrm{sd}=1$ & 6 & 60.94 & 77.50 & 117.58 & 1.93 [1.88, 1.98] \\
exact REINFORCE, $\beta\,\mathrm{sd}=1$ & 10 & 648.15 & 896.30 & 1429.29 & 2.21 [2.14, 2.27] \\
exact REINFORCE, $\beta\,\mathrm{sd}=3$ & 4 & 10.26 & 12.38 & 19.19 & 1.87 [1.81, 1.93] \\
exact REINFORCE, $\beta\,\mathrm{sd}=3$ & 6 & 29.74 & 38.26 & 63.70 & 2.14 [2.10, 2.19] \\
exact REINFORCE, $\beta\,\mathrm{sd}=3$ & 10 & 266.09 & 389.15 & 737.85 & 2.77 [2.67, 2.88] \\
AR(1) inputs, $a=0.6$ & 4 & 3.61 & 5.68 & 9.85 & 2.73 [2.63, 2.83] \\
AR(1) inputs, $a=0.6$ & 6 & 6.27 & 11.66 & 23.72 & 3.78 [3.69, 3.88] \\
AR(1) inputs, $a=0.6$ & 10 & 20.22 & 50.99 & 139.14 & 6.88 [6.69, 7.07] \\
combined relaxation & 4 & 1.43 & 1.64 & 2.24 & 1.56 [1.50, 1.64] \\
combined relaxation & 6 & 3.58 & 4.80 & 7.81 & 2.18 [2.09, 2.27] \\
combined relaxation & 10 & 24.51 & 41.47 & 83.51 & 3.41 [3.23, 3.59] \\
\end{longtable}
\endgroup

%% file: rebuttal_tables/table_memory.tex
\begin{table}[t]
\centering
\small
\setlength{\tabcolsep}{4pt}
\caption{Delayed-cue memory experiment. Frozen-policy accuracies are distinguished from the peak accuracy $p_{\max}$ attained during learning. 
Learned runs  start at $b_0=0$.}
\label{tab:memory_summary}
\begin{adjustbox}{max width=\linewidth}
\begin{tabular}{rlrrrrr}
\toprule
$T$ & reward at timestep & frozen $b=0$ & frozen $b=0.95$ & learned $p_{\max}$ & final $b$ & scalar ceiling \\
\midrule
4 & all & 0.500 & 0.699 & 0.687 & 0.917 & 0.718 \\
6 & all & 0.500 & 0.649 & 0.631 & 0.999 & 0.673 \\
4 & final & 0.500 & 0.699 & 0.611 & 0.999 & 0.718 \\
6 & final & 0.500 & 0.649 & 0.630 & 0.999 & 0.673 \\
\bottomrule
\end{tabular}
\end{adjustbox}
\par\smallskip

\end{table}

%% file: rebuttal_tables/table_transfer_support.tex
\begin{table}[t]
\centering
\small
\setlength{\tabcolsep}{4pt}
\caption{Finite-step Gaussian support evaluation for the heterogeneous eigenvalue settings. 
Gramian eigenvalues and canonical correlations are evaluated on the reachable support $\mathcal H$. 
}
\label{tab:transfer_support}
\begin{adjustbox}{max width=\linewidth}
\begin{tabular}{lrrrrr}
\toprule
model & $\dim\mathcal H$ & $\ell_c$ & $\lambda_{\min}(W_{\ell_c})$ & $s_{\max}(C_{\ell_c})$ & identity error \\
\midrule
diagonal, matched & 4 & 1 & $2.00\times10^{0}$ & 0.614 & $1.25\times10^{-16}$ \\
diagonal, partially matched & 6 & 2 & $6.05\times10^{-3}$ & 0.377 & $5.62\times10^{-16}$ \\
diagonal, mismatched & 8 & 2 & $6.05\times10^{-3}$ & 0.420 & $2.06\times10^{-15}$ \\
diagonal + rank-one (A) & 8 & 2 & $4.82\times10^{-4}$ & 0.931 & $5.48\times10^{-14}$ \\
diagonal + rank-one (B) & 8 & 2 & $6.41\times10^{-3}$ & 0.616 & $1.35\times10^{-14}$ \\
diagonal + rank-one (C) & 8 & 2 & $1.69\times10^{-2}$ & 0.592 & $5.31\times10^{-15}$ \\
\bottomrule
\end{tabular}
\end{adjustbox}
\end{table}

%% file: rebuttal_tables/table_transfer_survival.tex
\begin{table}[t]
\centering
\small
\setlength{\tabcolsep}{4pt}
\caption{Finite-horizon survival summaries. Each row is a single horizon snapshot}
\label{tab:transfer_survival}
\begin{adjustbox}{max width=\linewidth}
\begin{tabular}{lrrrrr}
\toprule
model & $T$ & $\widehat P_T$ & survivors & $\widehat P_{T+1}/\widehat P_T$ & $\widehat P_{T+2}\widehat P_T/\widehat P_{T+1}^{\,2}$ \\
\midrule
diagonal, matched & 11 & $4.98\times10^{-4}$ & 249 & 0.514 & 1.079 \\
diagonal, mismatched & 9 & $8.94\times10^{-4}$ & 447 & 0.445 & 1.106 \\
diagonal, partially matched & 11 & $5.74\times10^{-4}$ & 287 & 0.544 & 0.873 \\
diagonal + rank-one (A) & 12 & $4.10\times10^{-4}$ & 205 & 0.522 & 1.021 \\
diagonal + rank-one (B) & 12 & $6.97\times10^{-2}$ & 34,833 & 0.796 & 1.003 \\
diagonal + rank-one (C) & 12 & $1.32\times10^{-3}$ & 660 & 0.588 & 0.978 \\
\bottomrule
\end{tabular}
\end{adjustbox}
\end{table}

%% file: checklist.tex
\section*{NeurIPS Paper Checklist}

The checklist is designed to encourage best practices for responsible machine learning research, addressing issues of reproducibility, transparency, research ethics, and societal impact. Do not remove the checklist: {\bf The papers not including the checklist will be desk rejected.} The checklist should follow the references and follow the (optional) supplemental material.  The checklist does NOT count towards the page
limit. 

Please read the checklist guidelines carefully for information on how to answer these questions. For each question in the checklist:
\begin{itemize}
    \item You should answer \answerYes{}, \answerNo{}, or \answerNA{}.
    \item \answerNA{} means either that the question is Not Applicable for that particular paper or the relevant information is Not Available.
    \item Please provide a short (1--2 sentence) justification right after your answer (even for \answerNA). 
\end{itemize}

{\bf The checklist answers are an integral part of your paper submission.} They are visible to the reviewers, area chairs, senior area chairs, and ethics reviewers. You will also be asked to include it (after eventual revisions) with the final version of your paper, and its final version will be published with the paper.

The reviewers of your paper will be asked to use the checklist as one of the factors in their evaluation. While \answerYes{} is generally preferable to \answerNo{}, it is perfectly acceptable to answer \answerNo{} provided a proper justification is given (e.g., error bars are not reported because it would be too computationally expensive'' or ``we were unable to find the license for the dataset we used''). In general, answering \answerNo{} or \answerNA{} is not grounds for rejection. While the questions are phrased in a binary way, we acknowledge that the true answer is often more nuanced, so please just use your best judgment and write a justification to elaborate. All supporting evidence can appear either in the main paper or the supplemental material, provided in appendix. If you answer \answerYes{} to a question, in the justification please point to the section(s) where related material for the question can be found.

IMPORTANT, please:
\begin{itemize}
    \item {\bf Delete this instruction block, but keep the section heading ``NeurIPS Paper Checklist"},
    \item  {\bf Keep the checklist subsection headings, questions/answers and guidelines below.}
    \item {\bf Do not modify the questions and only use the provided macros for your answers}.
\end{itemize}


\begin{enumerate}

\item {\bf Claims}
    \item[] Question: Do the main claims made in the abstract and introduction accurately reflect the paper's contributions and scope?
    \item[] Answer: \answerYes{} 
    \item[] Justification: We study learning dynamics of recurrent linear neural networks in a reinforcement learning setting.
    \item[] Guidelines:
    \begin{itemize}
        \item The answer \answerNA{} means that the abstract and introduction do not include the claims made in the paper.
        \item The abstract and/or introduction should clearly state the claims made, including the contributions made in the paper and important assumptions and limitations. A \answerNo{} or \answerNA{} answer to this question will not be perceived well by the reviewers. 
        \item The claims made should match theoretical and experimental results, and reflect how much the results can be expected to generalize to other settings. 
        \item It is fine to include aspirational goals as motivation as long as it is clear that these goals are not attained by the paper. 
    \end{itemize}

\item {\bf Limitations}
    \item[] Question: Does the paper discuss the limitations of the work performed by the authors?
    \item[] Answer: \answerYes{} 
    \item[] Justification: We have included a dedicated subsection named limitations in the discussion.
    \item[] Guidelines:
    \begin{itemize}
        \item The answer \answerNA{} means that the paper has no limitation while the answer \answerNo{} means that the paper has limitations, but those are not discussed in the paper. 
        \item The authors are encouraged to create a separate ``Limitations'' section in their paper.
        \item The paper should point out any strong assumptions and how robust the results are to violations of these assumptions (e.g., independence assumptions, noiseless settings, model well-specification, asymptotic approximations only holding locally). The authors should reflect on how these assumptions might be violated in practice and what the implications would be.
        \item The authors should reflect on the scope of the claims made, e.g., if the approach was only tested on a few datasets or with a few runs. In general, empirical results often depend on implicit assumptions, which should be articulated.
        \item The authors should reflect on the factors that influence the performance of the approach. For example, a facial recognition algorithm may perform poorly when image resolution is low or images are taken in low lighting. Or a speech-to-text system might not be used reliably to provide closed captions for online lectures because it fails to handle technical jargon.
        \item The authors should discuss the computational efficiency of the proposed algorithms and how they scale with dataset size.
        \item If applicable, the authors should discuss possible limitations of their approach to address problems of privacy and fairness.
        \item While the authors might fear that complete honesty about limitations might be used by reviewers as grounds for rejection, a worse outcome might be that reviewers discover limitations that aren't acknowledged in the paper. The authors should use their best judgment and recognize that individual actions in favor of transparency play an important role in developing norms that preserve the integrity of the community. Reviewers will be specifically instructed to not penalize honesty concerning limitations.
    \end{itemize}

\item {\bf Theory assumptions and proofs}
    \item[] Question: For each theoretical result, does the paper provide the full set of assumptions and a complete (and correct) proof?
    \item[] Answer: \answerYes{} 
    \item[] Justification: We provide a subsection with the main assumptions, and in every step of our derivations we detail our assumptions. We provide detailed exposition of the theory in the Supplement.
    \item[] Guidelines:
    \begin{itemize}
        \item The answer \answerNA{} means that the paper does not include theoretical results. 
        \item All the theorems, formulas, and proofs in the paper should be numbered and cross-referenced.
        \item All assumptions should be clearly stated or referenced in the statement of any theorems.
        \item The proofs can either appear in the main paper or the supplemental material, but if they appear in the supplemental material, the authors are encouraged to provide a short proof sketch to provide intuition. 
        \item Inversely, any informal proof provided in the core of the paper should be complemented by formal proofs provided in appendix or supplemental material.
        \item Theorems and Lemmas that the proof relies upon should be properly referenced. 
    \end{itemize}

    \item {\bf Experimental result reproducibility}
    \item[] Question: Does the paper fully disclose all the information needed to reproduce the main experimental results of the paper to the extent that it affects the main claims and/or conclusions of the paper (regardless of whether the code and data are provided or not)?
    \item[] Answer: \answerYes{} 
    \item[] Justification: Yes, we took our best to provide an extensive supplementary information section.
    \item[] Guidelines:
    \begin{itemize}
        \item The answer \answerNA{} means that the paper does not include experiments.
        \item If the paper includes experiments, a \answerNo{} answer to this question will not be perceived well by the reviewers: Making the paper reproducible is important, regardless of whether the code and data are provided or not.
        \item If the contribution is a dataset and\slash or model, the authors should describe the steps taken to make their results reproducible or verifiable. 
        \item Depending on the contribution, reproducibility can be accomplished in various ways. For example, if the contribution is a novel architecture, describing the architecture fully might suffice, or if the contribution is a specific model and empirical evaluation, it may be necessary to either make it possible for others to replicate the model with the same dataset, or provide access to the model. In general. releasing code and data is often one good way to accomplish this, but reproducibility can also be provided via detailed instructions for how to replicate the results, access to a hosted model (e.g., in the case of a large language model), releasing of a model checkpoint, or other means that are appropriate to the research performed.
        \item While NeurIPS does not require releasing code, the conference does require all submissions to provide some reasonable avenue for reproducibility, which may depend on the nature of the contribution. For example
        \begin{enumerate}
            \item If the contribution is primarily a new algorithm, the paper should make it clear how to reproduce that algorithm.
            \item If the contribution is primarily a new model architecture, the paper should describe the architecture clearly and fully.
            \item If the contribution is a new model (e.g., a large language model), then there should either be a way to access this model for reproducing the results or a way to reproduce the model (e.g., with an open-source dataset or instructions for how to construct the dataset).
            \item We recognize that reproducibility may be tricky in some cases, in which case authors are welcome to describe the particular way they provide for reproducibility. In the case of closed-source models, it may be that access to the model is limited in some way (e.g., to registered users), but it should be possible for other researchers to have some path to reproducing or verifying the results.
        \end{enumerate}
    \end{itemize}

\item {\bf Open access to data and code}
    \item[] Question: Does the paper provide open access to the data and code, with sufficient instructions to faithfully reproduce the main experimental results, as described in supplemental material?
    \item[] Answer: \answerYes{} 
    \item[] Justification: We will submit the codebase used to validate the theory during the review process.
    \item[] Guidelines:
    \begin{itemize}
        \item The answer \answerNA{} means that paper does not include experiments requiring code.
        \item Please see the NeurIPS code and data submission guidelines (\url{https://neurips.cc/public/guides/CodeSubmissionPolicy}) for more details.
        \item While we encourage the release of code and data, we understand that this might not be possible, so \answerNo{} is an acceptable answer. Papers cannot be rejected simply for not including code, unless this is central to the contribution (e.g., for a new open-source benchmark).
        \item The instructions should contain the exact command and environment needed to run to reproduce the results. See the NeurIPS code and data submission guidelines (\url{https://neurips.cc/public/guides/CodeSubmissionPolicy}) for more details.
        \item The authors should provide instructions on data access and preparation, including how to access the raw data, preprocessed data, intermediate data, and generated data, etc.
        \item The authors should provide scripts to reproduce all experimental results for the new proposed method and baselines. If only a subset of experiments are reproducible, they should state which ones are omitted from the script and why.
        \item At submission time, to preserve anonymity, the authors should release anonymized versions (if applicable).
        \item Providing as much information as possible in supplemental material (appended to the paper) is recommended, but including URLs to data and code is permitted.
    \end{itemize}

\item {\bf Experimental setting/details}
    \item[] Question: Does the paper specify all the training and test details (e.g., data splits, hyperparameters, how they were chosen, type of optimizer) necessary to understand the results?
    \item[] Answer: \answerNA{} 
    \item[] Justification: \answerNA{}
    \item[] Guidelines:
    \begin{itemize}
        \item The answer \answerNA{} means that the paper does not include experiments.
        \item The experimental setting should be presented in the core of the paper to a level of detail that is necessary to appreciate the results and make sense of them.
        \item The full details can be provided either with the code, in appendix, or as supplemental material.
    \end{itemize}

\item {\bf Experiment statistical significance}
    \item[] Question: Does the paper report error bars suitably and correctly defined or other appropriate information about the statistical significance of the experiments?
    \item[] Answer: \answerYes{}
    \item[] Justification:We provide error bars in the figures that present resutls from Monte Carlo simulations.
    \item[] Guidelines:
    \begin{itemize}
        \item The answer \answerNA{} means that the paper does not include experiments.
        \item The authors should answer \answerYes{} if the results are accompanied by error bars, confidence intervals, or statistical significance tests, at least for the experiments that support the main claims of the paper.
        \item The factors of variability that the error bars are capturing should be clearly stated (for example, train/test split, initialization, random drawing of some parameter, or overall run with given experimental conditions).
        \item The method for calculating the error bars should be explained (closed form formula, call to a library function, bootstrap, etc.)
        \item The assumptions made should be given (e.g., Normally distributed errors).
        \item It should be clear whether the error bar is the standard deviation or the standard error of the mean.
        \item It is OK to report 1-sigma error bars, but one should state it. The authors should preferably report a 2-sigma error bar than state that they have a 96\% CI, if the hypothesis of Normality of errors is not verified.
        \item For asymmetric distributions, the authors should be careful not to show in tables or figures symmetric error bars that would yield results that are out of range (e.g., negative error rates).
        \item If error bars are reported in tables or plots, the authors should explain in the text how they were calculated and reference the corresponding figures or tables in the text.
    \end{itemize}

\item {\bf Experiments compute resources}
    \item[] Question: For each experiment, does the paper provide sufficient information on the computer resources (type of compute workers, memory, time of execution) needed to reproduce the experiments?
    \item[] Answer: \answerYes{} 
    \item[] Justification: In the supplement, although it is a theory paper.
    \item[] Guidelines:
    \begin{itemize}
        \item The answer \answerNA{} means that the paper does not include experiments.
        \item The paper should indicate the type of compute workers CPU or GPU, internal cluster, or cloud provider, including relevant memory and storage.
        \item The paper should provide the amount of compute required for each of the individual experimental runs as well as estimate the total compute. 
        \item The paper should disclose whether the full research project required more compute than the experiments reported in the paper (e.g., preliminary or failed experiments that didn't make it into the paper). 
    \end{itemize}
    
\item {\bf Code of ethics}
    \item[] Question: Does the research conducted in the paper conform, in every respect, with the NeurIPS Code of Ethics \url{https://neurips.cc/public/EthicsGuidelines}?
    \item[] Answer: \answerYes{} 
    \item[] Justification: \answerYes{}
    \item[] Guidelines:
    \begin{itemize}
        \item The answer \answerNA{} means that the authors have not reviewed the NeurIPS Code of Ethics.
        \item If the authors answer \answerNo, they should explain the special circumstances that require a deviation from the Code of Ethics.
        \item The authors should make sure to preserve anonymity (e.g., if there is a special consideration due to laws or regulations in their jurisdiction).
    \end{itemize}

\item {\bf Broader impacts}
    \item[] Question: Does the paper discuss both potential positive societal impacts and negative societal impacts of the work performed?
    \item[] Answer: \answerNA{}
    \item[] Justification: \answerNA{}
    \item[] Guidelines:
    \begin{itemize}
        \item The answer \answerNA{} means that there is no societal impact of the work performed.
        \item If the authors answer \answerNA{} or \answerNo, they should explain why their work has no societal impact or why the paper does not address societal impact.
        \item Examples of negative societal impacts include potential malicious or unintended uses (e.g., disinformation, generating fake profiles, surveillance), fairness considerations (e.g., deployment of technologies that could make decisions that unfairly impact specific groups), privacy considerations, and security considerations.
        \item The conference expects that many papers will be foundational research and not tied to particular applications, let alone deployments. However, if there is a direct path to any negative applications, the authors should point it out. For example, it is legitimate to point out that an improvement in the quality of generative models could be used to generate Deepfakes for disinformation. On the other hand, it is not needed to point out that a generic algorithm for optimizing neural networks could enable people to train models that generate Deepfakes faster.
        \item The authors should consider possible harms that could arise when the technology is being used as intended and functioning correctly, harms that could arise when the technology is being used as intended but gives incorrect results, and harms following from (intentional or unintentional) misuse of the technology.
        \item If there are negative societal impacts, the authors could also discuss possible mitigation strategies (e.g., gated release of models, providing defenses in addition to attacks, mechanisms for monitoring misuse, mechanisms to monitor how a system learns from feedback over time, improving the efficiency and accessibility of ML).
    \end{itemize}
    
\item {\bf Safeguards}
    \item[] Question: Does the paper describe safeguards that have been put in place for responsible release of data or models that have a high risk for misuse (e.g., pre-trained language models, image generators, or scraped datasets)?
    \item[] Answer: \answerNA{} 
    \item[] Justification: \answerNA{}
    \item[] Guidelines:
    \begin{itemize}
        \item The answer \answerNA{} means that the paper poses no such risks.
        \item Released models that have a high risk for misuse or dual-use should be released with necessary safeguards to allow for controlled use of the model, for example by requiring that users adhere to usage guidelines or restrictions to access the model or implementing safety filters. 
        \item Datasets that have been scraped from the Internet could pose safety risks. The authors should describe how they avoided releasing unsafe images.
        \item We recognize that providing effective safeguards is challenging, and many papers do not require this, but we encourage authors to take this into account and make a best faith effort.
    \end{itemize}

\item {\bf Licenses for existing assets}
    \item[] Question: Are the creators or original owners of assets (e.g., code, data, models), used in the paper, properly credited and are the license and terms of use explicitly mentioned and properly respected?
    \item[] Answer: \answerNA{} 
    \item[] Justification: \answerNA{}
    \item[] Guidelines:
    \begin{itemize}
        \item The answer \answerNA{} means that the paper does not use existing assets.
        \item The authors should cite the original paper that produced the code package or dataset.
        \item The authors should state which version of the asset is used and, if possible, include a URL.
        \item The name of the license (e.g., CC-BY 4.0) should be included for each asset.
        \item For scraped data from a particular source (e.g., website), the copyright and terms of service of that source should be provided.
        \item If assets are released, the license, copyright information, and terms of use in the package should be provided. For popular datasets, \url{paperswithcode.com/datasets} has curated licenses for some datasets. Their licensing guide can help determine the license of a dataset.
        \item For existing datasets that are re-packaged, both the original license and the license of the derived asset (if it has changed) should be provided.
        \item If this information is not available online, the authors are encouraged to reach out to the asset's creators.
    \end{itemize}

\item {\bf New assets}
    \item[] Question: Are new assets introduced in the paper well documented and is the documentation provided alongside the assets?
    \item[] Answer:  \answerYes{}
    \item[] Justification: We describe the numerical experiments performed to validate the theory in the supplement.
    \item[] Guidelines:
    \begin{itemize}
        \item The answer \answerNA{} means that the paper does not release new assets.
        \item Researchers should communicate the details of the dataset\slash code\slash model as part of their submissions via structured templates. This includes details about training, license, limitations, etc. 
        \item The paper should discuss whether and how consent was obtained from people whose asset is used.
        \item At submission time, remember to anonymize your assets (if applicable). You can either create an anonymized URL or include an anonymized zip file.
    \end{itemize}

\item {\bf Crowdsourcing and research with human subjects}
    \item[] Question: For crowdsourcing experiments and research with human subjects, does the paper include the full text of instructions given to participants and screenshots, if applicable, as well as details about compensation (if any)? 
    \item[] Answer: \answerNA{} 
    \item[] Justification: \answerNA{}
    \item[] Guidelines:
    \begin{itemize}
        \item The answer \answerNA{} means that the paper does not involve crowdsourcing nor research with human subjects.
        \item Including this information in the supplemental material is fine, but if the main contribution of the paper involves human subjects, then as much detail as possible should be included in the main paper. 
        \item According to the NeurIPS Code of Ethics, workers involved in data collection, curation, or other labor should be paid at least the minimum wage in the country of the data collector. 
    \end{itemize}

\item {\bf Institutional review board (IRB) approvals or equivalent for research with human subjects}
    \item[] Question: Does the paper describe potential risks incurred by study participants, whether such risks were disclosed to the subjects, and whether Institutional Review Board (IRB) approvals (or an equivalent approval/review based on the requirements of your country or institution) were obtained?
    \item[] Answer: \answerNA{}
    \item[] Justification: \answerNA{}
    \item[] Guidelines:
    \begin{itemize}
        \item The answer \answerNA{} means that the paper does not involve crowdsourcing nor research with human subjects.
        \item Depending on the country in which research is conducted, IRB approval (or equivalent) may be required for any human subjects research. If you obtained IRB approval, you should clearly state this in the paper. 
        \item We recognize that the procedures for this may vary significantly between institutions and locations, and we expect authors to adhere to the NeurIPS Code of Ethics and the guidelines for their institution. 
        \item For initial submissions, do not include any information that would break anonymity (if applicable), such as the institution conducting the review.
    \end{itemize}

\item {\bf Declaration of LLM usage}
    \item[] Question: Does the paper describe the usage of LLMs if it is an important, original, or non-standard component of the core methods in this research? Note that if the LLM is used only for writing, editing, or formatting purposes and does \emph{not} impact the core methodology, scientific rigor, or originality of the research, declaration is not required.
    \item[] Answer: \answerYes{} 
    \item[] Justification: We provide in the supplement a description on how LLMs where used during the preparation of this manuscript.
    \item[] Guidelines:
    \begin{itemize}
        \item The answer \answerNA{} means that the core method development in this research does not involve LLMs as any important, original, or non-standard components.
        \item Please refer to our LLM policy in the NeurIPS handbook for what should or should not be described.
    \end{itemize}

\end{enumerate}